\documentclass[11pt]{article}
\usepackage[margin=1in]{geometry}
\usepackage[T1]{fontenc}
\usepackage{lmodern}
\usepackage{microtype}
\usepackage{amsmath,amssymb}
\usepackage{booktabs}
\usepackage{tabularx}
\usepackage{longtable}
\usepackage{float}
\usepackage{pgfplots}
\pgfplotsset{compat=1.17}
\usepgfplotslibrary{groupplots}
\usetikzlibrary{arrows.meta}
\usepackage[scaled=0.92]{helvet}
\definecolor{zpurple}{HTML}{483E8C}
\definecolor{zorange}{HTML}{DC8969}
\definecolor{zblue}{HTML}{1B76D2}
\pgfplotsset{every axis/.append style={font=\sffamily\small, tick label style={font=\sffamily\small}, label style={font=\sffamily\small}, title style={font=\sffamily\small}, legend style={font=\sffamily\small, draw=none, fill=none}, /pgf/number format/assume math mode=true}}
\usepackage{caption}
\usepackage[round,semicolon]{natbib}
\usepackage{xcolor}
\definecolor{citecolor}{HTML}{0071BC}
\definecolor{linkcolor}{HTML}{ED1C24}
\usepackage[colorlinks,citecolor=citecolor,linkcolor=linkcolor,urlcolor=citecolor,breaklinks=true]{hyperref}

\title{\textbf{What Kinds of LinkedIn Posts Get More Reactions?\\The Person, the Post and the Team\\at B2B Companies}}
\author{Sky Yang\\[2pt]\small Imagine AI, San Francisco\\\small\texttt{sky@imagineai.me}}
\date{\small December 2026}

\hypersetup{pdftitle={What Kinds of LinkedIn Posts Get More Reactions? The Person, the Post and the Team at B2B Companies},pdfauthor={Sky Yang}}
\begin{document}
\maketitle

\begin{abstract}
Founders and marketers at business-to-business (B2B) companies often copy the format of popular LinkedIn posts, hoping for better results. But LinkedIn's feed is a black box, and a post may be popular more because of the person's account than because of how the post is structured or presented. If AI agents write and publish more of these posts, copying a format may get cheaper. The question I investigate is which patterns still hold once I control for differences between accounts. I studied about 91,000 posts from 2025 and 2026 by 2,300 people with at least 10 posts each, at nearly 600 selected B2B companies, mostly tech startups. My contributions are twofold. First, I tested how well I can predict reactions to LinkedIn posts. Given the month, an account's other posts predict reactions far better than all the post traits I measured together, including format, topic and length. I did not test the wording itself. Second, I compared each account's posts with its own other posts. Posts with images got more reactions than text posts, and text posts more than link previews (images > text > link previews). Longer posts got more reactions. I had an AI label posts by topic, and posts labeled celebration, hiring news or personal story got more reactions than those labeled industry insight. Reactions varied very little by day or hour. I found no clear difference when a coworker I track at the same company posted within a day. In weeks with 2 or 3 posts, people tended to get fewer reactions per post but more in total than in their 1-post weeks. I had no view or impression counts and ran no experiments, so this only shows what goes with more reactions. I also correct my October blog numbers, which overstated the image gap. Before copying a popular post, I would check the account behind it, because about 62\% of the top 10\% of posts come from the 10\% of accounts that usually get the most reactions.
\end{abstract}

\section{Introduction}

When founders decide what to post, they tell me they first look at what is trending. These trending posts are often popular posts, which I would equate to the top 10\% of posts. That bothered me. If you only look at the top posts, does that mean your posts will become popular too? They were not looking at differences between accounts. What works on LinkedIn is still largely a black box to the people I talk to. LinkedIn engineers describe an earlier version of its feed ranking \citep{agarwal2014activity}, but the details of the current system are not public. Users of Facebook and Twitter also form their own theories about what the feed rewards \citep{eslami2016folk,devito2017algorithms}. Before copying a post, I would want to know how it compares with the author's other posts.

At business-to-business (B2B) companies, founders, executives and employees all post alongside the company page. Much of the research on brand posts looks at consumer brands on Facebook, Twitter or Instagram \citep{devries2012popularity,lee2018advertising,li2020picture}. Studies of B2B companies often focus on the companies' own accounts \citep{swani2014tweets,swani2017messages}. On LinkedIn, \citet{usera2026linkedin} examine the latest post from each of 1,001 people. Business posts are the most common, but interpersonal posts draw more reactions and comments than business posts. That comparison leaves open what happens when the same person writes both kinds of post.

This paper uses statistics to look for patterns behind that black box: which posts get more reactions than the same person's other posts, and what might explain it. I use 90,944 posts written by 2,303 people at 587 companies in a curated B2B benchmark. For the traits of a post I compare each post with the same person's other posts, so an account cannot look good simply because it is large. I ask seven questions, and Table~\ref{tab:summary} lists them with the short answers. The first is how much goes with who posted and how much with what they posted. The next four are about the post: which kinds get more reactions, whether the image or the occasion behind it accounts for the image gap, what people do with each kind of post, and whether account size changes the answers. The sixth returns to the team, where a company can have more people post or have one person post more often. The seventh is whether any of this changed between 2021 and 2026.

\begin{table}[!t]
\centering\small
\begin{tabularx}{\linewidth}{>{\raggedright\arraybackslash}p{3.6cm}>{\raggedright\arraybackslash}Xc}
\toprule
Question & What I find & Section \\
\midrule
How much goes with who posted, and how much with the post? & On a held-out fifth of posts, each person's other posts remove 70.3\% [68.3, 72.3] of a month-only model's squared error. The recorded traits of the post remove another 5.5\% [4.9, 6.1], and 24.2\% [22.6, 25.9] is left. & \ref{sec:rq1} \\
\addlinespace
What kinds of posts get more reactions? & For the same person, three or more images get 1.74$\times$ [1.68, 1.81] text only, link cards 0.69$\times$ [0.67, 0.71], and posts labeled celebratory 2.11$\times$ [2.03, 2.20] those labeled industry insight. Day-of-week rows run from 0.96$\times$ to 1.01$\times$. & \ref{sec:rq2} \\
\addlinespace
Is it the image or the occasion? & By topic label, 88.4\% of posts with three or more images mark an occasion, against 41.9\% of text-only posts. Letting each person's usual level differ by topic and by month leaves 1.66$\times$ [1.60, 1.73], about three quarters of the gap on a log scale. & \ref{sec:rq3} \\
\addlinespace
What do people do with each kind of post? & On raw counts, reactions, comments and reposts do not scale together for 18 of 21 traits. Posts labeled personal story get more reactions but fewer reposts than posts labeled industry insight (repost multiplier over reaction multiplier, 0.38$\times$ [0.30, 0.48]). That rules out only the same percentage rise in views for every author at unchanged response rates. & \ref{sec:rq4} \\
\addlinespace
Does account size matter? & Across 631 people with a follower count and a median above zero, twice the followers goes with 1.48$\times$ [1.42, 1.54] the median reactions. Of 12 traits, only tagging a person differs between smaller and larger accounts under both personal measures. & \ref{sec:rq5} \\
\addlinespace
More people or more posts? & A post gets 0.88$\times$ [0.86, 0.89] when the same person has another post within 24 hours either way, and 0.96$\times$ [0.94, 0.98] compared within the same week. A teammate's post within 24 hours goes with 1.01$\times$ [0.99, 1.03]. A person's two-post weeks total 1.92$\times$ [1.88, 1.96] their one-post weeks. & \ref{sec:rq7} \\
\addlinespace
Did it change from 2021 to 2026? & Hashtags were on 55.5\% of posts in 2021 and 17.7\% in 2026. All ten trait rows point the same way in 2021-22 and 2025-26. No single change passes the correction for ten tests in the main comparison. Four do among the 266 people with five or more posts in every year. & \ref{sec:rq6} \\
\bottomrule
\end{tabularx}
\caption{The seven questions and the short answers. Brackets are 95\% intervals. Unless a row says otherwise, multipliers compare geometric means of one plus reactions between posts by the same person. The follower row compares people. The main sample is 90,944 posts by 2,303 people at 587 companies, January 2025 to November 2026. The team row uses 88,868 of those posts and 45,957 person-weeks. The last row uses a second sample of 125,052 posts by 1,223 people from 2021 to 2026.}
\label{tab:summary}
\end{table}

I cannot see how many people viewed a post or who reacted to it. So I can say what goes with more reactions, and I can look at what kind of response a post gets, but I cannot say what LinkedIn's feed does. Nothing here was an experiment.

Four of these comparisons appeared on the Imagine AI blog in October 2026 \citep{yang2026habits} and in an earlier draft of this paper. While preparing this version I found that both had counted a quote repost, a reshare with the person's own comment, as a text post. Those posts get far fewer reactions than a text post written from scratch, so every other format looked better against text than it is. Both earlier versions also grouped link previews with text posts. I count link previews separately throughout this comparison.

I ran the comparison twice on the same 123,635 posts. For three or more images versus text only, I get 2.77$\times$ [2.67, 2.87] when I count quote reposts as text and 1.75$\times$ [1.69, 1.81] when I give them their own category. For my main estimate I leave quote reposts out and apply the ten-post rule again. That leaves 90,944 posts and an estimate of 1.74$\times$ [1.68, 1.81]. Section~\ref{sec:data} describes the fix, and the numbers here replace the earlier ones.

At Imagine AI, our bet is a closed-loop production web: as companies automate, more of what they say to each other will go from agent to agent. The companies and the ties between them could come to resemble what \citet{critch2021multipolar} calls a production web. In the past, LinkedIn has been one of the links between B2B companies. People write LinkedIn posts by hand, connect with each other, comment on each other's posts and message each other. Much of that communication is now being automated by agents. Reading an old colleague's posts, for instance, can keep someone in touch with a person they rarely speak to. News of opportunities can travel along these weak ties \citep{granovetter1973strength}. In experiments on more than 20 million LinkedIn members, moderately weak ties, measured by mutual connections, lead to the most job moves \citep{rajkumar2022causal}.

I think AI safety should be a cornerstone of this research, because much of this feed can be gamed by AI, and some of it already is. I think LinkedIn is slowly turning into a graveyard. If agents can successfully pretend to be you or me, what becomes the new connective tissue between B2B companies? That kind of deception could run at scale, which I see as a concrete risk for AI safety. I care about who stays in the loop \citep{kulveit2025gradual}.

Metcalfe's law suggests that a network's value grows faster than its size \citep{metcalfe2013}, yet people typically maintain about 150 stable relationships \citep{dunbar1993coevolution,dunbar2016online}. I think posting could make it easier to keep weak ties alive beyond that circle. People in similar jobs tend to connect \citep{mcpherson2001birds}. This tendency, called homophily, can form clusters in fields like fintech. A few links between clusters can shorten the typical path from one person to another \citep{watts1998collective}. I see a question here for cooperative AI: how might those links help companies and the people in them work together \citep{dafoe2020open,dafoe2021cooperative}? This paper does not test these ideas. They are why I started measuring.

\section{Data and how posts are compared}\label{sec:data}

\paragraph{Posts.} The posts come from the Imagine AI benchmark (benchmark.useimagine.ai), which tracks public LinkedIn posts by people at a curated set of B2B companies. Most are small technology companies. Among the companies I end up using, the largest groups are developer tools (71 companies), fintech (60), sales and marketing software (59) and security (50), and the median company with a known size has 94 employees. I use posts from January 1, 2025, to November 20, 2026, with counts read by December 17, 2026. I keep a post if a person wrote it on their own profile, it has text, it is not a poll and the benchmark counts that person toward their company. I call that person the post's author. Posts by company pages are left out. I use a company page's follower count only to group people in the section on account size. That gives 229,559 posts by 24,978 people at 748 companies. Three more rules bring this down to the sample I analyze.

\paragraph{No reshares of any kind.} The benchmark already removes plain reshares. It kept 50,152 quote reposts, in which a person reshares someone else's post and adds a comment of their own, and it stored them as text posts. Before the ten-post rule below, among posts read two weeks or more after posting, the median quote repost has 10 reactions and the median text post written from scratch has 24. Counted as text, they pull the text baseline down and make every other format look better than it is. I drop them, which leaves 179,407 posts, and Section~\ref{sec:rq2} shows what happens when they are kept as a format of their own.

\paragraph{Counts read two weeks or more after posting.} Counts keep rising for a while after a post goes up. For 38,911 posts I have two reads, the benchmark's own and a second one taken on December 17, 2026. Posts that the benchmark read less than 3 days after posting had about 6\% more reactions by the second read. Posts read 14 to 29 days after posting had about 2\% more, posts read 30 to 89 days after had about 1\% more, and posts read later than that had not moved. So I keep only posts read 14 or more days after posting, which leaves 105,169 posts. The rule removes most posts from October and November 2026.

\paragraph{Ten or more posts per person.} I keep people with at least 10 posts left after the rules above. The sample is 90,944 posts by 2,303 people at 587 companies. The median person has 31 posts in it, the median post has 32 reactions and the median count was read 156 days after posting. More than two thirds of the posts are from 2026, because the benchmark tracks more people now than it did in early 2025.

\paragraph{What is recorded for each post.} The format is the first match in this order: video, PDF document, three or more images, one or two images, link card (a post whose link shows as a preview card) and text only. The topic is one of nine labels assigned by a language model: industry insight, personal story, celebratory, hiring, event, company update, product update, customer highlight and meme. One post has no label and sits with the baseline. The labels are model-made. In an earlier check on 306 posts the current version of the classifier agreed with model-assisted labels 89.6\% of the time, weighted to how common each topic is (85.9\% with every topic weighted equally). No independent person coded them, so I write ``posts labeled personal story''. I also record the length in characters, whether the text ends with a question mark, whether it has a hashtag, whether it has a link in the text with no preview card, whether it tags a person or a company, and the day and hour of posting in US Eastern time. For responses I have reactions, comments, reposts and, for 96\% of posts, the count of each reaction type.

\paragraph{The comparison.} The outcome is $\ln(1+\text{reactions})$. The main models include a fixed effect for the person and one for the calendar month, so each post is compared with the same person's other posts, net of anything that moved every post that month. A multiplier of 1.74$\times$ for a kind of post means that, for the same person and with the other listed traits equal, one plus reactions is 1.74 times that of the baseline kind. Because the model works on logs, this compares geometric means, which describe a typical post and give a few very large counts less weight than an average would. I often write it as ``1.74 times the reactions''.

The baselines are a text-only post, labeled industry insight, under 300 characters and, where day and hour are in the model, posted on a Tuesday between 9 AM and noon Eastern. Unless a section says otherwise, intervals are 95\% intervals with errors clustered by person \citep{cameron2015practitioner}. Where I test a list of traits I correct the $p$-values with Holm's method across the list, which limits the chance of any false positive in that list \citep{holm1979simple}.

Sections that need a different design, such as a model for counts or a comparison of matched pairs, say so. The main table in Section~\ref{sec:rq2} and the team section include day and hour. The other sections leave them out, which moves no multiplier or interval end in the main table by more than 0.003, so a few intervals differ in the last digit between sections.

\paragraph{A second source for 2021 to 2026.} The benchmark starts in 2025. For the question about change over time I use a second pull of public posts going back to 2021, by 1,223 people at the benchmark companies, taken through a different data provider on December 17, 2026. It has 125,052 posts written before December 3, 2026, with reshares of any kind left out. The ten-post rule is applied later, model by model. This source has no topic labels, tags or reaction types, and it cannot see PDF documents, which show up as text-only posts. It is not an independent sample: of the 1,117 people with ten or more posts in it across 2025 and 2026, 783 are also in the main sample. On 32,795 posts that appear in both sources, the same model gives estimates within 0.01 of each other.

\paragraph{What I cannot see.} I have no view or impression counts, no record of who reacted or commented and no follower history. A current follower count exists for only 637 of the 2,303 people.

\section{The person or the post}\label{sec:rq1}

Of the 9,094 posts in the top 10\% by reaction count, 13.3\% [10.6, 16.2] got fewer reactions than the median of that author's other posts. The 230 people with the highest median reactions, a tenth of the 2,303, wrote 62.1\% [56.6, 67.8] of these posts (Appendix~\ref{app:rq1}). A post that stands out across these accounts can still be an ordinary result for its author, although 43.0\% [40.4, 45.5] of these posts also reached their author's own 90th percentile.

I tested how well I could predict reactions to posts I had set aside. I used 90,944 posts from 2,303 people at 587 companies. I held out a random 20\% of each person's posts, rounding to the nearest post. Then I repeated the test with their last 20\%. Each time I trained on 72,797 posts and predicted the other 18,147. In the second test, each person's history came before their test posts. Other authors' training posts could come later.

I predicted $\ln(1+\mathrm{reactions})$ so a few unusually large counts would carry less weight. I estimated each author's average and calendar month differences together. Post features included format, length, model-assigned topic, links, tags, hashtags, a final question mark and posting time. I could not compare impressions or the wording of the posts.

\begin{table}[H]
\centering\small
\setlength{\tabcolsep}{3pt}
\caption{Predictions for 18,147 held-out posts per split. Brackets give 95\% intervals from resampling authors, with the split and the fitted predictions held fixed.}\label{rq1:prediction}
\begin{tabular}{@{}lcc@{}}
\toprule
Predictors ($R^2$) & Random fifth & Last fifth \\
\midrule
Calendar month only & $0.031\ [0.018,0.042]$ & $-0.170\ [-0.217,-0.128]$ \\
Month and author & $0.712\ [0.693,0.731]$ & $0.649\ [0.624,0.674]$ \\
Post features alone & $0.276\ [0.250,0.300]$ & $0.276\ [0.251,0.298]$ \\
Month and post features & $0.297\ [0.269,0.322]$ & $0.206\ [0.164,0.242]$ \\
Month, author and post features & $0.765\ [0.749,0.781]$ & $0.716\ [0.695,0.736]$ \\
\midrule
\multicolumn{3}{@{}l}{Share of the month-only model's squared error (\%)} \\
Removed by author history & 70.3 [68.3, 72.3] & 70.0 [67.6, 72.2] \\
Further removed by post features & 5.5 [4.9, 6.1] & 5.7 [5.0, 6.4] \\
Left over & 24.2 [22.6, 25.9] & 24.3 [22.5, 26.1] \\
\bottomrule
\end{tabular}
\end{table}

The upper rows of Table~\ref{rq1:prediction} give $R^2$, the fraction of squared error saved compared with predicting the test average. Month alone did worse than that average on the last fifth. In the lower rows I start with the month model's error instead. I give author history credit first, so it also gets credit for stable differences in what people post. The small additional share for post features cannot tell me how much the writing matters. The random split is one draw. In an independent rerun with 200 other random splits the three shares averaged 69.9\%, 5.9\% and 24.2\%, so the 5.5\% here is a low draw.

On the random split, a company average adjusted for month removed 35.6\% [31.7, 39.3] of the month model's error. Switching to individual histories removed another 34.7\% [31.6, 37.9]. The company average includes the author's own posts. For the 16,108 test posts by 2,079 people with teammate data, I tried using only coworkers' deviations from monthly averages. They removed 10.1\% [4.4, 15.4] of the error. The authors' own histories removed 70.6\% [68.6, 72.7] on those same posts.

I also checked whether an unusually good result carried over. I subtracted the full model's prediction from each observed log count, fitting on all posts. Across 88,641 consecutive pairs, each extra log unit on one post went with 0.119 [0.108, 0.132] extra units on the next. The slope averaged $-0.025$ [$-0.026$, $-0.024$] when I shuffled each person's posts. Centering each history makes that comparison slightly negative. I found 10,980 posts by 2,294 authors that followed a result in the author's own top 10\%. The median next result was at percentile 56.7 [55.0, 58.0] in that author's history.

\section{What kinds of posts get more reactions}\label{sec:rq2}

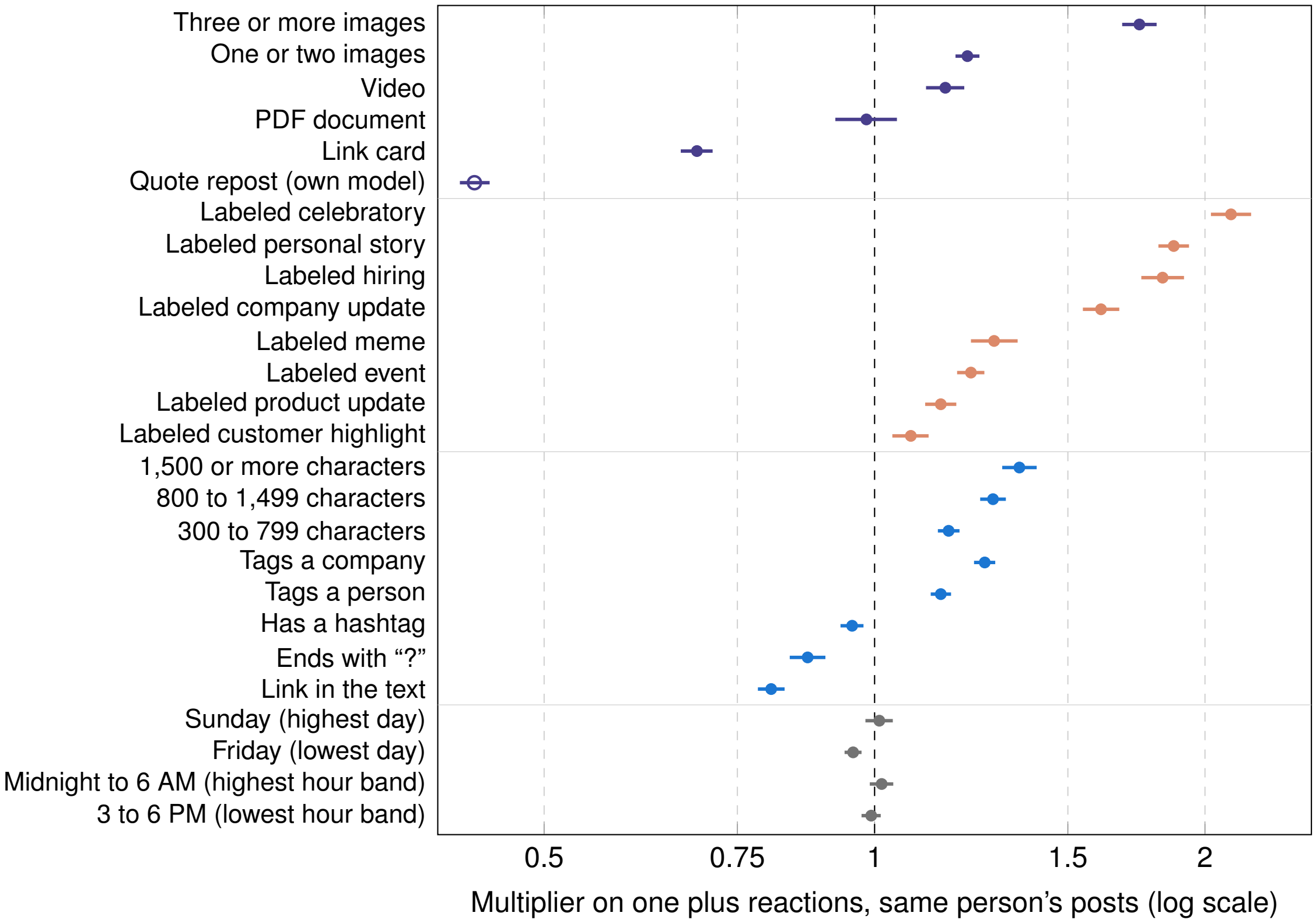
\begin{figure}[H]
\centering
\begin{tikzpicture}
\begin{axis}[
  scale only axis, width=0.60\linewidth, height=9.4cm,
  xmode=log, log basis x=2,
  xmin=0.4, xmax=2.5,
  xtick={0.5,0.75,1,1.5,2}, xticklabels={0.5,0.75,1,1.5,2},
  xminorticks=false,
  ymin=0.4, ymax=26.6, y dir=reverse,
  ytick={1,2,3,4,5,6,7,8,9,10,11,12,13,14,15,16,17,18,19,20,21,22,23,24,25,26},
  yticklabels={{Three or more images}, {One or two images}, {Video}, {PDF document}, {Link card}, {Quote repost (own model)}, {Labeled celebratory}, {Labeled personal story}, {Labeled hiring}, {Labeled company update}, {Labeled meme}, {Labeled event}, {Labeled product update}, {Labeled customer highlight}, {1,500 or more characters}, {800 to 1,499 characters}, {300 to 799 characters}, {Tags a company}, {Tags a person}, {Has a hashtag}, {Ends with ``?''}, {Link in the text}, {Sunday (highest day)}, {Friday (lowest day)}, {Midnight to 6 AM (highest hour band)}, {3 to 6 PM (lowest hour band)}},
  yticklabel style={font=\sffamily\footnotesize},
  ytick style={draw=none},
  xlabel={Multiplier on one plus reactions, same person's posts (log scale)},
  xmajorgrids, grid style={dashed, gray!35}
]
\draw[black, thin, dashed] (axis cs:1,0.4) -- (axis cs:1,26.6);
\draw[gray!45, very thin] (axis cs:0.4,6.5) -- (axis cs:2.5,6.5);
\draw[gray!45, very thin] (axis cs:0.4,14.5) -- (axis cs:2.5,14.5);
\draw[gray!45, very thin] (axis cs:0.4,22.5) -- (axis cs:2.5,22.5);
\draw[zpurple, line width=1.1pt] (axis cs:1.681,1) -- (axis cs:1.807,1);
\draw[zpurple, line width=1.1pt] (axis cs:1.185,2) -- (axis cs:1.246,2);
\draw[zpurple, line width=1.1pt] (axis cs:1.114,3) -- (axis cs:1.207,3);
\draw[zpurple, line width=1.1pt] (axis cs:0.921,4) -- (axis cs:1.048,4);
\draw[zpurple, line width=1.1pt] (axis cs:0.666,5) -- (axis cs:0.712,5);
\draw[zpurple, line width=1.1pt] (axis cs:0.419,6) -- (axis cs:0.446,6);
\draw[zorange, line width=1.1pt] (axis cs:2.025,7) -- (axis cs:2.203,7);
\draw[zorange, line width=1.1pt] (axis cs:1.814,8) -- (axis cs:1.934,8);
\draw[zorange, line width=1.1pt] (axis cs:1.750,9) -- (axis cs:1.914,9);
\draw[zorange, line width=1.1pt] (axis cs:1.548,10) -- (axis cs:1.671,10);
\draw[zorange, line width=1.1pt] (axis cs:1.224,11) -- (axis cs:1.350,11);
\draw[zorange, line width=1.1pt] (axis cs:1.189,12) -- (axis cs:1.259,12);
\draw[zorange, line width=1.1pt] (axis cs:1.112,13) -- (axis cs:1.187,13);
\draw[zorange, line width=1.1pt] (axis cs:1.038,14) -- (axis cs:1.120,14);
\draw[zblue, line width=1.1pt] (axis cs:1.307,15) -- (axis cs:1.405,15);
\draw[zblue, line width=1.1pt] (axis cs:1.248,16) -- (axis cs:1.317,16);
\draw[zblue, line width=1.1pt] (axis cs:1.142,17) -- (axis cs:1.195,17);
\draw[zblue, line width=1.1pt] (axis cs:1.232,18) -- (axis cs:1.288,18);
\draw[zblue, line width=1.1pt] (axis cs:1.125,19) -- (axis cs:1.174,19);
\draw[zblue, line width=1.1pt] (axis cs:0.931,20) -- (axis cs:0.977,20);
\draw[zblue, line width=1.1pt] (axis cs:0.837,21) -- (axis cs:0.902,21);
\draw[zblue, line width=1.1pt] (axis cs:0.783,22) -- (axis cs:0.828,22);
\draw[black!55, line width=1.1pt] (axis cs:0.981,23) -- (axis cs:1.039,23);
\draw[black!55, line width=1.1pt] (axis cs:0.939,24) -- (axis cs:0.973,24);
\draw[black!55, line width=1.1pt] (axis cs:0.990,25) -- (axis cs:1.040,25);
\draw[black!55, line width=1.1pt] (axis cs:0.973,26) -- (axis cs:1.013,26);
\addplot[only marks, mark=*, mark size=1.7pt, zpurple] coordinates {(1.743,1) (1.215,2) (1.160,3) (0.983,4) (0.689,5)};
\addplot[only marks, mark=*, mark size=1.7pt, zorange] coordinates {(2.112,7) (1.873,8) (1.830,9) (1.608,10) (1.285,11) (1.224,12) (1.149,13) (1.079,14)};
\addplot[only marks, mark=*, mark size=1.7pt, zblue] coordinates {(1.355,15) (1.282,16) (1.168,17) (1.260,18) (1.149,19) (0.954,20) (0.869,21) (0.805,22)};
\addplot[only marks, mark=*, mark size=1.7pt, black!55] coordinates {(1.010,23) (0.956,24) (1.015,25) (0.993,26)};
\addplot[only marks, mark=o, mark size=2.1pt, zpurple, thick] coordinates {(0.432,6)};
\end{axis}
\end{tikzpicture}
\caption{Multipliers from the main model with 95\% intervals, on a log scale (90,944 posts, 2,303 people). Purple: format, against text only. Orange: topic label, against industry insight. Blue: length against under 300 characters, then tags and text traits against posts without them. Gray: the lowest and highest day of the week (against Tuesday) and hour band (against 9 AM to noon Eastern). The open circle is the quote-repost row, from its own model on 123,635 posts.}
\label{rq2:fig:forest}
\end{figure}

I compare each post with the same person's other posts. One model holds all traits at once. The outcome is the log of one plus reactions, with person and calendar-month fixed effects (a separate baseline for each person and each month) and intervals clustered by person. The sample is 90,944 posts by 2,303 people at 587 companies. Each row compares a kind of post with its own baseline, with the other traits held equal. A multiplier of 1.74$\times$ means that one plus reactions is 1.74 times that of the same person's baseline posts. The baselines are text only, labeled industry insight, under 300 characters, and posted on a Tuesday between 9 AM and noon Eastern. Of the 32 rows, 22 pass a Holm correction across all 32. The 10 that do not are PDF documents and nine of the eleven timing rows (Table~\ref{rq2:tab:main}, Figure~\ref{rq2:fig:forest}, Appendix~\ref{app:rq2}).

\begin{table}[H]
\centering\small
\setlength{\tabcolsep}{5pt}
\begin{tabular}{llccc}
\toprule
Posts of this kind & Compared with & Multiplier [95\% interval] & Posts & Range \\
\midrule
One or two images & text only & 1.22 [1.19, 1.25] & 39,498 & 1.14 to 1.24 \\
Three or more images & text only & 1.74 [1.68, 1.81] & 5,579 & 1.42 to 1.80 \\
Video & text only & 1.16 [1.11, 1.21] & 10,164 & 1.09 to 1.22 \\
PDF document & text only & 0.98 [0.92, 1.05] & 1,163 & 0.88 to 1.05 \\
Link card & text only & 0.69 [0.67, 0.71] & 14,499 & 0.62 to 0.72 \\
Labeled celebratory & industry insight & 2.11 [2.03, 2.20] & 3,836 & 1.90 to 2.31 \\
1,500+ characters & under 300 characters & 1.36 [1.31, 1.40] & 12,117 & 1.27 to 1.54 \\
Ends with ``?'' & any other ending & 0.87 [0.84, 0.90] & 3,624 & 0.82 to 0.89 \\
Has a hashtag & no hashtag & 0.95 [0.93, 0.98] & 23,887 & 0.90 to 0.97 \\
Link in the text & no link in the text & 0.81 [0.78, 0.83] & 13,438 & 0.78 to 0.83 \\
Tags a person & tags no person & 1.15 [1.13, 1.17] & 21,719 & 1.04 to 1.19 \\
\midrule
Quote repost$^{\dagger}$ & text only & 0.43 [0.42, 0.45] & 30,157 & own model \\
\bottomrule
\end{tabular}
\caption{Main rows of the model: multipliers on one plus reactions against the same person's other posts (90,944 posts, 2,303 people). Every row above the line passes Holm across the 32 rows except PDF document. Posts counts posts of that kind. Range is the lowest and highest multiplier across the main model and the checks that give that row, up to nine, one of which keeps quote reposts. $^{\dagger}$From that separate model, which keeps quote reposts as their own format (123,635 posts, 2,740 people).}
\label{rq2:tab:main}
\end{table}

Posts with three or more images get 1.74$\times$ [1.68, 1.81] the reactions of the same person's text-only posts, and posts with one or two images 1.22$\times$ [1.19, 1.25]. A link card (a link shown as a preview) goes with 0.69$\times$ [0.67, 0.71], and a link in the text of a post without a card goes with 0.81$\times$ [0.78, 0.83]. The PDF estimate is 0.98$\times$ [0.92, 1.05] on 1,163 posts, which fits a small difference in either direction. The largest rows are topic labels. Against posts labeled industry insight, posts labeled celebratory get 2.11$\times$ [2.03, 2.20], personal story 1.87$\times$ [1.81, 1.93], hiring 1.83$\times$ [1.75, 1.91] and company update 1.61$\times$ [1.55, 1.67].

Reactions rise with length at every step, up to 1.36$\times$ [1.31, 1.40] at 1,500 or more characters. Among people with at least two text-only posts (19,721 posts) most of the rise comes at the first step, and the last step is 1.02$\times$ [0.98, 1.06], which I cannot tell from no change. Posts that end with a question mark get 0.87$\times$ [0.84, 0.90]. Posts with hashtags get 0.95$\times$ [0.93, 0.98], and across the checks that row runs from 0.90$\times$ to 0.97$\times$. Day and hour go with small differences. Day-of-week rows run from 0.96$\times$ [0.94, 0.97] on Friday to 1.01$\times$ [0.98, 1.04] on Sunday, and hour rows from 0.99$\times$ [0.97, 1.01] to 1.01$\times$ [0.99, 1.04]. No timing row is outside plus or minus 10\%.

My earlier numbers counted quote reposts (reshares with a comment) as text-only posts. I changed just that one choice on the same 123,635 posts. For three or more images versus text only, I get 2.77$\times$ [2.67, 2.87] with quote reposts counted as text and 1.75$\times$ [1.69, 1.81] with quote reposts in their own category (the Quotes column of Table~\ref{rq2:tab:checks}). For link cards the estimate goes from 1.12$\times$ [1.09, 1.15] to 0.70$\times$ [0.68, 0.72].

Quote reposts make up 24.4\% of those posts (30,157 of 123,635) and get 0.43$\times$ [0.42, 0.45] the reactions of the same person's text-only posts. Counting them as text lowers the baseline. For the main model I leave them out and again require ten eligible posts per person. On those 90,944 posts I get 1.74$\times$ [1.68, 1.81] for three or more images.

I reran the table ten ways (Appendix~\ref{app:rq2}), including each half of the companies, each year and a Poisson model of raw counts. In none of them does a row's 95\% interval sit entirely on the other side of 1 from the main estimate. Five of the 21 non-timing rows change sign, or have an interval that excludes 1 in a check but not in the main model or the reverse. The PDF interval excludes 1 only without topic controls, at 0.92$\times$ [0.86, 0.98]. The hashtag interval includes 1 in 2026, at 0.97$\times$ [0.95, 1.00]. The Poisson model compares average counts, so posts with very many reactions count for more, and three rows include 1 there: posts labeled event (1.00$\times$ [0.94, 1.08]) or customer highlight (0.95$\times$ [0.85, 1.05]) and posts that tag a person (1.04$\times$ [1.00, 1.09]). A second pull of posts by people at the same companies (63,611 posts by 1,117 people, 783 of them also in the main sample, no topic labels or tags) agrees in direction on all 10 rows it can measure.

As a check I added the traits of the same person's next post to the model (88,641 posts). Five of those 21 rows pass Holm, all of them topic labels, the largest being event at 1.07$\times$ [1.05, 1.09]. No format, length or text row does. The earlier post was usually still collecting reactions when the next one went up, so this is not a clean placebo. It suggests that these topics cluster in periods when the same person's other posts also get more reactions. I cannot say how much of any topic multiplier that accounts for.

\section{The image or the occasion}\label{sec:rq3}

I count a post as marking an occasion if a model labeled it celebratory, event, hiring, personal story or company update. Among 5,579 posts with 3+ images, 88.4\% [86.8, 90.0] had one of those labels. The share was 53.2\% [51.7, 54.8] for 39,498 posts with 1--2 images and 41.9\% [39.7, 44.0] for 20,041 text-only posts. Posts labeled event more than account for the difference: 55.6\% [53.1, 58.1] of posts with 3+ images had that label against 4.3\% [3.8, 4.7] of text-only posts, while text-only posts were more often labeled hiring or personal story (Table~\ref{rq3:mix}).

\begin{table}[H]
\centering
\caption{Percent of posts within each format, with post counts in the headings and 95\% intervals clustered by author. Tags can overlap. Table~\ref{rq3:mixfull} in the appendix gives every topic label.}
\label{rq3:mix}
\footnotesize\setlength{\tabcolsep}{2.4pt}\renewcommand{\arraystretch}{1.12}
\begin{tabular}{@{}lcccccc@{}}
\toprule
 & \shortstack{Text only\\{\scriptsize 20,041}} & \shortstack{1--2 images\\{\scriptsize 39,498}} & \shortstack{3+ images\\{\scriptsize 5,579}} & \shortstack{Video\\{\scriptsize 10,164}} & \shortstack{PDF\\{\scriptsize 1,163}} & \shortstack{Link card\\{\scriptsize 14,499}} \\
\midrule
\shortstack[l]{Occasion\\{\scriptsize\vphantom{[0]}}} & \shortstack{41.9\\{\scriptsize [39.7, 44.0]}} & \shortstack{53.2\\{\scriptsize [51.7, 54.8]}} & \shortstack{88.4\\{\scriptsize [86.8, 90.0]}} & \shortstack{32.2\\{\scriptsize [30.1, 34.4]}} & \shortstack{27.1\\{\scriptsize [22.1, 32.1]}} & \shortstack{37.7\\{\scriptsize [35.5, 40.0]}} \\[2pt]
\shortstack[l]{Tags person\\{\scriptsize\vphantom{[0]}}} & \shortstack{11.4\\{\scriptsize [10.5, 12.4]}} & \shortstack{26.7\\{\scriptsize [25.5, 28.0]}} & \shortstack{52.7\\{\scriptsize [49.7, 55.7]}} & \shortstack{28.7\\{\scriptsize [26.1, 31.2]}} & \shortstack{22.2\\{\scriptsize [13.2, 31.1]}} & \shortstack{19.0\\{\scriptsize [17.5, 20.6]}} \\[2pt]
\shortstack[l]{Tags company\\{\scriptsize\vphantom{[0]}}} & \shortstack{26.1\\{\scriptsize [24.2, 28.0]}} & \shortstack{45.4\\{\scriptsize [43.5, 47.3]}} & \shortstack{65.9\\{\scriptsize [62.8, 69.0]}} & \shortstack{48.0\\{\scriptsize [45.0, 51.1]}} & \shortstack{36.8\\{\scriptsize [29.8, 43.8]}} & \shortstack{34.3\\{\scriptsize [31.8, 36.8]}} \\[2pt]
\midrule
\shortstack[l]{Event\\{\scriptsize\vphantom{[0]}}} & \shortstack{4.3\\{\scriptsize [3.8, 4.7]}} & \shortstack{21.2\\{\scriptsize [20.0, 22.3]}} & \shortstack{55.6\\{\scriptsize [53.1, 58.1]}} & \shortstack{12.8\\{\scriptsize [11.4, 14.3]}} & \shortstack{9.1\\{\scriptsize [6.6, 11.6]}} & \shortstack{12.6\\{\scriptsize [11.5, 13.7]}} \\[2pt]
\bottomrule
\end{tabular}
\end{table}

I compared each author's posts, accounting for calendar month (90,944 posts by 2,303 people). I measured the gap on the log of one plus reactions, so posts with no reactions still count. Against text-only posts, the multiplier for 3+ images went from 1.99$\times$ [1.91, 2.07] to 1.91$\times$ [1.84, 1.99] when I accounted for topic. That took away 5.6\% [3.4, 7.8] of the initial log gap. For 1--2 images, the corresponding reduction was 8.6\% [4.3, 13.0].

\begin{figure}[H]
\centering
\begin{tikzpicture}
\begin{axis}[width=0.98\linewidth,height=5.6cm,xmin=.65,xmax=6.35,ymin=.96,ymax=2.13,
 axis lines=left,ytick={1,1.25,1.5,1.75,2},ymajorgrids,grid style={black!12},
 xtick={1,2,3,4,5,6},xticklabels={Format,Topic,Length,Tags etc.,Author/topic,Author/month},
 xticklabel style={font=\sffamily\scriptsize},ylabel={Ratio to text only},
 legend columns=2,legend style={at={(0.5,1.02)},anchor=south,draw=none,font=\sffamily\footnotesize}]
\addplot[zpurple,thick,mark=*,mark size=2pt] coordinates {(1,1.986500) (2,1.911702) (3,1.873526) (4,1.740436) (5,1.682591) (6,1.662883)};
\addlegendentry{3+ images}
\draw[zpurple,semithick] (axis cs:1,1.905386) -- (axis cs:1,2.071066) (axis cs:0.955,1.905386) -- (axis cs:1.045,1.905386) (axis cs:0.955,2.071066) -- (axis cs:1.045,2.071066);
\draw[zpurple,semithick] (axis cs:2,1.839244) -- (axis cs:2,1.987014) (axis cs:1.955,1.839244) -- (axis cs:2.045,1.839244) (axis cs:1.955,1.987014) -- (axis cs:2.045,1.987014);
\draw[zpurple,semithick] (axis cs:3,1.804172) -- (axis cs:3,1.945546) (axis cs:2.955,1.804172) -- (axis cs:3.045,1.804172) (axis cs:2.955,1.945546) -- (axis cs:3.045,1.945546);
\draw[zpurple,semithick] (axis cs:4,1.678907) -- (axis cs:4,1.804220) (axis cs:3.955,1.678907) -- (axis cs:4.045,1.678907) (axis cs:3.955,1.804220) -- (axis cs:4.045,1.804220);
\draw[zpurple,semithick] (axis cs:5,1.624438) -- (axis cs:5,1.742825) (axis cs:4.955,1.624438) -- (axis cs:5.045,1.624438) (axis cs:4.955,1.742825) -- (axis cs:5.045,1.742825);
\draw[zpurple,semithick] (axis cs:6,1.596870) -- (axis cs:6,1.731625) (axis cs:5.955,1.596870) -- (axis cs:6.045,1.596870) (axis cs:5.955,1.731625) -- (axis cs:6.045,1.731625);
\addplot[zblue,thick,mark=square*,mark size=2pt] coordinates {(1,1.242528) (2,1.219421) (3,1.228185) (4,1.215108) (5,1.229709) (6,1.236576)};
\addlegendentry{1--2 images}
\draw[zblue,semithick] (axis cs:1,1.207647) -- (axis cs:1,1.278417) (axis cs:0.955,1.207647) -- (axis cs:1.045,1.207647) (axis cs:0.955,1.278417) -- (axis cs:1.045,1.278417);
\draw[zblue,semithick] (axis cs:2,1.187804) -- (axis cs:2,1.251879) (axis cs:1.955,1.187804) -- (axis cs:2.045,1.187804) (axis cs:1.955,1.251879) -- (axis cs:2.045,1.251879);
\draw[zblue,semithick] (axis cs:3,1.196646) -- (axis cs:3,1.260556) (axis cs:2.955,1.196646) -- (axis cs:3.045,1.196646) (axis cs:2.955,1.260556) -- (axis cs:3.045,1.260556);
\draw[zblue,semithick] (axis cs:4,1.185298) -- (axis cs:4,1.245667) (axis cs:3.955,1.185298) -- (axis cs:4.045,1.185298) (axis cs:3.955,1.245667) -- (axis cs:4.045,1.245667);
\draw[zblue,semithick] (axis cs:5,1.199632) -- (axis cs:5,1.260540) (axis cs:4.955,1.199632) -- (axis cs:5.045,1.199632) (axis cs:4.955,1.260540) -- (axis cs:5.045,1.260540);
\draw[zblue,semithick] (axis cs:6,1.204017) -- (axis cs:6,1.270015) (axis cs:5.955,1.204017) -- (axis cs:6.045,1.204017) (axis cs:5.955,1.270015) -- (axis cs:6.045,1.270015);
\end{axis}
\end{tikzpicture}
\caption{Each step adds to the previous comparison. Bars show 95\% intervals for the multiplier on one plus reactions. All steps use 90,944 posts by 2,303 people.}
\label{rq3:ladder}
\end{figure}
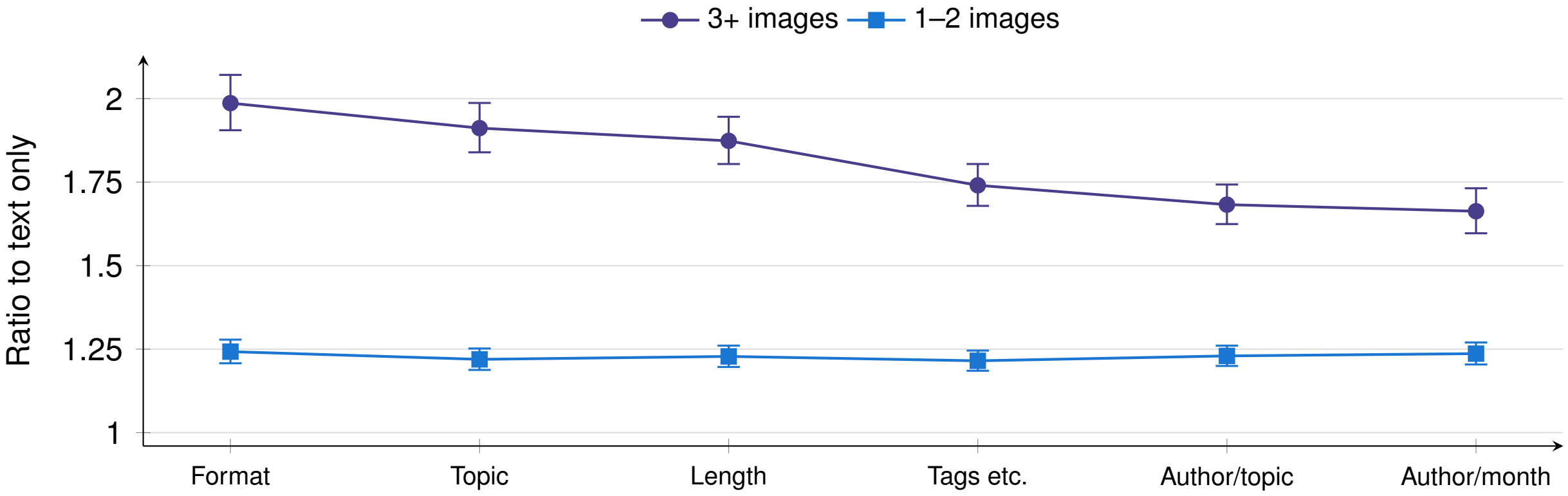

I added length bands, then tags, hashtags, links and question endings. Next I allowed each author's usual reaction count to vary by topic, then also by month. I estimated these two adjustments separately within the final model, without requiring the same topic in the same month. Figure~\ref{rq3:ladder} shows the estimates after each step.

The last comparison gave 1.66$\times$ [1.60, 1.73] for 3+ images, leaving 74.1\% [69.5, 78.7] of the initial log gap. For 1--2 images I found 1.24$\times$ [1.20, 1.27]. The share left, 97.8\% [87.1, 108.5], was consistent with no net change.

I compared formats within each label, accounting for length and text features. Both point estimates were largest for posts labeled event (15,540 posts by 1,849 people): 2.22$\times$ [2.08, 2.37] for 3+ images and 1.53$\times$ [1.44, 1.63] for 1--2. I did not test that ranking, and posts labeled company update were close (4,306 posts by 1,240 people): 1.95$\times$ [1.76, 2.16] and 1.51$\times$ [1.38, 1.65]. Across the four labels outside the occasion group (47,532 posts by 2,195 people), the corresponding estimates were 1.33$\times$ [1.24, 1.43] and 1.16$\times$ [1.12, 1.20]. Posts with 1--2 images showed no clear gap on posts labeled celebratory (3,836 posts by 1,181 people; 1.05$\times$ [0.90, 1.22]).

I paired image and text posts by the same person in the same topic and length band, at most 30 days apart. I took the closest dates first and used each post once. Image posts got more reactions in 58.5\% [56.7, 60.2] of 3,850 pairs from 1,043 people, keeping ties in the denominator. Among 3,747 pairs from 1,023 people where the text post got at least one reaction, the median image-to-text ratio was 1.22$\times$ [1.17, 1.27].

For the three labels I had planned to test, the topic gap also appeared without images. Among 20,041 posts by 1,892 people using text alone, posts labeled personal story got 1.71$\times$ [1.63, 1.80] the reactions of posts labeled industry insight. The estimate for celebratory was 2.14$\times$ [1.89, 2.42] and for hiring 1.66$\times$ [1.55, 1.78]. Posts labeled event, which I had not planned to test here, showed no clear gap without images in an independent rerun (852 posts by 473 people; 0.95$\times$ [0.88, 1.02]).

The model's broad labels were checked on a small sample. An invitation and a recap of a packed conference could both count as events. If authors save images for bigger moments, those moments could account for some or all of the remaining gap. I cannot put a bound on what goes with the image itself. I cannot see the images to tell which are photos. Without view counts, I cannot separate exposure from willingness to react.

\section{What people do with a post}\label{sec:rq4}

Suppose one kind of post gets the same percentage increase in views for every author. If each author's readers react, comment and repost at unchanged rates per view, I would expect all three counts to rise by that percentage. I can test this prediction with raw counts. If it fails, I still cannot rule out views alone.

I compare 90,944 posts by 2,303 people. I account for the other post traits and use person and calendar-month fixed effects. I add one to each count before taking its log. The resulting multipliers compare geometric means, which give less weight to unusually large counts. That extra one matters more for reposts: 49,762 posts had none. I therefore also fit a Poisson model, which compares average counts without adding one. People with no responses of a given kind contribute no information to that comparison.

For each of 21 traits, I compare the comment multiplier with the reaction multiplier. I repeat the comparison for reposts. I use Holm's correction to limit the chance of any false rejection in each set of 42 tests to 5\%. On the log scale, 34 comparisons differ, covering all 21 traits, but adding one can open such gaps even when average counts scale together. On raw counts, 22 differ, covering 18 traits. For PDF posts, posts labeled celebratory and posts tagging a company, the raw counts do not rule out a common factor for the three totals, which is not evidence that one holds.

I also measure the mix directly. I keep the 70,058 posts with at least 10 reactions and give each post equal weight. Of these, 70,047 have a reaction breakdown. On 529 of them the type counts do not sum to the recorded total, and I keep those posts (Appendix~\ref{app:rq4}). This comparison leaves out posts with few reactions, so it can differ from the full sample.

\begin{table}[H]
\centering
\caption{How responses differ across posts by the same person.}\label{rq4:responses}
\setlength{\tabcolsep}{1.2pt}\scriptsize
\begin{tabular*}{\linewidth}{@{\extracolsep{\fill}}lcccccc@{}}
\toprule
Trait & Reactions & Comments & Reposts & \shortstack{Comments\\{per 100}} & \shortstack{Reposts\\{per 100}} & \shortstack{Insightful\\{share}} \\
\midrule
\shortstack[l]{Personal story\\{\scriptsize\vphantom{[0]}}} & \shortstack{{\footnotesize 1.87$\times$}\\{{\scriptsize [1.81, 1.93]}}} & \shortstack{{\footnotesize 1.71$\times$}\\{{\scriptsize [1.65, 1.77]}}} & \shortstack{{\footnotesize 0.90$\times$}\\{{\scriptsize [0.88, 0.91]}}} & \shortstack{{\footnotesize $-$0.05}\\{{\scriptsize [$-$0.68, 0.58]}}} & \shortstack{{\footnotesize $-$1.37}\\{{\scriptsize [$-$1.49, $-$1.25]}}} & \shortstack{{\footnotesize $-$3.02}\\{{\scriptsize [$-$3.19, $-$2.85]}}} \\
\addlinespace[2pt]
\shortstack[l]{Celebratory\\{\scriptsize\vphantom{[0]}}} & \shortstack{{\footnotesize 2.11$\times$}\\{{\scriptsize [2.03, 2.20]}}} & \shortstack{{\footnotesize 1.74$\times$}\\{{\scriptsize [1.65, 1.84]}}} & \shortstack{{\footnotesize 1.51$\times$}\\{{\scriptsize [1.45, 1.58]}}} & \shortstack{{\footnotesize $-$0.91}\\{{\scriptsize [$-$1.44, $-$0.37]}}} & \shortstack{{\footnotesize $-$0.09}\\{{\scriptsize [$-$0.27, 0.09]}}} & \shortstack{{\footnotesize $-$3.65}\\{{\scriptsize [$-$3.82, $-$3.47]}}} \\
\addlinespace[2pt]
\shortstack[l]{Hiring\\{\scriptsize\vphantom{[0]}}} & \shortstack{{\footnotesize 1.83$\times$}\\{{\scriptsize [1.75, 1.91]}}} & \shortstack{{\footnotesize 1.40$\times$}\\{{\scriptsize [1.33, 1.47]}}} & \shortstack{{\footnotesize 1.73$\times$}\\{{\scriptsize [1.65, 1.81]}}} & \shortstack{{\footnotesize $-$1.87}\\{{\scriptsize [$-$2.61, $-$1.13]}}} & \shortstack{{\footnotesize 2.46}\\{{\scriptsize [2.13, 2.79]}}} & \shortstack{{\footnotesize $-$3.68}\\{{\scriptsize [$-$3.85, $-$3.50]}}} \\
\midrule
\shortstack[l]{1,500+ chars.\\{\scriptsize\vphantom{[0]}}} & \shortstack{{\footnotesize 1.36$\times$}\\{{\scriptsize [1.31, 1.41]}}} & \shortstack{{\footnotesize 1.48$\times$}\\{{\scriptsize [1.43, 1.53]}}} & \shortstack{{\footnotesize 1.36$\times$}\\{{\scriptsize [1.32, 1.40]}}} & \shortstack{{\footnotesize 1.94}\\{{\scriptsize [1.30, 2.57]}}} & \shortstack{{\footnotesize 0.89}\\{{\scriptsize [0.72, 1.07]}}} & \shortstack{{\footnotesize 1.69}\\{{\scriptsize [1.52, 1.86]}}} \\
\addlinespace[2pt]
\shortstack[l]{Ends with ?\\{\scriptsize\vphantom{[0]}}} & \shortstack{{\footnotesize 0.87$\times$}\\{{\scriptsize [0.84, 0.90]}}} & \shortstack{{\footnotesize 1.04$\times$}\\{{\scriptsize [1.01, 1.08]}}} & \shortstack{{\footnotesize 0.95$\times$}\\{{\scriptsize [0.93, 0.98]}}} & \shortstack{{\footnotesize 3.50}\\{{\scriptsize [2.48, 4.53]}}} & \shortstack{{\footnotesize $-$0.03}\\{{\scriptsize [$-$0.23, 0.18]}}} & \shortstack{{\footnotesize 0.45}\\{{\scriptsize [0.23, 0.67]}}} \\
\addlinespace[2pt]
\shortstack[l]{Link in text\\{\scriptsize\vphantom{[0]}}} & \shortstack{{\footnotesize 0.81$\times$}\\{{\scriptsize [0.78, 0.83]}}} & \shortstack{{\footnotesize 0.78$\times$}\\{{\scriptsize [0.76, 0.80]}}} & \shortstack{{\footnotesize 1.09$\times$}\\{{\scriptsize [1.07, 1.12]}}} & \shortstack{{\footnotesize $-$1.74}\\{{\scriptsize [$-$2.10, $-$1.38]}}} & \shortstack{{\footnotesize 1.05}\\{{\scriptsize [0.89, 1.22]}}} & \shortstack{{\footnotesize $-$0.05}\\{{\scriptsize [$-$0.15, 0.04]}}} \\
\midrule
\shortstack[l]{Link card\\{\scriptsize\vphantom{[0]}}} & \shortstack{{\footnotesize 0.69$\times$}\\{{\scriptsize [0.67, 0.71]}}} & \shortstack{{\footnotesize 0.66$\times$}\\{{\scriptsize [0.64, 0.68]}}} & \shortstack{{\footnotesize 1.10$\times$}\\{{\scriptsize [1.07, 1.12]}}} & \shortstack{{\footnotesize $-$4.25}\\{{\scriptsize [$-$4.79, $-$3.71]}}} & \shortstack{{\footnotesize 1.67}\\{{\scriptsize [1.46, 1.88]}}} & \shortstack{{\footnotesize 0.08}\\{{\scriptsize [$-$0.09, 0.25]}}} \\
\addlinespace[2pt]
\shortstack[l]{3+ images\\{\scriptsize\vphantom{[0]}}} & \shortstack{{\footnotesize 1.74$\times$}\\{{\scriptsize [1.68, 1.80]}}} & \shortstack{{\footnotesize 1.23$\times$}\\{{\scriptsize [1.18, 1.28]}}} & \shortstack{{\footnotesize 1.07$\times$}\\{{\scriptsize [1.04, 1.10]}}} & \shortstack{{\footnotesize $-$3.46}\\{{\scriptsize [$-$4.09, $-$2.82]}}} & \shortstack{{\footnotesize $-$0.73}\\{{\scriptsize [$-$0.91, $-$0.55]}}} & \shortstack{{\footnotesize $-$0.78}\\{{\scriptsize [$-$0.92, $-$0.63]}}} \\
\addlinespace[2pt]
\shortstack[l]{1--2 images\\{\scriptsize\vphantom{[0]}}} & \shortstack{{\footnotesize 1.22$\times$}\\{{\scriptsize [1.19, 1.25]}}} & \shortstack{{\footnotesize 0.97$\times$}\\{{\scriptsize [0.94, 1.00]}}} & \shortstack{{\footnotesize 1.07$\times$}\\{{\scriptsize [1.05, 1.09]}}} & \shortstack{{\footnotesize $-$3.04}\\{{\scriptsize [$-$3.52, $-$2.55]}}} & \shortstack{{\footnotesize 0.04}\\{{\scriptsize [$-$0.08, 0.17]}}} & \shortstack{{\footnotesize $-$0.37}\\{{\scriptsize [$-$0.48, $-$0.25]}}} \\
\addlinespace[2pt]
\shortstack[l]{Video\\{\scriptsize\vphantom{[0]}}} & \shortstack{{\footnotesize 1.16$\times$}\\{{\scriptsize [1.11, 1.21]}}} & \shortstack{{\footnotesize 1.01$\times$}\\{{\scriptsize [0.97, 1.05]}}} & \shortstack{{\footnotesize 1.32$\times$}\\{{\scriptsize [1.27, 1.37]}}} & \shortstack{{\footnotesize $-$2.46}\\{{\scriptsize [$-$3.12, $-$1.80]}}} & \shortstack{{\footnotesize 1.18}\\{{\scriptsize [0.96, 1.39]}}} & \shortstack{{\footnotesize $-$0.72}\\{{\scriptsize [$-$0.87, $-$0.56]}}} \\
\bottomrule
\end{tabular*}
\par\smallskip\raggedright\footnotesize The first three columns give multipliers for counts plus one (90,944 posts). Adding one pulls the multipliers of sparse counts such as reposts toward one, so gaps between these three columns are not a test of a common factor. The next two columns give changes per 100 reactions (70,058 posts with at least 10 reactions). The last gives changes in percentage points (70,047 posts). Brackets give pointwise 95\% intervals clustered by person. References are text only, industry insight, fewer than 300 characters and absence of the indicated flag. A link in text excludes link cards.
\end{table}

I find more reactions and fewer reposts for posts labeled personal story than for the same author's posts labeled industry insight. The multipliers are 1.87$\times$ [1.81, 1.93] for one plus reactions and 0.90$\times$ [0.88, 0.91] for one plus reposts. Among posts meeting the cutoff, the difference is $-$1.37 [$-$1.49, $-$1.25] reposts per 100 reactions. Dividing the raw repost multiplier by the raw reaction multiplier gives 0.38$\times$ [0.30, 0.48]. Suppose personal stories get more views for authors whose readers often react but rarely repost, and fewer views for authors whose readers often repost. Reactions could rise and reposts fall without any change in how often each author's readers respond per view (Appendix~\ref{app:rq4}).

My guess is that people reshare what is useful to pass on under their own name, and a personal story is not that, whether it is about family or work. A rival reading is that the feed shows family posts to friends and relatives who react but do not repost, which would put most of the gap on family and life posts. In an exploratory check that was not pre-registered, I had a language model sort the 13{,}379 posts labeled personal story into family or life (1{,}921), work or career (8{,}866) and unclear (2{,}592). On a random 100 its labels matched a second model's read on 86, and no person has checked them. With the same comparison, work stories still show a large gap: 0.34$\times$ [0.27, 0.43] against industry insight, close to the 0.38$\times$ for all personal stories. Family and life stories give 0.28$\times$ [0.19, 0.41]. The ratio between the two is 0.82$\times$ [0.54, 1.25], so I cannot tell whether family posts have a larger gap, but a gap carried only by family posts does not fit these numbers.

Among posts with at least 10 reactions, those ending in a question mark have 3.50 [2.48, 4.53] more comments per 100 reactions. The raw comment multiplier is 0.95$\times$ [0.87, 1.05], consistent with no change, and the count-plus-one multiplier in Table~\ref{rq4:responses} is 1.04$\times$ [1.01, 1.08], so the direction for comment counts is unsettled. The raw reaction multiplier is 0.81$\times$ [0.75, 0.89]. Dividing the comment multiplier by the reaction multiplier gives 1.17$\times$ [1.07, 1.29], evidence against equal scaling. The higher rate reflects fewer reactions with about as many comments.

Among posts with at least 10 reactions, the share marked \emph{insightful} is 1.69 [1.52, 1.86] percentage points higher for posts of 1,500 or more characters than for posts under 300. For posts labeled celebratory, where the raw counts do not rule out a common factor (Appendix~\ref{app:rq4}), the share marked \emph{celebrate} is 8.99 [8.63, 9.36] points higher. More views alone could bring a post above the 10-reaction cutoff. That could change which posts I compare, even if the mix of reactions on each post stayed the same.

These differences in shares and rates keep their direction in each company half, in 2025 and 2026 separately, and among posts read at least 30 days after posting (Appendix~\ref{app:rq4}). A model assigned the topic labels. I have no view counts or viewer identities. These are associations: different people may have seen different kinds of posts.

\section{Account size}\label{sec:rq5}
I have a current follower count for 637 of 2,303 authors. They wrote 30,244 posts. I took each person's median reactions per post, then the median across people. That gave 50.50 [45.50, 55.00] reactions for authors with counts and 25.25 [23.50, 27.00] for the 1,666 others. Authors with counts more often held leadership roles and worked at companies with fewer employees (Appendix~\ref{app:rq5}). I would not generalize their results to everyone.

Six authors with counts had a median of zero, so I could take logs for 631 authors (29,960 posts). I regressed log median reactions on log followers, weighting authors equally. The slope was 0.57 [0.51, 0.63]. Twice as many followers went with 1.48$\times$ [1.42, 1.54] the median reactions. Without follower histories I cannot estimate what happens as one person's audience grows.

I calculated each author's median reactions per 1,000 current followers. Across authors, the median was 11.4 [9.9, 13.1] in the bottom third (up to 4,387 followers), 7.4 [6.4, 8.0] in the middle and 4.4 [3.7, 5.1] in the top third (over 11,662). I cannot tell whether the people reacting were followers.

I then compared posts by the same author, accounting for calendar month. I estimated how 12 traits related to reactions in each group. Multipliers apply to one plus reactions. Brackets give 95\% intervals. I also grouped authors by median reactions on their first half of posts (lower third up to 18, upper third over 51). For this model I used only the 46,045 later posts. Table~\ref{rq5:traits} gives four of the 12 traits.

\begin{table}[H]
\centering
\scriptsize
\setlength{\tabcolsep}{3pt}
\caption{Within-author multipliers by personal followers and earlier reactions. I show the four traits that passed the corrected test in the most groupings, counting all five groupings in this section. Celebratory and link card passed only in the role and company groupings, which are not shown here. Two traits that passed for earlier reactions, 3+ images and 1,500+ characters, are in Appendix~\ref{app:rq5}. The last column tests the difference between thirds.}\label{rq5:traits}
\begin{tabular}{llrrr}
\toprule
Trait & Grouped by & Lower third & Upper third & Holm $p$ \\
\midrule
Link in text & Followers & 0.86$\times$ [0.79, 0.94] & 0.85$\times$ [0.79, 0.91] & 1.000 \\
 & Earlier reactions & 0.72$\times$ [0.67, 0.78] & 0.83$\times$ [0.80, 0.87] & 0.009 \\
Celebratory & Followers & 1.83$\times$ [1.58, 2.11] & 2.15$\times$ [1.97, 2.35] & 0.375 \\
 & Earlier reactions & 1.91$\times$ [1.74, 2.09] & 2.19$\times$ [2.05, 2.35] & 0.098 \\
Link card & Followers & 0.69$\times$ [0.63, 0.75] & 0.69$\times$ [0.63, 0.75] & 1.000 \\
 & Earlier reactions & 0.64$\times$ [0.59, 0.70] & 0.73$\times$ [0.68, 0.78] & 0.133 \\
Tags a person & Followers & 1.20$\times$ [1.14, 1.27] & 1.01$\times$ [0.95, 1.08] & $<0.001$ \\
 & Earlier reactions & 1.40$\times$ [1.31, 1.50] & 1.02$\times$ [0.98, 1.06] & $<0.001$ \\
\bottomrule
\end{tabular}
\end{table}

I applied Holm's correction for 12 tests separately for each grouping. At 5\%, 1 difference passed for personal followers and 4 for earlier reactions (tagging a person, a link in text, 3+ images and 1,500+ characters; Appendix~\ref{app:rq5}). Only tagging a person passed for both, with a larger multiplier in each lower third. The upper-to-lower ratios were 0.84$\times$ [0.77, 0.91] by followers and 0.73$\times$ [0.67, 0.79] by earlier reactions. The follower result missed the corrected cutoff in 2025 and in one company half. The earlier-reaction result passed in both years and both halves.

I found 7 differences by leadership role (90,944 posts), 5 by employee count (82,648 posts) and 5 by company page followers (88,769 posts). For posts labeled celebratory versus industry insight, the multiplier was higher for leaders than for other authors. It was lower at companies with more page followers, even in each company half and each year. Only tagging a person and posts labeled hiring pointed the same way across all five groupings. Hiring passed none of the tests. These data cannot settle which traits go with more reactions for larger accounts in general.

\section{More people or more posts}\label{sec:rq7}

A company can add posts in two ways: the same person posts more often, or more of its people post. If a team were worth more than the sum of its people, as a network argument like Metcalfe's law suggests \citep{metcalfe2013}, a post would get more reactions when teammates also post. If teammates competed for one audience, it would get fewer. I compare each post with the same person's other posts.

For the timing comparison I find each person's first and last post in their full observed history. I search all 229{,}559 posts, including quote reposts and posts whose counts I read less than 14 days after posting. Of the 4{,}606 first and last posts by the 2{,}303 authors in my main sample, only 1{,}754 first posts and 322 last posts are in that sample. Removing those 2{,}076 from 90{,}944 leaves 88{,}868 original posts by the same authors at 586 companies.

For each one I look for other original posts less than 24 hours before or after it, by the same person or by a teammate (another tracked person at the same company), among 179{,}407 originals by 21{,}258 tracked people. Nearby quote reposts are flagged separately. I add weekday and hour bands to the standard model and cluster intervals by company. Multipliers compare geometric means of one plus reactions.

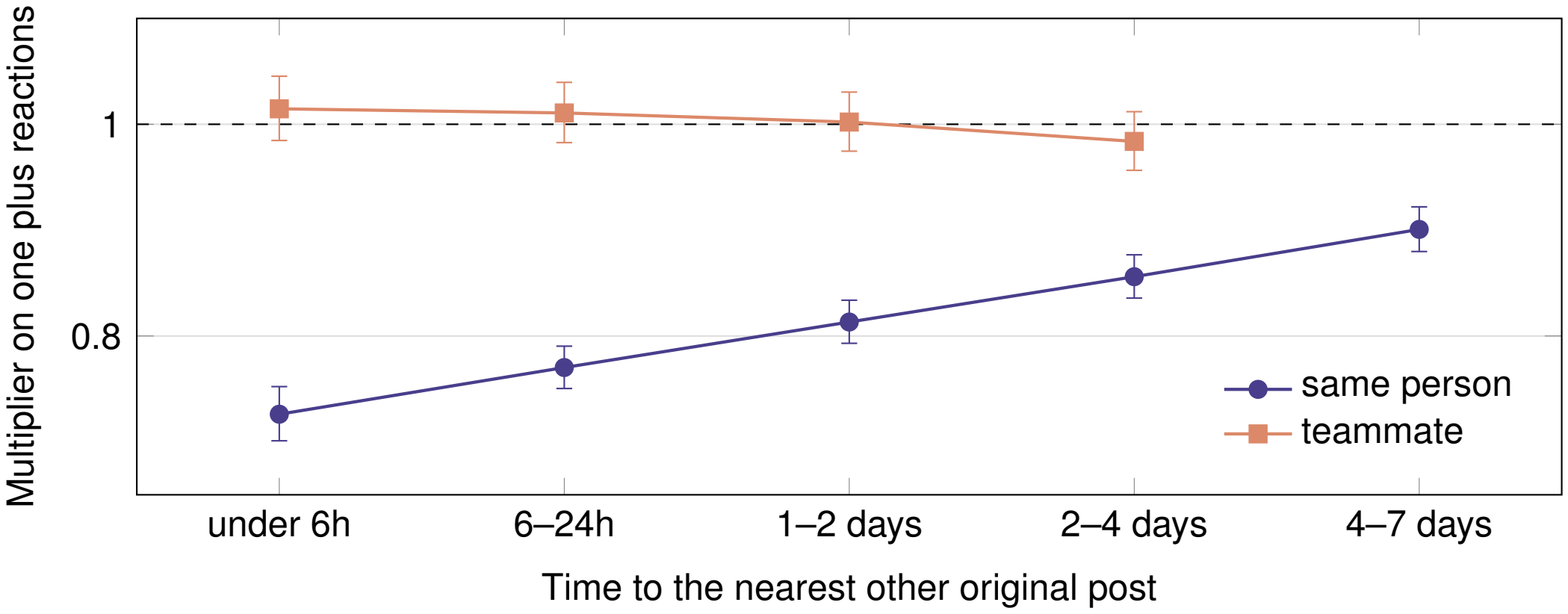
\begin{figure}[H]
\centering
\begin{tikzpicture}
\begin{axis}[
  width=0.86\linewidth, height=5.8cm,
  xmin=0.5, xmax=5.5, ymin=0.65, ymax=1.10,
  xtick={1,2,3,4,5},
  xticklabels={under 6h, 6--24h, 1--2 days, 2--4 days, 4--7 days},
  xlabel={Time to the nearest other original post},
  ylabel={Multiplier on one plus reactions},
  ymajorgrids, grid style={gray!25},
  legend style={at={(0.98,0.06)}, anchor=south east, draw=none, font=\sffamily\small},
  legend cell align=left,
  tick label style={font=\sffamily\small}, label style={font=\sffamily\small},
]
\addplot[black, dashed, domain=0.5:5.5, samples=2, forget plot] {1};
\addplot[zpurple, thick, mark=*, mark size=2pt, error bars/.cd, y dir=both, y explicit]
  table[row sep=\\, x=x, y=y, y error plus=ep, y error minus=em] {x y ep em\\
1 0.7261 0.0261 0.0251\\
2 0.7702 0.0202 0.0198\\
3 0.8132 0.0206 0.0201\\
4 0.8560 0.0207 0.0202\\
5 0.9007 0.0213 0.0209\\
};
\addlegendentry{same person}
\addplot[zorange, thick, mark=square*, mark size=2pt, error bars/.cd, y dir=both, y explicit]
  table[row sep=\\, x=x, y=y, y error plus=ep, y error minus=em] {x y ep em\\
1 1.0146 0.0308 0.0299\\
2 1.0107 0.0289 0.0280\\
3 1.0021 0.0283 0.0275\\
4 0.9838 0.0281 0.0273\\
};
\addlegendentry{teammate}
\end{axis}
\end{tikzpicture}
\caption{Time to the nearest other original post on either side of 88{,}868 posts. For the same person the reference is no other original within seven days; the first point starts at ten minutes, and I report shorter gaps in Appendix~\ref{app:rq7}. For teammates the reference is no original within four days and the first point includes all gaps under six hours. Bars show 95\% intervals.}
\label{rq7:fig}
\end{figure}

Of these posts, 36\% have another original by the same person nearby. Against posts without one, they get 0.88$\times$ [0.86, 0.89]. A teammate's original is nearby for 59\%, and I find no clear difference for them: 1.01$\times$ [0.99, 1.03] (Holm-adjusted $p=0.18$ over four flags). In Figure~\ref{rq7:fig} the same-person estimate rises from 0.73$\times$ [0.70, 0.75] at ten minutes to six hours to 0.90$\times$ [0.88, 0.92] at four to seven days, and all four teammate intervals include 1. Four or more teammates posting nearby is also inconclusive at 1.02$\times$ [0.98, 1.06]. A placebo flag for the company ranked next by post count gives 0.99$\times$ [0.97, 1.01].

Table~\ref{rq7:tab} compares 17{,}716 sample posts in weeks with one or two tracked originals at the company. Against one-original weeks, a post gets 0.91$\times$ [0.88, 0.94] when the same person wrote both and an inconclusive 1.02$\times$ [0.99, 1.06] when two people did. Compared directly, a post in the one-person arrangement gets 0.89$\times$ [0.86, 0.92] of a post in the two-person one.

Posting more often still goes with a higher weekly total. In 45{,}957 person-weeks, two-post weeks total 1.92$\times$ [1.88, 1.96] the reactions of the same person's one-post weeks, and three-post weeks 2.73$\times$ [2.65, 2.82]. A separate model of 86{,}143 posts gives per-post estimates of 0.90$\times$ [0.89, 0.92] and 0.83$\times$ [0.82, 0.85]. The two are different measures and need not multiply out.

The same-person estimate moves toward 1 under stricter comparisons: 0.93$\times$ [0.92, 0.95] within person and month and 0.96$\times$ [0.94, 0.98] within person and week. When I also match format and topic label it is 0.965$\times$ [0.936, 0.995] (26{,}236 posts). People may post more often when they have smaller things to say, so most of the gap may reflect the kind of week. Within the same company and week the teammate estimate is slightly positive at 1.04$\times$ [1.01, 1.06]. Across the 58 per-post teammate estimates I ran, each covering a day or a week around a post, values run from 0.98$\times$ to 1.09$\times$. Of their intervals, 49 include 1, nine lie above it and none below. They are versions of one comparison on the same posts. Slower effects over months are outside these tests. Across the 589 of all 748 benchmark companies with a known employee count, the people the benchmark tracks are a median 10\% [9\%, 12\%] of employees, and I cannot tell how missing colleagues affect the comparison.

To see what happened over several months, I ran an exploratory check that was not pre-registered. I used the second source's posting histories (Section~\ref{sec:data}) from January 2021 through October 2026: 121{,}466 posts by 1{,}222 people at 543 companies. Whenever someone posted after six silent months, I looked at that month and the next five. I counted a start if they posted at least four times in total across at least three of those months. I found 585 such starts at 230 companies.

For each start I compared the two halves of a 12-month window: the six months before the start and the six beginning with it. I used 40 comparison companies where I saw no one start or restart in that window, counting even one post after six silent months. I accounted for differences by company and calendar month. The starter averaged 138 reactions a month [101, 201]. Adding the change for coworkers who posted in the six months before, relative to the comparison companies, gives 185 a month [119, 265], or 1.34$\times$ the starter's own [1.005, 1.74].

In 194 windows, someone else who was silent throughout the first six months posted in the second six. Counting their reactions brings the estimate across all 585 windows to 1.53$\times$ [1.18, 1.99]. In another 202 windows I saw starts or restarts after six silent months among coworkers already in the total. These occurred in the first half only in 146 windows, in the second half only in 30 and in both halves in 26. In 10 more windows I saw no other start, but I could not check all six months before the window began.

That leaves 179 windows at 141 companies with enough history to check and no other start or restart. For those windows I get 1.16$\times$ [0.62, 1.56], too wide to tell an extra gain from none. In 79 of the 136 cases with a recorded job start, the person began posting before that date, so I treat these as starts or restarts of posting, not as hires. The histories cover only the tracked part of each company, and a company where several people start posting at once may be changing in other ways, so this does not show that one more poster raises what the others get.

At 259 companies with at least three sample authors, the median colleague's typical post (geometric mean of one plus reactions) gets 0.28$\times$ [0.25, 0.31] that of the author with the highest one, and the author with the most reactions holds a median 46\% [43\%, 49\%] of the company's sample reactions. I do not observe views or who reacted. These comparisons cannot tell a company which author would get more reactions on its next post. Imagine AI sells software for teams that post on LinkedIn, so I have a stake in this result.

\begin{table}[H]
\centering
\small
\setlength{\tabcolsep}{3pt}
\begin{tabular}{@{}p{.52\linewidth}p{.22\linewidth}p{.21\linewidth}@{}}
\toprule
Comparison & Multiplier [95\% interval] & Sample \\
\midrule
Same person posts another original within 24h & 0.88 [0.86, 0.89] & 88{,}868 posts \\
Same person posts 2+ other originals within 24h & 0.81 [0.79, 0.84] & \\
A teammate posts an original within 24h & 1.01 [0.99, 1.03] & \\
4+ teammates post an original within 24h & 1.02 [0.98, 1.06] & \\
Placebo: another company posts an original within 24h & 0.99 [0.97, 1.01] & \\
Two tracked originals that week, both by this person & 0.91 [0.88, 0.94] & 17{,}716 posts \\
Two tracked originals that week, one by a teammate & 1.02 [0.99, 1.06] & \\
Weekly total, two posts against one & 1.92 [1.88, 1.96] & 45{,}957 person-weeks \\
Weekly total, three posts against one & 2.73 [2.65, 2.82] & \\
Weekly total, four or five posts against one & 3.69 [3.56, 3.84] & \\
\bottomrule
\end{tabular}
\caption{Multipliers on one plus reactions. Rows 1 to 5 compare sample posts with and without a nearby original from the indicated source; the reference for each count is zero. Rows 6 and 7 compare sample posts with the company's only tracked original in a week. Rows 8 to 10 compare a person's weekly totals with their one-post weeks. Person and month fixed effects, intervals clustered by company.}
\label{rq7:tab}
\end{table}

\section{2021 to 2026}\label{sec:rq6}

People in this sample post differently than they did in 2021. I went back through 125,052 posts written from 2021 to 2026 by 1,223 people at the benchmark companies. In 2021, 55.5\% of posts had hashtags, 44.4\% carried a link card and the median post ran 298 characters. In 2026 the figures are 17.7\%, 12.7\% and 776 characters.

\begin{figure}[H]
\centering
\begin{tikzpicture}
\begin{axis}[
  width=0.95\linewidth, height=6.4cm,
  xmin=2020.5, xmax=2026.5,
  xtick={2021,2022,2023,2024,2025,2026},
  xticklabels={2021,2022,2023,2024,2025,2026},
  ymin=-0.80, ymax=1.02,
  ytick={-0.6931,-0.2877,0,0.4055,0.6931,0.9163},
  yticklabels={0.5,0.75,1,1.5,2,2.5},
  xlabel={Year posted}, ylabel={Multiplier on one plus reactions},
  tick label style={font=\sffamily\footnotesize}, label style={font=\sffamily\footnotesize},
  ymajorgrids, grid style={black!12},
  legend style={at={(0.5,-0.24)}, anchor=north, legend columns=-1, draw=none, font=\sffamily\footnotesize, /tikz/every even column/.append style={column sep=0.6em}},
]
\draw[black, dashed] (axis cs:2020.5,0) -- (axis cs:2026.5,0);
\addplot[zpurple, mark=*, mark size=1.7pt, line width=0.7pt, error bars/.cd, y dir=both, y explicit] coordinates {(2020.84,0.7009) +- (0,0.2343) (2021.84,0.6800) +- (0,0.1455) (2022.84,0.6220) +- (0,0.1032) (2023.84,0.6724) +- (0,0.0859) (2024.84,0.6057) +- (0,0.0684) (2025.84,0.6559) +- (0,0.0759)};
\addlegendentry{3+ images}
\addplot[zblue, mark=square*, mark size=1.7pt, line width=0.7pt, error bars/.cd, y dir=both, y explicit] coordinates {(2020.92,0.4087) +- (0,0.1215) (2021.92,0.3391) +- (0,0.0910) (2022.92,0.2986) +- (0,0.0743) (2023.92,0.2350) +- (0,0.0645) (2024.92,0.2389) +- (0,0.0439) (2025.92,0.3183) +- (0,0.0672)};
\addlegendentry{1-2 images}
\addplot[black!55, mark=triangle*, mark size=1.7pt, line width=0.7pt, error bars/.cd, y dir=both, y explicit] coordinates {(2021.00,-0.0253) +- (0,0.0869) (2022.00,-0.0827) +- (0,0.0621) (2023.00,-0.0783) +- (0,0.0608) (2024.00,-0.1087) +- (0,0.0480) (2025.00,-0.1140) +- (0,0.0520) (2026.00,-0.0579) +- (0,0.0513)};
\addlegendentry{Hashtags}
\addplot[black, mark=diamond*, mark size=1.7pt, line width=0.7pt, error bars/.cd, y dir=both, y explicit] coordinates {(2021.08,-0.3306) +- (0,0.1549) (2022.08,-0.4499) +- (0,0.1582) (2023.08,-0.4340) +- (0,0.1251) (2024.08,-0.3483) +- (0,0.0950) (2025.08,-0.2435) +- (0,0.0668) (2026.08,-0.2450) +- (0,0.0555)};
\addlegendentry{Ends with ``?''}
\addplot[zorange, mark=o, mark size=1.7pt, line width=0.7pt, error bars/.cd, y dir=both, y explicit] coordinates {(2021.16,-0.4011) +- (0,0.1269) (2022.16,-0.5484) +- (0,0.1290) (2023.16,-0.3393) +- (0,0.0954) (2024.16,-0.4177) +- (0,0.0751) (2025.16,-0.3901) +- (0,0.0584) (2026.16,-0.2712) +- (0,0.0745)};
\addlegendentry{Link card}
\end{axis}
\end{tikzpicture}
\caption{Multipliers on one plus reactions by year, with 95\% intervals. Each year is its own model with person and calendar-month fixed effects, on people with 10 or more posts that year (9,479 posts by 269 people in 2021, 31,714 posts by 877 people in 2026). Image and link card rows are against the same person's text-only posts, which here include PDF documents the source cannot see; hashtag and question rows are against posts without them. The vertical axis is on a log scale.}\label{rq6:fig:byyear}
\end{figure}
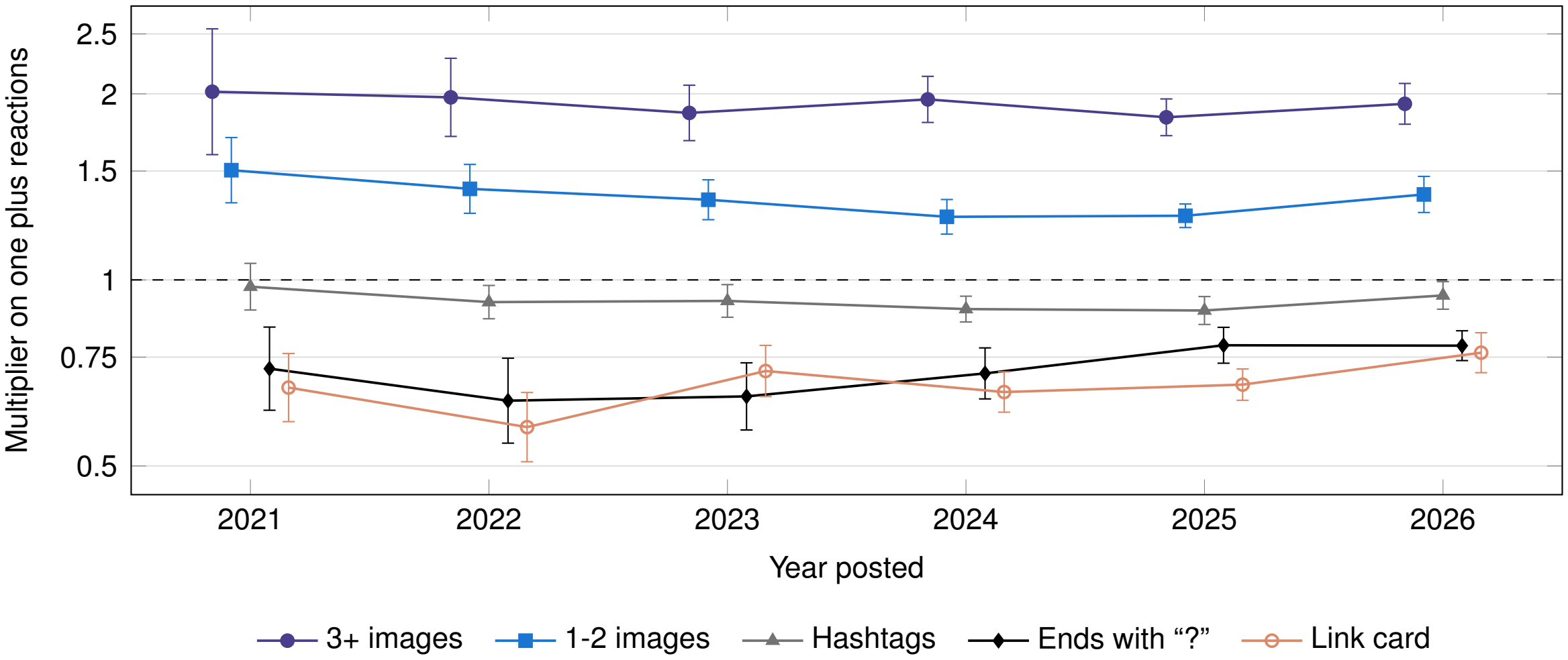

The rows point the same way in both periods (Figure~\ref{rq6:fig:byyear}). All ten rows of the no-topic model have their estimate on the same side of 1 in 2021-22 and in 2025-26, and for eight of them both intervals exclude 1. Posts with three or more images got 2.07$\times$ [1.80, 2.38] the reactions of the same person's text-only posts (which in this sample include PDFs) in 2021-22 and 1.91$\times$ [1.80, 2.02] in 2025-26. Link cards got 0.62$\times$ [0.56, 0.68] and 0.71$\times$ [0.67, 0.75]. In one model of both periods (80,057 posts by 1,037 people, counting the years in which a person posted 10 or more times; 340 people are in both periods), none of the ten changes passes a Holm correction (smallest adjusted $p$ = 0.12). That is not the same as no change. For five rows the interval for the change is too wide to rule one out, and an exploratory joint test rejects that all ten stayed the same, as it also does between 2025 and 2026 (Appendix~\ref{app:rq6}). In 43 of 60 trait-by-year cells the comment and reaction intervals both lie above 1 or both lie below it.

The sizes are less settled. Among the 266 people with five or more posts in every year (31,427 posts in the two periods), four of the ten rows moved toward 1 after Holm. The largest is for posts of 1,500 characters or more, from 1.83$\times$ [1.58, 2.12] to 1.39$\times$ [1.27, 1.51] (ratio 0.76 [0.64, 0.90]). The evidence is mixed. In the main sample the same ratio is 0.82 [0.70, 0.96], which does not pass Holm, and in an exploratory check that ranks each post among the same person's posts that year, no change passes in either sample. How well a person's other posts that year predict a held-out post changed little. The $R^2$ is 0.67 [0.61, 0.72] in 2021 and 0.62 [0.58, 0.66] in 2026, and the change from 2021-22 to 2025-26 is $-$0.02 [$-$0.08, 0.04].

These people are at the benchmark companies in 2026, and every count was read in December 2026, so old posts had years to collect reactions and deleted posts are gone. Without topic labels, I cannot tell whether the occasions that images go with changed. I do not observe what LinkedIn's feed did. Appendix~\ref{app:rq6} has the tables.

\section{Related work}\label{sec:related}

\paragraph{The person and the post.} Popularity is hard to predict before a post goes out \citep{salganik2006experimental,martin2016limits}. On Twitter, the accounts behind large cascades tend to be accounts whose earlier posts also spread \citep{bakshy2011influencer}. Reaction counts are heavy-tailed, as is common when many small effects multiply \citep{limpert2001lognormal,mitzenmacher2004brief}. In this sample the median post has 32 reactions and the mean is 92.5, and in Neo Lee's study of Y Combinator founders each person's reactions follow their own curve \citep{lee2026distribution}. Comparing one account's posts with another's therefore mixes the gap between the accounts with the difference between the posts. In the main comparisons here each person's posts are compared only with their own other posts, using person fixed effects \citep{guimaraes2010simple}, in the spirit of designs that hold the author or the content fixed \citep{lakkaraju2013name,tan2014wording}.

\paragraph{What makes posts popular.} Much of the work on brand posts studies consumer brands. Posts with video tend to draw more likes \citep{devries2012popularity,sabate2014factors}, and in one of these studies images did too \citep{sabate2014factors}, although in one sample vividness raised shares but not likes \citep{tafesse2015content}, and the effect of an image depends on its quality and content \citep{bakhshi2014faces,li2020picture}. Content that stirs high-arousal emotion is shared more \citep{berger2012viral}, brand posts with humor and emotion draw more likes, comments and shares \citep{lee2018advertising}, and the same feature can move likes, comments and shares differently \citep{cvijikj2013online}. Stories can transport readers and shift what they believe \citep{green2000transportation,vanlaer2014extended}, and much of what people post is about themselves \citep{naaman2010about}.

\paragraph{B2B companies and their people.} B2B companies adopt and use social media differently from consumer brands \citep{michaelidou2011usage,swani2014tweets,siamagka2015determinants,salo2017social,swani2017messages,iankova2019comparison}. Their employees also post about work on their own accounts \citep{vanzoonen2014employees}, companies try to turn this into advocacy programs \citep{dreher2014social,thelen2020advocacy}, and employees' awareness of how they affect the company's reputation has been studied, including through social media \citep{helm2011employees,schaarschmidt2020social}. Executives use social media to build relationships with the public \citep{men2016ceos,heavey2020strategic}. Among LinkedIn users, posting about work in groups and adding contacts strategically went with better access to information \citep{utz2016linkedin}, and in one survey, how often people used the site predicted career benefits while their number of contacts did not \citep{davis2020networking}. Why more posters would help a company is less clear. Hearing the same thing from several contacts can matter for adoption \citep{centola2007complex,centola2010spread,romero2011differences}, how many separate groups those contacts come from can matter more than their number \citep{ugander2012structural}, and much new information still travels through many weak ties \citep{bakshy2012role}.

\paragraph{Cadence and attention.} Posting more often may mean competing for limited attention, partly with one's own earlier posts. Attention to an item fades quickly \citep{wu2007novelty}, visibility in a feed decays as new items arrive \citep{hodas2012visibility}, and items compete for a fixed pool of attention \citep{weng2012competition}. Timing also matters for brand posts \citep{sabate2014factors}, and \citet{kanuri2018scheduling} use time-of-day effects to schedule a newspaper's Facebook posts. Early reactions shape later ones \citep{muchnik2013social}, and early growth helps predict final size \citep{szabo2010predicting,cheng2014cascades}. In Section~\ref{sec:rq7} a person's posts get fewer reactions each when they land close together, though most of that gap goes away within the same week.

\paragraph{Feeds, metrics and reruns.} Users form folk theories about how feeds rank posts \citep{eslami2015reasoning,eslami2016folk,devito2017algorithms}, and people who post for a living play a visibility game with the ranking \citep{bucher2012want,bishop2019managing,cotter2019playing}. Platforms can run large experiments on their own systems \citep{xu2015infrastructure}, such as Twitter's long-running test of its ranked feed \citep{huszar2022algorithmic} and LinkedIn's tests of its connection suggestions \citep{rajkumar2022causal}, and this paper has no such experiment. Marketing research has asked how engagement relates to business results \citep{hoffman2010roi,rishika2013effect,peters2013metrics,kumar2016social}, and replication research explains why first estimates tend to shrink \citep{ioannidis2008inflated,gelman2014beyond,osc2015reproducibility,camerer2018replicability}. Some of the numbers here are reruns of my own earlier ones. Most of them shrank, though the cause here was a coding error (Section~\ref{sec:data}) and not the usual shrinkage.

\section{Limits of this data}\label{sec:limits}

\paragraph{No views.} I see reactions, comments and reposts. I do not see how many people were shown a post, who they were or who reacted. A higher reaction count could come from more people seeing a post, from different people seeing it, or from people responding more once they see it. Section~\ref{sec:rq4} tests whether the counts change in proportion. If the counts change by different percentages, I still cannot rule out views alone. Some authors could gain views while others lose them.

\paragraph{Observational.} Nothing here was an experiment, so this data cannot say what causes what. A person chooses when to add a photo or tell a personal story, and those choices go with things I cannot record, such as how much the news matters to the people who follow them. Comparing a person with themselves removes stable differences between accounts. It does not remove differences between that person's occasions.

\paragraph{Coverage.} The sample is people at a curated set of B2B companies, most of them technology startups, who have at least 10 qualifying posts. It leaves out people who rarely post, and it holds more posts from 2026 than from 2025. How many people the benchmark tracks varies a lot by company, and there is no lifetime or platform-wide data. At one customer, I ran all 37 account executives and 3 sales leads through the benchmark and found that only 2 of them had been tracked before, neither with any posts in the data, so that company's numbers were mostly its marketing team plus one executive. Feeds also change over time, sometimes in ways users notice and push back on \citep{devito2017algorithms}, and I cannot tell whether or when a change to LinkedIn's feed moved any number here.

\paragraph{Reactions are not results.} Reactions are a top-of-funnel signal, not leads or revenue. In one retailer's data, firm posts on social media raised customer spending \citep{kumar2016social}, and work on social media metrics argues that measures should fit the marketing goal \citep{hoffman2010roi,peters2013metrics}. This paper does not link reactions to pipeline or sales. Treating reactions as the goal can also make them a worse measure \citep{strathern1997improving,manheim2018goodhart}.

\paragraph{Model choices and labels.} The outcome is $\ln(1+\text{reactions})$, so the multipliers depend on how the outcome is scaled and are not exact percentage changes \citep{chen2024logs}. A Poisson model of the raw counts \citep{silva2006log} compares average counts, so posts with very many reactions count for more. In it no row has an interval entirely on the other side of 1, some sizes change, and three rows no longer show a clear gap. Posts labeled customer highlight go from 1.08$\times$ [1.04, 1.12] to 0.95$\times$ [0.85, 1.05], and the intervals for posts labeled event and for posts that tag a person include 1 (Section~\ref{sec:rq2}). Language models are now common text annotators \citep{gilardi2023chatgpt,ziems2024can}, but the topic labels here were checked only against a small, model-assisted set, and label errors can bias the estimates built on them \citep{egami2023surrogates}. A coarse label also leaves room inside it: two posts labeled event can be very different occasions.

\paragraph{Many comparisons, no pre-registration.} The analysis was not pre-registered \citep{nosek2018preregistration}. Each section had a written plan, but the plans were made the same evening on data I had already explored, and some checks were added after seeing results (the appendices mark those as exploratory). The many choices behind the numbers leave room for forking paths \citep{simmons2011false,gelman2014crisis}. The company split used in several checks is an internal check and not an independent replication. I found the quote-repost error described in Section~\ref{sec:data} late, after an earlier draft was public. Other errors of that kind could remain.

\section{Conclusion and discussion}\label{sec:conclusion}

Most of what I can predict about a post's reactions comes from the same person's other posts. That credit includes stable differences in what each person posts. If you are trying to create popular posts on LinkedIn, do not look at a top 10\% post and try to replicate it without first looking at who posted it. Of the posts in the top tenth by reactions, 13.3\% [10.6, 16.2] were below the median of their author's other posts, and 62.1\% [56.6, 67.8] came from the tenth of people with the highest medians.

For the same person, some kinds of posts do get more reactions. Images go with more, link cards and links in the text with fewer, and longer posts with more. Question endings and hashtags go with slightly fewer, and the hashtag gap is small and uneven across checks. Day and hour go with small differences. The largest gaps are for posts labeled celebratory, hiring or personal story. Those topics cluster in periods when the same person's other posts also do well, and I cannot say how much of each gap that accounts for.

I cannot see views, so I cannot say why. Most of the gap for three or more images remains when I let each person's usual level differ by topic and by month. Posts labeled personal story get more reactions but fewer reposts than posts labeled industry insight. If each author's response rates stayed the same, an equal percentage rise in views for everyone would not explain that. A rise for some authors and a fall for others could. Link cards get fewer reactions and more reposts per reaction than text-only posts, and long posts draw a larger share of \emph{insightful} reactions. Different people may see these posts, or the same people may respond differently.

For the team, I started from the idea that a team might be worth more than the sum of its members. Within a day or a week this data does not show that, and it does not show teammates' posts getting fewer reactions when they land near each other. The main estimate for a teammate's post within a day is 1.01$\times$ [0.99, 1.03], and some stricter comparisons come out slightly above 1. A person's own posts get fewer reactions each when they land close together. Most of that gap goes away when I compare posts within the same week, and weekly totals were higher in weeks with more posts. People at a company also start from very different levels. At the 259 companies with at least three people in the sample, the median colleague's typical post (a geometric mean) gets 0.28$\times$ [0.25, 0.31] that of the person with the highest one.

This analysis is not pre-registered, and I found an error in my earlier numbers while writing it (Section~\ref{sec:limits}). I would pre-register the next study. Authors can see impression counts for their own posts, so a sample of authors sharing theirs would let me compute reactions per impression. I would still need to know who saw each post to tell a different audience from a different response. Authors could vary format or timing at random for each post, as in trials that repeatedly assign treatments to the same person \citep{klasnja2015microrandomized}. I would track replies, meetings and sales opportunities alongside reactions.

If AI agents write and publish more of a company's posts, the habits I study here may become cheap to copy, and reaction counts may say less about whether people are still reading and connecting. I want to know who stays in the loop as companies automate this work \citep{critch2021multipolar,kulveit2025gradual}. A reaction count cannot tell me whether an old colleague gets back in touch. For that I would need to know who wrote each post and whether anyone got back in touch.

\section*{Conflict of interest}
I co-founded Imagine AI, the company that runs the benchmark I use in this paper. Imagine AI sells a product that helps companies post on LinkedIn, so results that favor posting could benefit my company. Some benchmark companies are Imagine AI customers, and some of their posts may have been drafted with its product. I did not remove them. An earlier version of four of these comparisons appeared on the Imagine AI blog in October 2026, in a more commercial tone. The numbers in this draft differ from the earlier ones because of the correction described in Section~\ref{sec:data}.

\section*{Use of AI tools}
AI agents wrote and ran the analysis code, checked each other's numbers and drafted the text, tables and figures of this draft. Parts of the introduction are carried over from an earlier draft. I am responsible for the numbers and claims.

\section*{Data, code and thanks}
Data: Imagine AI benchmark (benchmark.useimagine.ai), with counts read by December 17, 2026, plus a second pull of public posts back to 2021 by people at the same companies, read that day. The two samples overlap (Section~\ref{sec:data}). All posts are public. Post-level data is not redistributed. Code: each section has its scripts, their outputs and a ledger that ties its numbers to output lines; the two exploratory add-ons in Sections~\ref{sec:rq4} and~\ref{sec:rq7} and the first-and-last-post counts in Section~\ref{sec:rq7} are tied to their own reports and output files. They are not posted yet, and I can share them on request. Thanks to Neo Lee for the framework.

\appendix
\section*{\Large Appendix}

\section{How I checked the author comparison}\label{app:rq1}

I fit each prediction by least squares on the training posts. I gave each test post equal weight, so frequent posters count more. Each $R^2$ uses the sum of squared deviations from the test mean as its denominator. For the three shares I instead divide the reductions in error and the remaining error by the month-only squared error. Each test month had training data. For one later test post with no company training history I used the pooled company average. In the random test the company model had $R^2=0.376$ [0.338, 0.412]. In the last-fifth test it had $R^2=0.254$ [0.208, 0.296]. Among those 18,147 later posts, company history accounted for 36.2\% [32.9, 39.4] of month-only error and switching to author history removed another 33.8\% [31.1, 36.5]. On 16,100 later posts with coworker histories, teammates alone removed 8.1\% [3.3, 13.0]. I used the recorded company on each post. Four authors appear at two companies, so the models do not nest exactly.

\begin{table}[H]
\centering\scriptsize
\setlength{\tabcolsep}{3pt}
\caption{Percentage of month-only error removed by author history, then features, and percentage left. Each split lists test posts and authors. Brackets give 95\% intervals.}\label{rq1:sensitivity}
\begin{tabular}{@{}lrrrrr@{}}
\toprule
Sample and split & Posts & Authors & History & Features & Left \\
\midrule
30+ posts, random & 14,246 & 1,197 & 72.5 [70.3, 74.5] & 4.7 [4.1, 5.3] & 22.8 [21.1, 24.6] \\
30+ posts, last & 14,246 & 1,197 & 73.8 [71.4, 76.2] & 4.3 [3.6, 5.0] & 21.9 [19.9, 23.9] \\
Quotes, random & 24,738 & 2,740 & 63.2 [61.1, 65.0] & 11.7 [10.9, 12.7] & 25.1 [23.8, 26.5] \\
Quotes, last & 24,738 & 2,740 & 64.3 [62.1, 66.4] & 10.8 [10.0, 11.7] & 24.9 [23.3, 26.5] \\
Rank, random & 18,147 & 2,303 & 67.4 [65.4, 69.4] & 6.6 [5.9, 7.3] & 26.0 [24.5, 27.6] \\
Rank, last & 18,147 & 2,303 & 66.1 [63.5, 68.7] & 6.6 [5.8, 7.5] & 27.2 [25.2, 29.3] \\
Half A, random & 8,793 & 1,082 & 68.2 [65.4, 70.7] & 6.4 [5.6, 7.3] & 25.4 [23.4, 27.6] \\
Half A, last & 8,793 & 1,082 & 66.7 [63.5, 69.5] & 6.9 [6.0, 8.0] & 26.4 [24.2, 28.9] \\
Half B, random & 9,353 & 1,222 & 72.0 [69.1, 74.6] & 4.8 [4.0, 5.6] & 23.2 [21.1, 25.6] \\
Half B, last & 9,353 & 1,222 & 73.1 [70.0, 75.7] & 4.5 [3.7, 5.4] & 22.5 [20.2, 25.0] \\
\bottomrule
\end{tabular}
\end{table}

Table~\ref{rq1:sensitivity} repeats the three shares for other samples and for a rank outcome. I gave quote reposts a separate format. For the rank check I used each post's percentile among all posts in its month, splitting ties equally. I reapplied the ten-post minimum within each company half. For 6,046 random test posts by 637 authors with follower counts, log current followers plus month recovered 50.7\% [41.8, 58.2] of the author gain. These counts can postdate the posts.

I ranked raw reaction counts, breaking ties at the cutoff with a seeded draw. I left each post out of its own author's comparison and interpolated between ordered counts. For the top 10\% overall (9,094 posts), 33.4\% [30.2, 36.8] fell below their author's 75th percentile and 43.0\% [40.4, 45.5] reached their author's 90th percentile. The 230 people with the highest full-history medians wrote 62.1\% [56.6, 67.8]. Among the top 1\% (909 posts), 5.6\% [0.3, 10.8] fell below their author's median and 19.3\% [8.2, 28.2] below their 75th percentile. Of those 909 posts, 63.6\% [53.3, 75.4] reached their author's 90th percentile. The highest-median authors wrote 83.6\% [76.0, 90.0].

I resampled whole authors 2,000 times, holding predictions fixed and recomputing overall ranks for the tail comparisons. I used 1,000 draws for adjacent pairs, keeping fitted errors fixed. I averaged the comparison slopes over 250 shuffles. The observed slope exceeded that average by 0.144 [0.132, 0.157]. I used the same leave-one-out threshold for the preceding post and gave ties half weight when ranking the next post within the full history. I used Holm's correction for seven two-sided tests with bootstrap standard errors: author versus features and incremental features in both splits, author versus company in the random split, the slope difference and next percentile versus 50. All adjusted $p<0.001$.

\emph{Exploratory checks.} In 300 draws per split I refit all prediction models. For the same 18,147 later posts, the history share was 70.0\% [67.4, 72.8] and features added 5.7\% [5.0, 6.5]. Dropping month and starting from the training mean instead put the later history share at 65.3\% [62.9, 67.6].

\section{What kinds of posts get more reactions: full table and checks}\label{app:rq2}

\paragraph{Full table.} Table~\ref{rq2:tab:full} lists all 32 rows of the main model in Section~\ref{sec:rq2}. It is one ordinary least squares regression of the log of one plus reactions on every trait, with person and calendar-month fixed effects and intervals clustered by person (90,944 posts, 2,303 people, 587 companies). Holm's correction is applied across all 32 rows: 22 pass at 0.05 and 10 do not. Of the 21 rows that are not about timing, 20 pass, and the one that does not is PDF document. Adding the weekday and hour rows moves no other multiplier by more than 0.003.

\begin{table}[H]
\centering\footnotesize
\begin{tabular}{lcccc}
\toprule
Row & Multiplier [95\% interval] & Holm $p$ & Posts with trait & People with both \\
\midrule
\multicolumn{5}{l}{\textit{Format, against text only}} \\
One or two images & 1.22 [1.19, 1.25] & $<10^{-51}$ & 39,498 & 2,174 \\
Three or more images & 1.74 [1.68, 1.81] & $<10^{-199}$ & 5,579 & 1,263 \\
Video & 1.16 [1.11, 1.21] & $<10^{-11}$ & 10,164 & 1,413 \\
PDF document & 0.98 [0.92, 1.05] & 1.00$^{\circ}$ & 1,163 & 417 \\
Link card & 0.69 [0.67, 0.71] & $<10^{-105}$ & 14,499 & 1,763 \\
\multicolumn{5}{l}{\textit{Topic label, against industry insight}} \\
Labeled personal story & 1.87 [1.81, 1.93] & $<10^{-300}$ & 13,379 & 1,821 \\
Labeled celebratory & 2.11 [2.03, 2.20] & $<10^{-264}$ & 3,836 & 1,181 \\
Labeled hiring & 1.83 [1.75, 1.91] & $<10^{-152}$ & 6,350 & 1,175 \\
Labeled event & 1.22 [1.19, 1.26] & $<10^{-41}$ & 15,540 & 1,846 \\
Labeled company update & 1.61 [1.55, 1.67] & $<10^{-130}$ & 4,306 & 1,240 \\
Labeled product update & 1.15 [1.11, 1.19] & $<10^{-15}$ & 9,474 & 1,457 \\
Labeled customer highlight & 1.08 [1.04, 1.12] & 0.001 & 2,663 & 838 \\
Labeled meme & 1.29 [1.22, 1.35] & $<10^{-21}$ & 3,173 & 718 \\
\multicolumn{5}{l}{\textit{Length, against under 300 characters}} \\
300 to 799 characters & 1.17 [1.14, 1.19] & $<10^{-39}$ & 32,487 & 2,237 \\
800 to 1,499 characters & 1.28 [1.25, 1.32] & $<10^{-71}$ & 25,943 & 2,099 \\
1,500 or more characters & 1.36 [1.31, 1.40] & $<10^{-58}$ & 12,117 & 1,520 \\
\multicolumn{5}{l}{\textit{Text and tags, against posts without the trait}} \\
Ends with ``?'' & 0.87 [0.84, 0.90] & $<10^{-11}$ & 3,624 & 988 \\
Has a hashtag & 0.95 [0.93, 0.98] & 0.001 & 23,887 & 1,642 \\
Link in the text & 0.81 [0.78, 0.83] & $<10^{-49}$ & 13,438 & 1,717 \\
Tags a person & 1.15 [1.13, 1.17] & $<10^{-36}$ & 21,719 & 1,940 \\
Tags a company & 1.26 [1.23, 1.29] & $<10^{-91}$ & 37,114 & 2,026 \\
\multicolumn{5}{l}{\textit{Weekday, against Tuesday (US Eastern)}} \\
Monday & 0.98 [0.96, 1.00] & 0.210$^{\circ}$ & 16,187 & 2,208 \\
Wednesday & 0.99 [0.98, 1.01] & 1.00$^{\circ}$ & 17,988 & 2,251 \\
Thursday & 0.96 [0.95, 0.98] & $<10^{-4}$ & 17,308 & 2,230 \\
Friday & 0.96 [0.94, 0.97] & $<10^{-5}$ & 13,842 & 2,183 \\
Saturday & 0.98 [0.95, 1.01] & 1.00$^{\circ}$ & 3,703 & 1,110 \\
Sunday & 1.01 [0.98, 1.04] & 1.00$^{\circ}$ & 4,116 & 1,145 \\
\multicolumn{5}{l}{\textit{Hour, against 9 AM to noon (US Eastern)}} \\
Midnight to 6 AM & 1.01 [0.99, 1.04] & 1.00$^{\circ}$ & 11,094 & 1,160 \\
6 to 9 AM & 1.01 [0.98, 1.04] & 1.00$^{\circ}$ & 10,702 & 1,462 \\
Noon to 3 PM & 1.00 [0.99, 1.02] & 1.00$^{\circ}$ & 22,503 & 2,104 \\
3 to 6 PM & 0.99 [0.97, 1.01] & 1.00$^{\circ}$ & 11,562 & 1,868 \\
6 PM to midnight & 1.01 [0.98, 1.03] & 1.00$^{\circ}$ & 9,897 & 1,603 \\
\bottomrule
\end{tabular}
\caption{The full main model. ``Posts with trait'' counts posts of that kind. ``People with both'' counts people who have posts with and without the trait, the people whose own posts give that row its comparison. $^{\circ}$Does not pass Holm at 0.05 across the 32 rows.}
\label{rq2:tab:full}
\end{table}

\paragraph{Checks.} Table~\ref{rq2:tab:checks} reruns the same rows ten ways. The columns are: no topic controls; company half 0 and half 1 (a fixed split of the companies, 44,055 and 46,889 posts); posts from 2025 only and 2026 only, requiring at least two posts per person that year (27,430 and 63,431 posts); people with 30 or more posts (71,268 posts, 1,197 people); counts read 30 or more days after posting with the ten-post rule applied again (80,499 posts); quote reposts kept as their own format (123,635 posts, 2,740 people); a Poisson model of raw reaction counts with person fixed effects and calendar-month dummies (90,882 posts, 2,298 people, after dropping 62 posts by people with no reactions at all; it converged in 5 Newton steps); and an ordinary regression on each post's percentile rank among the same person's posts, in percentile points. I fixed the flag rule before running anything. A cell is flagged if it sits on the other side of 1.00 from the main column, if the main row passes Holm and the cell's 95\% interval includes 1.00, or if the main row does not pass and the cell's interval excludes 1.00.

No cell is significant in the opposite direction from the main column. Of the 32 rows, 18 carry no flag in any column and 14 carry at least one: PDF document (no topic, half 0, 2025, 30+ posts); labeled event (Poisson); labeled customer highlight (Poisson); has a hashtag (2026); tags a person (Poisson); Monday (half 1, 2026, 30+ posts, 30+ days, quotes, rank); Thursday (Poisson); Saturday (2025, 30+ days); Sunday (2026); midnight to 6 AM (2025, 30+ posts); 6 to 9 AM (half 0, 2025); noon to 3 PM (half 1, 2026, Poisson); 3 to 6 PM (quotes, Poisson); 6 PM to midnight (quotes, Poisson).

Among the 21 non-timing rows the flagged ones are PDF document, labeled event, labeled customer highlight, has a hashtag, tags a person. PDF document is null in the main model and moves between 0.88$\times$ and 1.05$\times$, becoming significant only without topic controls (0.92$\times$ [0.86, 0.98]). Hashtags lose significance in 2026 (0.97$\times$ [0.95, 1.00]). The other three flags are all in the Poisson column, where a small number of posts with very many reactions carry more weight: posts labeled event 1.00$\times$ [0.94, 1.08], posts labeled customer highlight 0.95$\times$ [0.85, 1.05] and posts that tag a person 1.04$\times$ [1.00, 1.09]. In the same column posts labeled meme are higher (1.74$\times$ [1.53, 1.98] against 1.29$\times$ [1.22, 1.35]) and three or more images lower (1.42$\times$ [1.32, 1.53]). The 9 flagged timing rows have flagged cells between 0.93 and 1.03: they move across 1.00 or across the significance line.

I fit the model twice on the same 123,635 posts. For three or more images versus text only, counting quote reposts as text gives 2.77$\times$ [2.67, 2.87]. Giving them their own category gives 1.75$\times$ [1.69, 1.81] (Quotes in Table~\ref{rq2:tab:checks}). The corresponding link card estimates are 1.12$\times$ [1.09, 1.15] and 0.70$\times$ [0.68, 0.72].

In the second model, quote reposts get 0.43$\times$ [0.42, 0.45] the reactions of text-only posts. The medians are 11 and 24 reactions, respectively, and 2,327 people have both quote reposts and other posts. After I exclude the 30,157 quote reposts, another 2,534 posts drop out because their authors no longer have ten eligible posts. The main estimate for three or more images is 1.74$\times$ [1.68, 1.81] on the remaining 90,944 posts.

\begin{table}[H]
\centering\scriptsize
\setlength{\tabcolsep}{2.6pt}
\begin{tabular}{l*{11}{c}}
\toprule
 & Main & No topic & Half 0 & Half 1 & 2025 & 2026 & 30+ posts & 30+ days & Quotes & Poisson & Rank \\
Posts & 90,944 & 90,944 & 44,055 & 46,889 & 27,430 & 63,431 & 71,268 & 80,499 & 123,635 & 90,882 & 90,944 \\
People & 2,303 & 2,303 & 1,083 & 1,224 & 1,508 & 2,265 & 1,197 & 2,090 & 2,740 & 2,298 & 2,303 \\
\midrule
\multicolumn{12}{l}{\textit{Format, against text only}} \\
One or two images & 1.22 & 1.22 & 1.24 & 1.19 & 1.16 & 1.24 & 1.23 & 1.22 & 1.22 & 1.14 & +7.7 \\
Three or more images & 1.74 & 1.75 & 1.80 & 1.69 & 1.66 & 1.77 & 1.76 & 1.77 & 1.75 & 1.42 & +21.5 \\
Video & 1.16 & 1.09 & 1.22 & 1.10 & 1.12 & 1.18 & 1.18 & 1.16 & 1.16 & 1.14 & +5.8 \\
PDF document & 0.98$^{\circ}$ & 0.92$^{\dagger}$ & 1.05$^{\dagger}$ & 0.93 & 1.01$^{\dagger}$ & 1.00 & 1.01$^{\dagger}$ & 0.99 & 0.96 & 0.88 & $-$0.1 \\
Link card & 0.69 & 0.64 & 0.70 & 0.68 & 0.64 & 0.72 & 0.71 & 0.69 & 0.70 & 0.62 & $-$11.7 \\
Quote repost & & & & & & & & & 0.43 & & \\
\multicolumn{12}{l}{\textit{Topic label, against industry insight}} \\
Labeled personal story & 1.87 &  & 2.00 & 1.77 & 1.91 & 1.81 & 1.77 & 1.88 & 1.90 & 1.89 & +20.9 \\
Labeled celebratory & 2.11 &  & 2.13 & 2.09 & 2.09 & 2.09 & 2.13 & 2.08 & 1.90 & 2.31 & +27.0 \\
Labeled hiring & 1.83 &  & 1.95 & 1.72 & 1.74 & 1.83 & 1.86 & 1.85 & 1.64 & 1.48 & +23.1 \\
Labeled event & 1.22 &  & 1.22 & 1.23 & 1.15 & 1.24 & 1.23 & 1.22 & 1.23 & 1.00$^{\dagger}$ & +8.0 \\
Labeled company update & 1.61 &  & 1.61 & 1.61 & 1.59 & 1.61 & 1.62 & 1.62 & 1.56 & 1.49 & +19.0 \\
Labeled product update & 1.15 &  & 1.14 & 1.15 & 1.15 & 1.15 & 1.14 & 1.16 & 1.14 & 1.11 & +5.6 \\
Labeled customer highlight & 1.08 &  & 1.08 & 1.08 & 1.07 & 1.08 & 1.08 & 1.08 & 1.07 & 0.95$^{\dagger}$ & +3.4 \\
Labeled meme & 1.29 &  & 1.36 & 1.22 & 1.30 & 1.27 & 1.30 & 1.30 & 1.30 & 1.74 & +8.8 \\
\multicolumn{12}{l}{\textit{Length, against under 300 characters}} \\
300 to 799 characters & 1.17 & 1.14 & 1.19 & 1.14 & 1.18 & 1.17 & 1.17 & 1.18 & 1.21 & 1.16 & +5.4 \\
800 to 1,499 characters & 1.28 & 1.23 & 1.33 & 1.24 & 1.32 & 1.27 & 1.29 & 1.29 & 1.34 & 1.35 & +8.4 \\
1,500 or more characters & 1.36 & 1.27 & 1.40 & 1.31 & 1.42 & 1.32 & 1.36 & 1.36 & 1.41 & 1.54 & +9.9 \\
\multicolumn{12}{l}{\textit{Text and tags, against posts without the trait}} \\
Ends with ``?'' & 0.87 & 0.83 & 0.88 & 0.87 & 0.84 & 0.89 & 0.87 & 0.86 & 0.86 & 0.82 & $-$4.5 \\
Has a hashtag & 0.95 & 0.95 & 0.96 & 0.95 & 0.96 & 0.97$^{\dagger}$ & 0.96 & 0.96 & 0.95 & 0.90 & $-$1.4 \\
Link in the text & 0.81 & 0.78 & 0.82 & 0.79 & 0.82 & 0.81 & 0.81 & 0.81 & 0.83 & 0.82 & $-$6.8 \\
Tags a person & 1.15 & 1.19 & 1.15 & 1.15 & 1.13 & 1.13 & 1.14 & 1.14 & 1.13 & 1.04$^{\dagger}$ & +4.3 \\
Tags a company & 1.26 & 1.30 & 1.25 & 1.26 & 1.24 & 1.25 & 1.23 & 1.26 & 1.27 & 1.21 & +7.4 \\
\multicolumn{12}{l}{\textit{Weekday, against Tuesday (US Eastern)}} \\
Monday & 0.98$^{\circ}$ & 0.98 & 0.99 & 0.97$^{\dagger}$ & 0.99 & 0.98$^{\dagger}$ & 0.98$^{\dagger}$ & 0.98$^{\dagger}$ & 0.98$^{\dagger}$ & 0.97 & $-$0.6$^{\dagger}$ \\
Wednesday & 0.99$^{\circ}$ & 0.99 & 0.99 & 1.00 & 0.98 & 0.99 & 0.98 & 0.99 & 0.99 & 0.97 & $-$0.1 \\
Thursday & 0.96 & 0.96 & 0.98 & 0.96 & 0.95 & 0.97 & 0.96 & 0.96 & 0.97 & 0.96$^{\dagger}$ & $-$1.1 \\
Friday & 0.96 & 0.95 & 0.95 & 0.96 & 0.95 & 0.96 & 0.95 & 0.95 & 0.96 & 0.90 & $-$1.5 \\
Saturday & 0.98$^{\circ}$ & 0.98 & 0.97 & 0.98 & 0.94$^{\dagger}$ & 0.98 & 0.99 & 0.97$^{\dagger}$ & 0.99 & 0.93 & $-$0.4 \\
Sunday & 1.01$^{\circ}$ & 1.02 & 1.02 & 1.00 & 1.03 & 1.00$^{\dagger}$ & 1.01 & 1.01 & 1.00 & 1.00 & +1.0 \\
\multicolumn{12}{l}{\textit{Hour, against 9 AM to noon (US Eastern)}} \\
Midnight to 6 AM & 1.01$^{\circ}$ & 1.01 & 1.01 & 1.01 & 0.99$^{\dagger}$ & 1.02 & 1.03$^{\dagger}$ & 1.02 & 1.00 & 1.01 & +0.6 \\
6 to 9 AM & 1.01$^{\circ}$ & 1.00 & 1.00$^{\dagger}$ & 1.02 & 1.00$^{\dagger}$ & 1.01 & 1.01 & 1.01 & 1.00 & 1.03 & +0.2 \\
Noon to 3 PM & 1.00$^{\circ}$ & 1.00 & 1.01 & 0.99$^{\dagger}$ & 1.01 & 1.00$^{\dagger}$ & 1.00 & 1.01 & 1.01 & 0.98$^{\dagger}$ & +0.0 \\
3 to 6 PM & 0.99$^{\circ}$ & 0.99 & 1.00 & 0.98 & 0.98 & 0.99 & 0.99 & 1.00 & 1.00$^{\dagger}$ & 0.93$^{\dagger}$ & $-$0.2 \\
6 PM to midnight & 1.01$^{\circ}$ & 1.01 & 1.01 & 1.00 & 1.01 & 1.00 & 1.01 & 1.01 & 1.00$^{\dagger}$ & 0.98$^{\dagger}$ & +0.3 \\
\bottomrule
\end{tabular}
\caption{The main rows under ten checks. Entries are multipliers, except the last column, which is the change in a post's percentile rank among the same person's posts (percentile points). $^{\circ}$Does not pass Holm in the main model. $^{\dagger}$Flagged: the direction or the significance differs from the main column under the rule in the text. Intervals for every cell are in the replication output.}
\label{rq2:tab:checks}
\end{table}

\paragraph{Second data source.} The backfill is a separate pull of the same kind of people's own posts, read on December 17, 2026. It has no topic labels and no tags, and it cannot see PDF documents, which show up there as text-only posts. Table~\ref{rq2:tab:source} fits the model without topic and tag rows to both sources. All 10 rows the backfill can measure are on the same side of 1.00 as in the benchmark, all 10 pairs of intervals overlap, and all 10 backfill intervals exclude 1.00. The two sources are not independent samples: 783 of the 1,117 backfill people are also in the benchmark sample. A separate reconciliation matched 32,795 posts by 782 people that appear in both sources by post id and fitted one model to each copy. The two copies gave similar estimates: link card 0.75$\times$ [0.71, 0.80] and 0.75$\times$ [0.71, 0.80], hashtags 0.91$\times$ [0.88, 0.95] and 0.91$\times$ [0.88, 0.95], three or more images 1.87$\times$ [1.76, 1.98] and 1.88$\times$ [1.77, 1.99]. I cite that run and did not repeat it.

\begin{table}[H]
\centering\small
\begin{tabular}{lccc}
\toprule
Row & Backfill, 2025 and 2026 & Benchmark & Benchmark, PDF as text \\
\midrule
Posts & 63,611 & 90,944 & 90,944 \\
People & 1,117 & 2,303 & 2,303 \\
\midrule
One or two images & 1.31 [1.25, 1.37] & 1.29 [1.25, 1.32] & 1.29 [1.26, 1.33] \\
Three or more images & 1.87 [1.77, 1.98] & 1.95 [1.87, 2.03] & 1.96 [1.88, 2.04] \\
Video & 1.19 [1.09, 1.29] & 1.15 [1.11, 1.20] & 1.16 [1.11, 1.21] \\
PDF document & not visible & 0.95 [0.88, 1.02] & counted as text \\
Link card & 0.70 [0.67, 0.74] & 0.66 [0.64, 0.69] & 0.67 [0.64, 0.69] \\
300 to 799 characters & 1.21 [1.17, 1.26] & 1.19 [1.16, 1.22] & 1.19 [1.16, 1.22] \\
800 to 1,499 characters & 1.34 [1.28, 1.41] & 1.30 [1.26, 1.33] & 1.30 [1.26, 1.33] \\
1,500 or more characters & 1.45 [1.34, 1.57] & 1.36 [1.30, 1.41] & 1.36 [1.30, 1.41] \\
Ends with ``?'' & 0.78 [0.74, 0.82] & 0.79 [0.76, 0.83] & 0.79 [0.76, 0.83] \\
Has a hashtag & 0.90 [0.86, 0.93] & 0.94 [0.92, 0.97] & 0.94 [0.92, 0.97] \\
Link in the text & 0.80 [0.76, 0.84] & 0.78 [0.76, 0.81] & 0.78 [0.76, 0.81] \\
\bottomrule
\end{tabular}
\caption{The model without topic and tag rows in the two data sources. Multipliers with 95\% intervals. The last column recodes PDF posts in the benchmark as text only, which is how the backfill sees them.}
\label{rq2:tab:source}
\end{table}

\paragraph{Timing.} In the main model the weekday rows run from 0.96$\times$ [0.94, 0.97] on Friday to 1.01$\times$ [0.98, 1.04] on Sunday, with Tuesday as 1.00. The gap between the highest and the lowest weekday is 1.06$\times$ [1.03, 1.09], and the six weekday rows together differ from 1.00 (Wald $\chi^2_6=44.5$, $p<10^{-7}$). The hour rows run from 0.99$\times$ [0.97, 1.01] at 3 to 6 PM to 1.01$\times$ [0.99, 1.04] at midnight to 6 AM, and the five together do not differ from 1.00 (Wald $\chi^2_5=3.4$, $p=0.63$). No weekday or hour row has a point estimate or an interval end outside 0.90 to 1.10 in the main model. Across the checks the lowest timing row is Friday in the Poisson model, 0.90$\times$ [0.85, 0.95], so no point estimate is outside plus or minus 10\% in any column, though that interval extends below 0.90. As an exploratory step added after seeing these rows, I replaced the hour bands with single hours: they run from 0.97$\times$ [0.92, 1.02] to 1.04$\times$ [1.00, 1.08]. Weekend posts as one row are 1.02$\times$ [0.99, 1.04]. All times are US Eastern for every poster, since I do not know where each person lives, and that blurs any hour pattern.

\paragraph{Length.} In the main model each length band is above the one below it: 300 to 799 characters against under 300 is 1.17$\times$ [1.14, 1.19], 800 to 1,499 against 300 to 799 is 1.10$\times$ [1.08, 1.12], and 1,500 or more against 800 to 1,499 is 1.06$\times$ [1.03, 1.09]. On a finer grid (Table~\ref{rq2:tab:length}) the point estimates rise at all 8 steps and 6 of the step intervals are above 1.00. The steps get smaller as posts get longer. Within text-only posts the pattern holds but flattens sooner (Table~\ref{rq2:tab:within}): the first step is large and the last step is 1.02$\times$ [0.98, 1.06]. Within each other format the point estimates also rise at every step, except for PDF documents, where no length row differs from 1.00 on 955 posts.

\begin{table}[H]
\centering\small
\begin{tabular}{lcc}
\toprule
Characters & Against under 150 & Against the band below \\
\midrule
150 to 299 & 1.12 [1.09, 1.16] & 1.12 [1.09, 1.16] \\
300 to 499 & 1.21 [1.17, 1.26] & 1.08 [1.05, 1.10] \\
500 to 799 & 1.31 [1.26, 1.36] & 1.08 [1.06, 1.10] \\
800 to 1,149 & 1.39 [1.33, 1.44] & 1.06 [1.04, 1.08] \\
1,150 to 1,499 & 1.41 [1.35, 1.46] & 1.01 [0.99, 1.03] \\
1,500 to 1,999 & 1.46 [1.40, 1.53] & 1.04 [1.01, 1.06] \\
2,000 to 2,499 & 1.47 [1.38, 1.56] & 1.01 [0.96, 1.05] \\
2,500 or more & 1.56 [1.47, 1.66] & 1.06 [1.01, 1.12] \\
\bottomrule
\end{tabular}
\caption{Length on a finer grid, main model with the three length rows replaced (90,944 posts). Multipliers with 95\% intervals.}
\label{rq2:tab:length}
\end{table}

\begin{table}[H]
\centering\footnotesize
\setlength{\tabcolsep}{4pt}
\begin{tabular}{lccccc}
\toprule
Posts of one format only & Posts & 300 to 799 & 800 to 1,499 & 1,500 or more & Last step \\
\midrule
Text only & 19,721 & 1.32 [1.25, 1.40] & 1.42 [1.34, 1.50] & 1.45 [1.36, 1.55] & 1.02 [0.98, 1.06] \\
One or two images & 39,421 & 1.13 [1.09, 1.16] & 1.20 [1.16, 1.24] & 1.27 [1.22, 1.33] & 1.06 [1.03, 1.09] \\
Three or more images & 5,180 & 1.04 [0.98, 1.11] & 1.13 [1.06, 1.21] & 1.23 [1.12, 1.34] & 1.08 [1.02, 1.16] \\
Video & 9,817 & 1.15 [1.09, 1.21] & 1.31 [1.21, 1.42] & 1.61 [1.42, 1.83] & 1.23 [1.10, 1.38] \\
PDF document & 955 & 1.04 [0.90, 1.20] & 1.03 [0.87, 1.23] & 1.12 [0.93, 1.35] & 1.08 [0.97, 1.22] \\
Link card & 14,173 & 1.18 [1.14, 1.23] & 1.32 [1.26, 1.39] & 1.37 [1.28, 1.46] & 1.03 [0.97, 1.10] \\
\bottomrule
\end{tabular}
\caption{Length within one format at a time (people with two or more posts of that format). The three middle columns are against posts under 300 characters. ``Last step'' is 1,500 or more characters against 800 to 1,499.}
\label{rq2:tab:within}
\end{table}

\paragraph{Attempts to break the result.} First, I replaced the person fixed effects with person-by-calendar-quarter fixed effects (10,651 person-quarters), so each post is compared only with the same person's posts from the same quarter. This removes differences between a person's quarters, such as a growing audience or a new job, though not changes inside a quarter. No non-timing row that passed the main correction changes direction or loses significance (Table~\ref{rq2:tab:placebo}, last column). The PDF estimate crosses 1 and stays inconclusive. The row that shrinks most is hashtags, to 0.97$\times$ [0.95, 0.99], which keeps 59\% of its main log-multiplier.

Second, a placebo: I added the traits of the same person's next post to the model (88,641 posts that have a later post). If a later post had nothing to do with an earlier one these rows would sit at 1.00, but the later post usually went up while the earlier one was still collecting reactions, so this is not a clean placebo. Of the 21 placebo intervals, 8 exclude 1.00, and 5 rows pass Holm across the 21, all of them topic rows: event 1.07$\times$ [1.05, 1.09], celebratory 1.06$\times$ [1.03, 1.09], hiring 1.06$\times$ [1.03, 1.09], company update 1.06$\times$ [1.03, 1.09] and personal story 1.03$\times$ [1.01, 1.05]. These are small next to the rows themselves, except for event, where the placebo is 34\% of the row on the log scale. No format, length or text row passes Holm in this placebo, though three of their intervals exclude 1.00 before correction (three or more images 1.04$\times$ [1.01, 1.07], 1,500 or more characters 1.03$\times$ [1.01, 1.06], tags a company 1.02$\times$ [1.01, 1.04]). With person-by-quarter fixed effects in the placebo model (an exploratory addition), 4 intervals exclude 1.00 and 2 rows pass Holm: next post labeled event 1.04$\times$ [1.02, 1.06] and next post of 1,500 or more characters 1.04$\times$ [1.01, 1.06].

I read this as follows. Posts labeled event, celebratory, hiring or company update cluster in periods when the same person's other posts also get more reactions. The next-post rows are small next to the rows they shadow. I cannot say how much of a topic multiplier belongs to the period, or what makes those periods different.

Third, as an exploratory check, I clustered the intervals of the main model by company (587 companies) in place of person, since coworkers may share good and bad weeks. The same 22 rows pass Holm. The interval that widens most is posts labeled personal story, 1.87$\times$ [1.77, 1.98], and hashtags are 0.95$\times$ [0.92, 0.98].

\begin{table}[H]
\centering\footnotesize
\setlength{\tabcolsep}{4pt}
\begin{tabular}{lcccc}
\toprule
 & \multicolumn{2}{c}{Person fixed effects} & \multicolumn{2}{c}{Person-by-quarter fixed effects} \\
\cmidrule(lr){2-3}\cmidrule(lr){4-5}
Row & This post & Next post (placebo) & Next post (placebo) & This post \\
\midrule
One or two images & 1.22 [1.19, 1.25] & 1.00 [0.98, 1.02] & 1.00 [0.98, 1.02] & 1.22 [1.19, 1.25] \\
Three or more images & 1.75 [1.69, 1.82] & 1.04 [1.01, 1.07] & 1.02 [0.99, 1.05] & 1.73 [1.66, 1.79] \\
Video & 1.16 [1.11, 1.21] & 1.01 [0.99, 1.04] & 1.01 [0.98, 1.03] & 1.17 [1.12, 1.21] \\
PDF document & 0.99 [0.93, 1.05] & 0.98 [0.93, 1.03] & 1.00 [0.95, 1.05] & 1.01 [0.95, 1.08] \\
Link card & 0.69 [0.67, 0.71] & 1.02 [1.00, 1.05] & 1.02 [1.00, 1.05] & 0.69 [0.67, 0.72] \\
Labeled personal story & 1.85 [1.79, 1.91] & 1.03 [1.01, 1.05]$^{\ast}$ & 1.01 [0.99, 1.03] & 1.76 [1.71, 1.82] \\
Labeled celebratory & 2.08 [1.99, 2.17] & 1.06 [1.03, 1.09]$^{\ast}$ & 1.03 [1.01, 1.06] & 2.02 [1.94, 2.11] \\
Labeled hiring & 1.82 [1.74, 1.90] & 1.06 [1.03, 1.09]$^{\ast}$ & 1.02 [0.99, 1.05] & 1.74 [1.67, 1.82] \\
Labeled event & 1.21 [1.18, 1.25] & 1.07 [1.05, 1.09]$^{\ast}$ & 1.04 [1.02, 1.06]$^{\ast}$ & 1.18 [1.15, 1.22] \\
Labeled company update & 1.60 [1.54, 1.66] & 1.06 [1.03, 1.09]$^{\ast}$ & 1.04 [1.01, 1.07] & 1.57 [1.52, 1.62] \\
Labeled product update & 1.14 [1.11, 1.18] & 1.02 [1.00, 1.04] & 1.02 [1.00, 1.04] & 1.14 [1.10, 1.17] \\
Labeled customer highlight & 1.07 [1.03, 1.11] & 1.02 [0.99, 1.05] & 1.01 [0.98, 1.04] & 1.07 [1.03, 1.10] \\
Labeled meme & 1.29 [1.23, 1.36] & 1.01 [0.97, 1.05] & 1.00 [0.97, 1.04] & 1.26 [1.21, 1.33] \\
300 to 799 characters & 1.17 [1.14, 1.19] & 1.01 [1.00, 1.03] & 1.01 [1.00, 1.03] & 1.17 [1.15, 1.20] \\
800 to 1,499 characters & 1.28 [1.25, 1.32] & 1.01 [0.99, 1.03] & 1.02 [1.00, 1.04] & 1.29 [1.26, 1.32] \\
1,500 or more characters & 1.36 [1.31, 1.41] & 1.03 [1.01, 1.06] & 1.04 [1.01, 1.06]$^{\ast}$ & 1.36 [1.31, 1.41] \\
Ends with ``?'' & 0.87 [0.84, 0.90] & 1.00 [0.97, 1.03] & 1.01 [0.99, 1.04] & 0.89 [0.86, 0.92] \\
Has a hashtag & 0.96 [0.93, 0.98] & 0.99 [0.97, 1.01] & 0.99 [0.98, 1.01] & 0.97 [0.95, 0.99] \\
Link in the text & 0.81 [0.79, 0.83] & 0.99 [0.97, 1.02] & 1.01 [0.99, 1.02] & 0.82 [0.80, 0.84] \\
Tags a person & 1.15 [1.12, 1.17] & 1.01 [1.00, 1.03] & 1.00 [0.98, 1.01] & 1.13 [1.10, 1.15] \\
Tags a company & 1.26 [1.23, 1.28] & 1.02 [1.01, 1.04] & 1.01 [1.00, 1.02] & 1.23 [1.20, 1.25] \\
\bottomrule
\end{tabular}
\caption{The next-post placebo and the person-by-quarter model. The first two columns come from one model that holds the traits of a post and of the same person's next post (88,641 posts). The third column is the same placebo with person-by-calendar-quarter fixed effects. The last column is the main model with person-by-calendar-quarter fixed effects (90,944 posts). $^{\ast}$Passes Holm across the 21 placebo rows of its model.}
\label{rq2:tab:placebo}
\end{table}

\paragraph{Counts of tags and images.} Two optional extras, planned in advance. Splitting ``tags a person'' by how many people are tagged gives 1.06$\times$ [1.04, 1.09] for one person, 1.17$\times$ [1.14, 1.20] for two to four and 1.47$\times$ [1.41, 1.52] for five or more, each against posts that tag no one. Splitting the image formats by the number of images gives 1.21$\times$ [1.18, 1.24] for one image, 1.31$\times$ [1.26, 1.36] for two, 1.67$\times$ [1.61, 1.73] for three or four and 1.89$\times$ [1.80, 1.98] for five or more, each against text-only posts. Both rise at every step.

\section{Format comparisons and matched posts}\label{app:rq3}

\begin{table}[H]
\centering
\caption{Percent within format, with post counts in the headings and 95\% intervals clustered by author. Tags can overlap. One post with 1--2 images lacks a label.}
\label{rq3:mixfull}
\footnotesize\setlength{\tabcolsep}{2.4pt}\renewcommand{\arraystretch}{1.12}
\begin{tabular}{@{}lcccccc@{}}
\toprule
 & \shortstack{Text only\\{\scriptsize 20,041}} & \shortstack{1--2 images\\{\scriptsize 39,498}} & \shortstack{3+ images\\{\scriptsize 5,579}} & \shortstack{Video\\{\scriptsize 10,164}} & \shortstack{PDF\\{\scriptsize 1,163}} & \shortstack{Link card\\{\scriptsize 14,499}} \\
\midrule
\shortstack[l]{Occasion\\{\scriptsize\vphantom{[0]}}} & \shortstack{41.9\\{\scriptsize [39.7, 44.0]}} & \shortstack{53.2\\{\scriptsize [51.7, 54.8]}} & \shortstack{88.4\\{\scriptsize [86.8, 90.0]}} & \shortstack{32.2\\{\scriptsize [30.1, 34.4]}} & \shortstack{27.1\\{\scriptsize [22.1, 32.1]}} & \shortstack{37.7\\{\scriptsize [35.5, 40.0]}} \\[2pt]
\shortstack[l]{Tags person\\{\scriptsize\vphantom{[0]}}} & \shortstack{11.4\\{\scriptsize [10.5, 12.4]}} & \shortstack{26.7\\{\scriptsize [25.5, 28.0]}} & \shortstack{52.7\\{\scriptsize [49.7, 55.7]}} & \shortstack{28.7\\{\scriptsize [26.1, 31.2]}} & \shortstack{22.2\\{\scriptsize [13.2, 31.1]}} & \shortstack{19.0\\{\scriptsize [17.5, 20.6]}} \\[2pt]
\shortstack[l]{Tags company\\{\scriptsize\vphantom{[0]}}} & \shortstack{26.1\\{\scriptsize [24.2, 28.0]}} & \shortstack{45.4\\{\scriptsize [43.5, 47.3]}} & \shortstack{65.9\\{\scriptsize [62.8, 69.0]}} & \shortstack{48.0\\{\scriptsize [45.0, 51.1]}} & \shortstack{36.8\\{\scriptsize [29.8, 43.8]}} & \shortstack{34.3\\{\scriptsize [31.8, 36.8]}} \\[2pt]
\midrule
\shortstack[l]{Industry insight\\{\scriptsize\vphantom{[0]}}} & \shortstack{47.9\\{\scriptsize [45.7, 50.1]}} & \shortstack{29.9\\{\scriptsize [28.3, 31.5]}} & \shortstack{6.9\\{\scriptsize [5.7, 8.2]}} & \shortstack{28.8\\{\scriptsize [25.6, 32.0]}} & \shortstack{57.4\\{\scriptsize [51.0, 63.7]}} & \shortstack{47.0\\{\scriptsize [44.6, 49.4]}} \\[2pt]
\shortstack[l]{Personal story\\{\scriptsize\vphantom{[0]}}} & \shortstack{22.1\\{\scriptsize [20.5, 23.6]}} & \shortstack{15.9\\{\scriptsize [14.7, 17.0]}} & \shortstack{16.8\\{\scriptsize [14.9, 18.6]}} & \shortstack{6.9\\{\scriptsize [5.8, 8.0]}} & \shortstack{10.2\\{\scriptsize [6.3, 14.1]}} & \shortstack{6.4\\{\scriptsize [5.6, 7.2]}} \\[2pt]
\shortstack[l]{Celebratory\\{\scriptsize\vphantom{[0]}}} & \shortstack{1.2\\{\scriptsize [1.0, 1.5]}} & \shortstack{5.6\\{\scriptsize [5.2, 6.1]}} & \shortstack{3.3\\{\scriptsize [2.7, 3.9]}} & \shortstack{4.5\\{\scriptsize [3.9, 5.1]}} & \shortstack{2.7\\{\scriptsize [1.6, 3.7]}} & \shortstack{4.8\\{\scriptsize [4.2, 5.4]}} \\[2pt]
\shortstack[l]{Hiring\\{\scriptsize\vphantom{[0]}}} & \shortstack{12.0\\{\scriptsize [10.1, 13.9]}} & \shortstack{5.1\\{\scriptsize [4.4, 5.8]}} & \shortstack{1.9\\{\scriptsize [1.4, 2.3]}} & \shortstack{2.8\\{\scriptsize [2.2, 3.4]}} & \shortstack{2.1\\{\scriptsize [0.8, 3.4]}} & \shortstack{10.5\\{\scriptsize [8.3, 12.6]}} \\[2pt]
\shortstack[l]{Event\\{\scriptsize\vphantom{[0]}}} & \shortstack{4.3\\{\scriptsize [3.8, 4.7]}} & \shortstack{21.2\\{\scriptsize [20.0, 22.3]}} & \shortstack{55.6\\{\scriptsize [53.1, 58.1]}} & \shortstack{12.8\\{\scriptsize [11.4, 14.3]}} & \shortstack{9.1\\{\scriptsize [6.6, 11.6]}} & \shortstack{12.6\\{\scriptsize [11.5, 13.7]}} \\[2pt]
\shortstack[l]{Company update\\{\scriptsize\vphantom{[0]}}} & \shortstack{2.4\\{\scriptsize [2.1, 2.7]}} & \shortstack{5.5\\{\scriptsize [5.0, 5.9]}} & \shortstack{10.8\\{\scriptsize [9.6, 12.0]}} & \shortstack{5.2\\{\scriptsize [4.3, 6.1]}} & \shortstack{3.0\\{\scriptsize [1.8, 4.2]}} & \shortstack{3.5\\{\scriptsize [2.8, 4.3]}} \\[2pt]
\shortstack[l]{Product update\\{\scriptsize\vphantom{[0]}}} & \shortstack{4.3\\{\scriptsize [3.7, 4.9]}} & \shortstack{9.1\\{\scriptsize [8.1, 10.0]}} & \shortstack{2.7\\{\scriptsize [2.0, 3.3]}} & \shortstack{30.5\\{\scriptsize [27.9, 33.2]}} & \shortstack{10.4\\{\scriptsize [6.9, 13.9]}} & \shortstack{11.4\\{\scriptsize [10.2, 12.6]}} \\[2pt]
\shortstack[l]{Customer highlight\\{\scriptsize\vphantom{[0]}}} & \shortstack{1.6\\{\scriptsize [1.3, 1.8]}} & \shortstack{3.0\\{\scriptsize [2.7, 3.4]}} & \shortstack{1.4\\{\scriptsize [1.0, 1.8]}} & \shortstack{5.3\\{\scriptsize [4.6, 6.1]}} & \shortstack{4.3\\{\scriptsize [2.6, 6.0]}} & \shortstack{3.3\\{\scriptsize [2.7, 3.9]}} \\[2pt]
\shortstack[l]{Meme\\{\scriptsize\vphantom{[0]}}} & \shortstack{4.3\\{\scriptsize [3.3, 5.4]}} & \shortstack{4.7\\{\scriptsize [3.9, 5.5]}} & \shortstack{0.6\\{\scriptsize [0.3, 0.9]}} & \shortstack{3.1\\{\scriptsize [2.4, 3.9]}} & \shortstack{0.9\\{\scriptsize [0.2, 1.5]}} & \shortstack{0.5\\{\scriptsize [0.4, 0.7]}} \\[2pt]
\bottomrule
\end{tabular}
\end{table}

In Table~\ref{rq3:allformats} I started with person and month fixed effects. Text flags cover person and company tags, hashtags, a URL without a card and a final question mark. The missing label enters the standard model's reference group only, never labeled subsets. Intervals are pointwise 95\%, clustered by author. I used Holm's correction at 5\% per family.

\begin{table}[H]
\centering
\caption{Formats against text alone, 90,944 posts by 2,303 people. Steps are cumulative. The alternative adds author by month directly to the text-flags model.}
\label{rq3:allformats}
\footnotesize\setlength{\tabcolsep}{2.6pt}\renewcommand{\arraystretch}{1.13}
\begin{tabular}{@{}lccccc@{}}
\toprule
Comparison & 3+ images & 1--2 images & Video & PDF & Link card \\
\midrule
\shortstack[l]{Format\\{\scriptsize\vphantom{[0]}}} & \shortstack{1.99$\times$\\{\scriptsize [1.91, 2.07]}} & \shortstack{1.24$\times$\\{\scriptsize [1.21, 1.28]}} & \shortstack{1.10$\times$\\{\scriptsize [1.05, 1.15]}} & \shortstack{0.92$\times$\\{\scriptsize [0.86, 0.99]}} & \shortstack{0.69$\times$\\{\scriptsize [0.66, 0.71]}} \\[3pt]
\shortstack[l]{Add topic\\{\scriptsize\vphantom{[0]}}} & \shortstack{1.91$\times$\\{\scriptsize [1.84, 1.99]}} & \shortstack{1.22$\times$\\{\scriptsize [1.19, 1.25]}} & \shortstack{1.15$\times$\\{\scriptsize [1.11, 1.21]}} & \shortstack{0.98$\times$\\{\scriptsize [0.92, 1.05]}} & \shortstack{0.72$\times$\\{\scriptsize [0.70, 0.74]}} \\[3pt]
\shortstack[l]{Add length\\{\scriptsize\vphantom{[0]}}} & \shortstack{1.87$\times$\\{\scriptsize [1.80, 1.95]}} & \shortstack{1.23$\times$\\{\scriptsize [1.20, 1.26]}} & \shortstack{1.19$\times$\\{\scriptsize [1.14, 1.24]}} & \shortstack{0.99$\times$\\{\scriptsize [0.93, 1.06]}} & \shortstack{0.74$\times$\\{\scriptsize [0.72, 0.77]}} \\[3pt]
\shortstack[l]{Add text flags\\{\scriptsize\vphantom{[0]}}} & \shortstack{1.74$\times$\\{\scriptsize [1.68, 1.80]}} & \shortstack{1.22$\times$\\{\scriptsize [1.19, 1.25]}} & \shortstack{1.16$\times$\\{\scriptsize [1.11, 1.21]}} & \shortstack{0.98$\times$\\{\scriptsize [0.92, 1.05]}} & \shortstack{0.69$\times$\\{\scriptsize [0.67, 0.71]}} \\[3pt]
\shortstack[l]{Author by topic\\{\scriptsize\vphantom{[0]}}} & \shortstack{1.68$\times$\\{\scriptsize [1.62, 1.74]}} & \shortstack{1.23$\times$\\{\scriptsize [1.20, 1.26]}} & \shortstack{1.18$\times$\\{\scriptsize [1.13, 1.23]}} & \shortstack{1.03$\times$\\{\scriptsize [0.97, 1.10]}} & \shortstack{0.72$\times$\\{\scriptsize [0.70, 0.75]}} \\[3pt]
\shortstack[l]{Both adjustments\\{\scriptsize\vphantom{[0]}}} & \shortstack{1.66$\times$\\{\scriptsize [1.60, 1.73]}} & \shortstack{1.24$\times$\\{\scriptsize [1.20, 1.27]}} & \shortstack{1.19$\times$\\{\scriptsize [1.13, 1.24]}} & \shortstack{1.06$\times$\\{\scriptsize [1.00, 1.13]}} & \shortstack{0.73$\times$\\{\scriptsize [0.70, 0.76]}} \\[3pt]
\shortstack[l]{Author by month alone\\{\scriptsize\vphantom{[0]}}} & \shortstack{1.72$\times$\\{\scriptsize [1.65, 1.79]}} & \shortstack{1.24$\times$\\{\scriptsize [1.20, 1.27]}} & \shortstack{1.18$\times$\\{\scriptsize [1.13, 1.23]}} & \shortstack{1.02$\times$\\{\scriptsize [0.96, 1.08]}} & \shortstack{0.70$\times$\\{\scriptsize [0.67, 0.72]}} \\[3pt]
\midrule
\shortstack[l]{Left, both (\%)\\{\scriptsize\vphantom{[0]}}} & \shortstack{$74.1$\\{\scriptsize $[69.5, 78.7]$}} & \shortstack{$97.8$\\{\scriptsize $[87.1, 108.5]$}} & \shortstack{$177.8$\\{\scriptsize $[121.6, 234.0]$}} & \shortstack{$-77.9$\\{\scriptsize $[-215.6, 59.9]$}} & \shortstack{$83.9$\\{\scriptsize $[76.3, 91.4]$}} \\[3pt]
\shortstack[l]{Left, alternative (\%)\\{\scriptsize\vphantom{[0]}}} & \shortstack{$78.9$\\{\scriptsize $[75.0, 82.8]$}} & \shortstack{$97.3$\\{\scriptsize $[88.1, 106.5]$}} & \shortstack{$170.5$\\{\scriptsize $[120.5, 220.5]$}} & \shortstack{$-23.2$\\{\scriptsize $[-119.2, 72.8]$}} & \shortstack{$96.5$\\{\scriptsize $[90.0, 102.9]$}} \\[3pt]
\bottomrule
\end{tabular}
\end{table}

Of 35 format tests, only PDFs failed Holm throughout. Their small initial log gap makes the percent left unstable. I divided final by initial log coefficients, using joint author scores for uncertainty. Above 100\% means the gap widened.

\subsection*{Image formats within labels}
I compare 3+ then 1--2 images against text. Parentheses give posts/people, then authors using both the respective format and text in that subset. I fit all formats jointly with length and flags, adding labels when pooled. Of 20 tests, only 1--2 images on celebratory posts failed Holm's correction.

\begingroup\small\setlength{\parskip}{2pt}
Industry insight (32,222/2,072; 149/968): 1.23$\times$ [1.13, 1.35]; 1.14$\times$ [1.10, 1.18].

Personal story (13,379/1,829; 283/812): 1.50$\times$ [1.39, 1.61]; 1.27$\times$ [1.20, 1.33].

Celebratory (3,836/1,181; 15/118): 1.38$\times$ [1.17, 1.64]; 1.05$\times$ [0.90, 1.22].

Hiring (6,350/1,183; 48/273): 1.59$\times$ [1.37, 1.84]; 1.29$\times$ [1.19, 1.40].

Event (15,540/1,849; 222/403): 2.22$\times$ [2.08, 2.37]; 1.53$\times$ [1.44, 1.63].

Company update (4,306/1,240; 71/184): 1.95$\times$ [1.76, 2.16]; 1.51$\times$ [1.38, 1.65].

Product update (9,474/1,457; 25/276): 1.62$\times$ [1.40, 1.86]; 1.24$\times$ [1.16, 1.33].

Customer highlight (2,663/838; 10/100): 1.35$\times$ [1.05, 1.73]; 1.28$\times$ [1.13, 1.45].

Meme (3,173/719; 8/195): 1.58$\times$ [1.17, 2.14]; 1.28$\times$ [1.15, 1.42].

Non-occasion labels pooled (47,532/2,195; 250/1,200): 1.33$\times$ [1.24, 1.43]; 1.16$\times$ [1.12, 1.20].
\par\endgroup

The smallest estimates were for industry insight with 3+ images and celebratory with 1--2. Rankings are descriptive. Direct overlap was sparse for memes and customer highlights.

\subsection*{Matched pairs and text alone}
I resampled whole authors 5,000 times for percentile intervals. Each pair counted equally. Of 3,850 pooled pairs, 145 tied and 103 had zero text reactions. Only raw ratios exclude zero denominators. Adding one to both counts gave a pooled median of 1.22$\times$ [1.17, 1.27]. Separate matches below can reuse text posts across formats.

3+ images: 281 pairs from 212 people; wins 73.3\% [67.7, 78.6]. Raw median: 1.96$\times$ [1.63, 2.16] (279 pairs from 211 people). All pairs with one added: 1.88$\times$ [1.60, 2.07].

1--2 images: 3,672 pairs from 1,001 people; wins 57.6\% [55.8, 59.4]. Raw median: 1.20$\times$ [1.15, 1.25] (3,571 pairs from 981 people). All pairs with one added: 1.20$\times$ [1.15, 1.25].

All 3 comparisons among text posts in Section~\ref{sec:rq3} passed Holm's correction. I used industry insight as the reference and kept length and text flags.

\subsection*{Company, year and tag checks}
I refit the text-flags model by company identifier parity, year and presence of either tag. Authors can overlap. After posts/people I give 3+ then 1--2 images against text. All 12 passed Holm, including untagged posts. I did not compare subsets formally.

\begingroup\small\setlength{\parskip}{2pt}
Company half A (44,055/1,083): 1.79$\times$ [1.71, 1.89]; 1.24$\times$ [1.20, 1.29].

Company half B (46,889/1,224): 1.69$\times$ [1.60, 1.77]; 1.19$\times$ [1.15, 1.23].

2025 (27,488/1,566): 1.66$\times$ [1.57, 1.75]; 1.16$\times$ [1.12, 1.20].

2026 (63,456/2,290): 1.76$\times$ [1.69, 1.84]; 1.24$\times$ [1.20, 1.28].

Tagged (43,708/2,128): 1.61$\times$ [1.55, 1.68]; 1.15$\times$ [1.11, 1.19].

Untagged (47,236/2,228): 1.81$\times$ [1.71, 1.92]; 1.27$\times$ [1.23, 1.31].
\par\endgroup

\section{Response counts and mix}\label{app:rq4}

I fit the same 21 terms jointly in every regression. I compare formats with text only, model-assigned topic labels with industry insight, and character counts with fewer than 300. Each flag compares presence with absence, holding the other terms fixed. The link-in-text flag denotes a URL with no link card. I use a separate intercept for each person and each calendar month, and cluster uncertainty by person. A post with no recorded response of a given kind counts as zero only if the corresponding field or reaction breakdown is available.

Each bracket gives a pointwise 95\% interval. A star marks a two-sided test passing Holm's correction at 5\% within the family stated below. I test a multiplier against one and a difference in levels against zero. Rounding can put an endpoint at the null. I use unrounded estimates for tests. After estimation I chose four examples for clarity from the ten prespecified rows.

\subsection*{Counts and per-post rates}

The multipliers in Tables~\ref{rq4:total-1} and~\ref{rq4:total-2} compare geometric means of one plus the count on 90,944 posts by 2,303 people. I fit the two rate columns in levels on 70,058 posts by 2,212 people with at least ten reactions per post. Each rate is the number of comments or reposts divided by that post's reactions, times 100. I give each qualifying post equal weight. These ratios do not measure the fraction of people who reacted and then commented or reposted. I cannot match people across actions or separate replies from authors. I apply Holm over all 189 log coefficients and separately over all 168 level coefficients, including the reaction types below.

\begin{table}[H]
\centering
\caption{Counts plus one and changes per 100 reactions (1 of 2). Brackets give 95\% intervals. A star marks a test that passes Holm's correction at 5\%.}\label{rq4:total-1}
\setlength{\tabcolsep}{1.2pt}\scriptsize
\begin{tabular*}{\linewidth}{@{\extracolsep{\fill}}lccccc@{}}
\toprule
Trait & Reactions & Comments & Reposts & \shortstack{Comments\\{per 100}} & \shortstack{Reposts\\{per 100}} \\
\midrule
\shortstack[l]{1--2 images\\{\scriptsize\vphantom{[0]}}} & \shortstack{{\footnotesize 1.22$\times$$^{*}$}\\{{\scriptsize [1.19, 1.25]}}} & \shortstack{{\footnotesize 0.97$\times$}\\{{\scriptsize [0.94, 1.00]}}} & \shortstack{{\footnotesize 1.07$\times$$^{*}$}\\{{\scriptsize [1.05, 1.09]}}} & \shortstack{{\footnotesize $-$3.04$^{*}$}\\{{\scriptsize [$-$3.52, $-$2.55]}}} & \shortstack{{\footnotesize 0.04}\\{{\scriptsize [$-$0.08, 0.17]}}} \\
\addlinespace[2pt]
\shortstack[l]{3+ images\\{\scriptsize\vphantom{[0]}}} & \shortstack{{\footnotesize 1.74$\times$$^{*}$}\\{{\scriptsize [1.68, 1.80]}}} & \shortstack{{\footnotesize 1.23$\times$$^{*}$}\\{{\scriptsize [1.18, 1.28]}}} & \shortstack{{\footnotesize 1.07$\times$$^{*}$}\\{{\scriptsize [1.04, 1.10]}}} & \shortstack{{\footnotesize $-$3.46$^{*}$}\\{{\scriptsize [$-$4.09, $-$2.82]}}} & \shortstack{{\footnotesize $-$0.73$^{*}$}\\{{\scriptsize [$-$0.91, $-$0.55]}}} \\
\addlinespace[2pt]
\shortstack[l]{Video\\{\scriptsize\vphantom{[0]}}} & \shortstack{{\footnotesize 1.16$\times$$^{*}$}\\{{\scriptsize [1.11, 1.21]}}} & \shortstack{{\footnotesize 1.01$\times$}\\{{\scriptsize [0.97, 1.05]}}} & \shortstack{{\footnotesize 1.32$\times$$^{*}$}\\{{\scriptsize [1.27, 1.37]}}} & \shortstack{{\footnotesize $-$2.46$^{*}$}\\{{\scriptsize [$-$3.12, $-$1.80]}}} & \shortstack{{\footnotesize 1.18$^{*}$}\\{{\scriptsize [0.96, 1.39]}}} \\
\addlinespace[2pt]
\shortstack[l]{PDF document\\{\scriptsize\vphantom{[0]}}} & \shortstack{{\footnotesize 0.98$\times$}\\{{\scriptsize [0.92, 1.05]}}} & \shortstack{{\footnotesize 0.86$\times$$^{*}$}\\{{\scriptsize [0.80, 0.92]}}} & \shortstack{{\footnotesize 1.16$\times$$^{*}$}\\{{\scriptsize [1.09, 1.23]}}} & \shortstack{{\footnotesize $-$3.16}\\{{\scriptsize [$-$5.06, $-$1.26]}}} & \shortstack{{\footnotesize 1.49$^{*}$}\\{{\scriptsize [0.91, 2.07]}}} \\
\addlinespace[2pt]
\shortstack[l]{Link card\\{\scriptsize\vphantom{[0]}}} & \shortstack{{\footnotesize 0.69$\times$$^{*}$}\\{{\scriptsize [0.67, 0.71]}}} & \shortstack{{\footnotesize 0.66$\times$$^{*}$}\\{{\scriptsize [0.64, 0.68]}}} & \shortstack{{\footnotesize 1.10$\times$$^{*}$}\\{{\scriptsize [1.07, 1.12]}}} & \shortstack{{\footnotesize $-$4.25$^{*}$}\\{{\scriptsize [$-$4.79, $-$3.71]}}} & \shortstack{{\footnotesize 1.67$^{*}$}\\{{\scriptsize [1.46, 1.88]}}} \\
\midrule
\shortstack[l]{Personal story\\{\scriptsize\vphantom{[0]}}} & \shortstack{{\footnotesize 1.87$\times$$^{*}$}\\{{\scriptsize [1.81, 1.93]}}} & \shortstack{{\footnotesize 1.71$\times$$^{*}$}\\{{\scriptsize [1.65, 1.77]}}} & \shortstack{{\footnotesize 0.90$\times$$^{*}$}\\{{\scriptsize [0.88, 0.91]}}} & \shortstack{{\footnotesize $-$0.05}\\{{\scriptsize [$-$0.68, 0.58]}}} & \shortstack{{\footnotesize $-$1.37$^{*}$}\\{{\scriptsize [$-$1.49, $-$1.25]}}} \\
\addlinespace[2pt]
\shortstack[l]{Celebratory\\{\scriptsize\vphantom{[0]}}} & \shortstack{{\footnotesize 2.11$\times$$^{*}$}\\{{\scriptsize [2.03, 2.20]}}} & \shortstack{{\footnotesize 1.74$\times$$^{*}$}\\{{\scriptsize [1.65, 1.84]}}} & \shortstack{{\footnotesize 1.51$\times$$^{*}$}\\{{\scriptsize [1.45, 1.58]}}} & \shortstack{{\footnotesize $-$0.91}\\{{\scriptsize [$-$1.44, $-$0.37]}}} & \shortstack{{\footnotesize $-$0.09}\\{{\scriptsize [$-$0.27, 0.09]}}} \\
\addlinespace[2pt]
\shortstack[l]{Hiring\\{\scriptsize\vphantom{[0]}}} & \shortstack{{\footnotesize 1.83$\times$$^{*}$}\\{{\scriptsize [1.75, 1.91]}}} & \shortstack{{\footnotesize 1.40$\times$$^{*}$}\\{{\scriptsize [1.33, 1.47]}}} & \shortstack{{\footnotesize 1.73$\times$$^{*}$}\\{{\scriptsize [1.65, 1.81]}}} & \shortstack{{\footnotesize $-$1.87$^{*}$}\\{{\scriptsize [$-$2.61, $-$1.13]}}} & \shortstack{{\footnotesize 2.46$^{*}$}\\{{\scriptsize [2.13, 2.79]}}} \\
\addlinespace[2pt]
\shortstack[l]{Event\\{\scriptsize\vphantom{[0]}}} & \shortstack{{\footnotesize 1.22$\times$$^{*}$}\\{{\scriptsize [1.19, 1.26]}}} & \shortstack{{\footnotesize 0.92$\times$$^{*}$}\\{{\scriptsize [0.89, 0.95]}}} & \shortstack{{\footnotesize 1.08$\times$$^{*}$}\\{{\scriptsize [1.06, 1.11]}}} & \shortstack{{\footnotesize $-$3.16$^{*}$}\\{{\scriptsize [$-$3.67, $-$2.66]}}} & \shortstack{{\footnotesize 0.26}\\{{\scriptsize [0.08, 0.45]}}} \\
\addlinespace[2pt]
\shortstack[l]{Company update\\{\scriptsize\vphantom{[0]}}} & \shortstack{{\footnotesize 1.61$\times$$^{*}$}\\{{\scriptsize [1.55, 1.67]}}} & \shortstack{{\footnotesize 1.20$\times$$^{*}$}\\{{\scriptsize [1.16, 1.24]}}} & \shortstack{{\footnotesize 1.07$\times$$^{*}$}\\{{\scriptsize [1.04, 1.10]}}} & \shortstack{{\footnotesize $-$2.47$^{*}$}\\{{\scriptsize [$-$3.08, $-$1.86]}}} & \shortstack{{\footnotesize $-$0.44$^{*}$}\\{{\scriptsize [$-$0.61, $-$0.28]}}} \\
\addlinespace[2pt]
\shortstack[l]{Product update\\{\scriptsize\vphantom{[0]}}} & \shortstack{{\footnotesize 1.15$\times$$^{*}$}\\{{\scriptsize [1.11, 1.19]}}} & \shortstack{{\footnotesize 1.00$\times$}\\{{\scriptsize [0.97, 1.03]}}} & \shortstack{{\footnotesize 1.19$\times$$^{*}$}\\{{\scriptsize [1.16, 1.23]}}} & \shortstack{{\footnotesize $-$1.79$^{*}$}\\{{\scriptsize [$-$2.27, $-$1.31]}}} & \shortstack{{\footnotesize 0.98$^{*}$}\\{{\scriptsize [0.79, 1.17]}}} \\
\bottomrule
\end{tabular*}
\end{table}

\begin{table}[H]
\centering
\caption{Counts plus one and changes per 100 reactions (2 of 2). Brackets and stars as in Table~\ref{rq4:total-1}.}\label{rq4:total-2}
\setlength{\tabcolsep}{1.2pt}\scriptsize
\begin{tabular*}{\linewidth}{@{\extracolsep{\fill}}lccccc@{}}
\toprule
Trait & Reactions & Comments & Reposts & \shortstack{Comments\\{per 100}} & \shortstack{Reposts\\{per 100}} \\
\midrule
\shortstack[l]{Customer highlight\\{\scriptsize\vphantom{[0]}}} & \shortstack{{\footnotesize 1.08$\times$$^{*}$}\\{{\scriptsize [1.04, 1.12]}}} & \shortstack{{\footnotesize 0.87$\times$$^{*}$}\\{{\scriptsize [0.83, 0.90]}}} & \shortstack{{\footnotesize 1.10$\times$$^{*}$}\\{{\scriptsize [1.06, 1.14]}}} & \shortstack{{\footnotesize $-$3.07$^{*}$}\\{{\scriptsize [$-$3.65, $-$2.48]}}} & \shortstack{{\footnotesize 0.67$^{*}$}\\{{\scriptsize [0.43, 0.90]}}} \\
\addlinespace[2pt]
\shortstack[l]{Meme\\{\scriptsize\vphantom{[0]}}} & \shortstack{{\footnotesize 1.28$\times$$^{*}$}\\{{\scriptsize [1.22, 1.35]}}} & \shortstack{{\footnotesize 1.28$\times$$^{*}$}\\{{\scriptsize [1.23, 1.34]}}} & \shortstack{{\footnotesize 0.94$\times$}\\{{\scriptsize [0.90, 0.98]}}} & \shortstack{{\footnotesize 0.59}\\{{\scriptsize [$-$0.55, 1.73]}}} & \shortstack{{\footnotesize $-$1.15$^{*}$}\\{{\scriptsize [$-$1.57, $-$0.74]}}} \\
\midrule
\shortstack[l]{300--799 chars.\\{\scriptsize\vphantom{[0]}}} & \shortstack{{\footnotesize 1.17$\times$$^{*}$}\\{{\scriptsize [1.14, 1.19]}}} & \shortstack{{\footnotesize 1.17$\times$$^{*}$}\\{{\scriptsize [1.14, 1.20]}}} & \shortstack{{\footnotesize 1.11$\times$$^{*}$}\\{{\scriptsize [1.10, 1.13]}}} & \shortstack{{\footnotesize 0.81$^{*}$}\\{{\scriptsize [0.42, 1.21]}}} & \shortstack{{\footnotesize 0.31$^{*}$}\\{{\scriptsize [0.17, 0.44]}}} \\
\addlinespace[2pt]
\shortstack[l]{800--1,499 chars.\\{\scriptsize\vphantom{[0]}}} & \shortstack{{\footnotesize 1.28$\times$$^{*}$}\\{{\scriptsize [1.25, 1.32]}}} & \shortstack{{\footnotesize 1.34$\times$$^{*}$}\\{{\scriptsize [1.30, 1.38]}}} & \shortstack{{\footnotesize 1.22$\times$$^{*}$}\\{{\scriptsize [1.20, 1.25]}}} & \shortstack{{\footnotesize 1.51$^{*}$}\\{{\scriptsize [1.02, 2.01]}}} & \shortstack{{\footnotesize 0.58$^{*}$}\\{{\scriptsize [0.43, 0.73]}}} \\
\addlinespace[2pt]
\shortstack[l]{1,500+ chars.\\{\scriptsize\vphantom{[0]}}} & \shortstack{{\footnotesize 1.36$\times$$^{*}$}\\{{\scriptsize [1.31, 1.41]}}} & \shortstack{{\footnotesize 1.48$\times$$^{*}$}\\{{\scriptsize [1.43, 1.53]}}} & \shortstack{{\footnotesize 1.36$\times$$^{*}$}\\{{\scriptsize [1.32, 1.40]}}} & \shortstack{{\footnotesize 1.94$^{*}$}\\{{\scriptsize [1.30, 2.57]}}} & \shortstack{{\footnotesize 0.89$^{*}$}\\{{\scriptsize [0.72, 1.07]}}} \\
\midrule
\shortstack[l]{Ends with ?\\{\scriptsize\vphantom{[0]}}} & \shortstack{{\footnotesize 0.87$\times$$^{*}$}\\{{\scriptsize [0.84, 0.90]}}} & \shortstack{{\footnotesize 1.04$\times$}\\{{\scriptsize [1.01, 1.08]}}} & \shortstack{{\footnotesize 0.95$\times$$^{*}$}\\{{\scriptsize [0.93, 0.98]}}} & \shortstack{{\footnotesize 3.50$^{*}$}\\{{\scriptsize [2.48, 4.53]}}} & \shortstack{{\footnotesize $-$0.03}\\{{\scriptsize [$-$0.23, 0.18]}}} \\
\addlinespace[2pt]
\shortstack[l]{Hashtag\\{\scriptsize\vphantom{[0]}}} & \shortstack{{\footnotesize 0.95$\times$$^{*}$}\\{{\scriptsize [0.93, 0.98]}}} & \shortstack{{\footnotesize 0.92$\times$$^{*}$}\\{{\scriptsize [0.90, 0.94]}}} & \shortstack{{\footnotesize 0.98$\times$}\\{{\scriptsize [0.96, 1.00]}}} & \shortstack{{\footnotesize $-$0.48}\\{{\scriptsize [$-$0.88, $-$0.07]}}} & \shortstack{{\footnotesize 0.10}\\{{\scriptsize [$-$0.06, 0.25]}}} \\
\addlinespace[2pt]
\shortstack[l]{Link in text\\{\scriptsize\vphantom{[0]}}} & \shortstack{{\footnotesize 0.81$\times$$^{*}$}\\{{\scriptsize [0.78, 0.83]}}} & \shortstack{{\footnotesize 0.78$\times$$^{*}$}\\{{\scriptsize [0.76, 0.80]}}} & \shortstack{{\footnotesize 1.09$\times$$^{*}$}\\{{\scriptsize [1.07, 1.12]}}} & \shortstack{{\footnotesize $-$1.74$^{*}$}\\{{\scriptsize [$-$2.10, $-$1.38]}}} & \shortstack{{\footnotesize 1.05$^{*}$}\\{{\scriptsize [0.89, 1.22]}}} \\
\addlinespace[2pt]
\shortstack[l]{Tags a person\\{\scriptsize\vphantom{[0]}}} & \shortstack{{\footnotesize 1.15$\times$$^{*}$}\\{{\scriptsize [1.12, 1.17]}}} & \shortstack{{\footnotesize 1.16$\times$$^{*}$}\\{{\scriptsize [1.14, 1.19]}}} & \shortstack{{\footnotesize 1.05$\times$$^{*}$}\\{{\scriptsize [1.03, 1.07]}}} & \shortstack{{\footnotesize 0.12}\\{{\scriptsize [$-$0.16, 0.41]}}} & \shortstack{{\footnotesize 0.06}\\{{\scriptsize [$-$0.04, 0.17]}}} \\
\addlinespace[2pt]
\shortstack[l]{Tags a company\\{\scriptsize\vphantom{[0]}}} & \shortstack{{\footnotesize 1.26$\times$$^{*}$}\\{{\scriptsize [1.23, 1.29]}}} & \shortstack{{\footnotesize 1.16$\times$$^{*}$}\\{{\scriptsize [1.14, 1.19]}}} & \shortstack{{\footnotesize 1.11$\times$$^{*}$}\\{{\scriptsize [1.09, 1.13]}}} & \shortstack{{\footnotesize $-$0.20}\\{{\scriptsize [$-$0.51, 0.11]}}} & \shortstack{{\footnotesize 0.10}\\{{\scriptsize [0.00, 0.19]}}} \\
\bottomrule
\end{tabular*}
\end{table}

\subsection*{Reaction breakdowns}

I observe a breakdown for 87,611 posts by 2,298 people. Of the posts without one, 12 have positive reaction counts. I treat an absent type within a recorded breakdown as zero. For the share models, 70,047 posts by 2,212 people have both a breakdown and at least ten reactions. I divide each type count by the recorded reaction total and multiply by 100. The types do not sum to that total on 541 posts with breakdowns, including 529 in the share sample. I keep those posts in the main fits. Tables~\ref{rq4:type-1} and~\ref{rq4:type-2} give the multipliers for each reaction type. Tables~\ref{rq4:share-1} and~\ref{rq4:share-2} give the changes in shares.

On the 69,518 posts by 2,211 people where the counts agree and the threshold holds, the change in the \emph{insightful} share at 1,500+ characters is 1.70 [1.53, 1.86] percentage points. The change in the \emph{celebrate} share for posts labeled celebratory is 9.00 [8.63, 9.37] points. Both pass Holm across the 126 share checks in this restriction.

\begin{table}[H]
\centering
\caption{Reaction counts plus one, by type (1 of 2). Brackets give 95\% intervals. A star marks a test that passes Holm's correction at 5\%.}\label{rq4:type-1}
\setlength{\tabcolsep}{1.2pt}\scriptsize
\begin{tabular*}{\linewidth}{@{\extracolsep{\fill}}lcccccc@{}}
\toprule
Trait & Like & Celebrate & Love & Support & Insightful & Funny \\
\midrule
\shortstack[l]{1--2 images\\{\scriptsize\vphantom{[0]}}} & \shortstack{{\footnotesize 1.19$\times$$^{*}$}\\{{\scriptsize [1.16, 1.21]}}} & \shortstack{{\footnotesize 1.18$\times$$^{*}$}\\{{\scriptsize [1.15, 1.21]}}} & \shortstack{{\footnotesize 1.25$\times$$^{*}$}\\{{\scriptsize [1.23, 1.28]}}} & \shortstack{{\footnotesize 0.98$\times$}\\{{\scriptsize [0.96, 0.99]}}} & \shortstack{{\footnotesize 0.96$\times$$^{*}$}\\{{\scriptsize [0.95, 0.98]}}} & \shortstack{{\footnotesize 1.04$\times$$^{*}$}\\{{\scriptsize [1.03, 1.06]}}} \\
\addlinespace[2pt]
\shortstack[l]{3+ images\\{\scriptsize\vphantom{[0]}}} & \shortstack{{\footnotesize 1.70$\times$$^{*}$}\\{{\scriptsize [1.64, 1.76]}}} & \shortstack{{\footnotesize 1.55$\times$$^{*}$}\\{{\scriptsize [1.49, 1.61]}}} & \shortstack{{\footnotesize 1.83$\times$$^{*}$}\\{{\scriptsize [1.76, 1.90]}}} & \shortstack{{\footnotesize 1.03$\times$}\\{{\scriptsize [1.01, 1.05]}}} & \shortstack{{\footnotesize 0.91$\times$$^{*}$}\\{{\scriptsize [0.88, 0.93]}}} & \shortstack{{\footnotesize 1.02$\times$}\\{{\scriptsize [1.00, 1.04]}}} \\
\addlinespace[2pt]
\shortstack[l]{Video\\{\scriptsize\vphantom{[0]}}} & \shortstack{{\footnotesize 1.14$\times$$^{*}$}\\{{\scriptsize [1.09, 1.18]}}} & \shortstack{{\footnotesize 1.19$\times$$^{*}$}\\{{\scriptsize [1.15, 1.24]}}} & \shortstack{{\footnotesize 1.34$\times$$^{*}$}\\{{\scriptsize [1.29, 1.39]}}} & \shortstack{{\footnotesize 0.97$\times$}\\{{\scriptsize [0.95, 0.99]}}} & \shortstack{{\footnotesize 0.96$\times$}\\{{\scriptsize [0.94, 0.99]}}} & \shortstack{{\footnotesize 1.04$\times$}\\{{\scriptsize [1.00, 1.09]}}} \\
\addlinespace[2pt]
\shortstack[l]{PDF document\\{\scriptsize\vphantom{[0]}}} & \shortstack{{\footnotesize 0.95$\times$}\\{{\scriptsize [0.90, 1.01]}}} & \shortstack{{\footnotesize 1.01$\times$}\\{{\scriptsize [0.95, 1.06]}}} & \shortstack{{\footnotesize 1.07$\times$}\\{{\scriptsize [1.02, 1.12]}}} & \shortstack{{\footnotesize 0.94$\times$$^{*}$}\\{{\scriptsize [0.90, 0.97]}}} & \shortstack{{\footnotesize 1.03$\times$}\\{{\scriptsize [0.97, 1.10]}}} & \shortstack{{\footnotesize 0.97$\times$}\\{{\scriptsize [0.93, 1.01]}}} \\
\addlinespace[2pt]
\shortstack[l]{Link card\\{\scriptsize\vphantom{[0]}}} & \shortstack{{\footnotesize 0.71$\times$$^{*}$}\\{{\scriptsize [0.68, 0.73]}}} & \shortstack{{\footnotesize 0.81$\times$$^{*}$}\\{{\scriptsize [0.78, 0.83]}}} & \shortstack{{\footnotesize 0.84$\times$$^{*}$}\\{{\scriptsize [0.82, 0.87]}}} & \shortstack{{\footnotesize 0.91$\times$$^{*}$}\\{{\scriptsize [0.89, 0.92]}}} & \shortstack{{\footnotesize 0.94$\times$$^{*}$}\\{{\scriptsize [0.92, 0.96]}}} & \shortstack{{\footnotesize 0.94$\times$$^{*}$}\\{{\scriptsize [0.93, 0.96]}}} \\
\midrule
\shortstack[l]{Personal story\\{\scriptsize\vphantom{[0]}}} & \shortstack{{\footnotesize 1.71$\times$$^{*}$}\\{{\scriptsize [1.66, 1.77]}}} & \shortstack{{\footnotesize 2.12$\times$$^{*}$}\\{{\scriptsize [2.03, 2.20]}}} & \shortstack{{\footnotesize 2.18$\times$$^{*}$}\\{{\scriptsize [2.11, 2.26]}}} & \shortstack{{\footnotesize 1.33$\times$$^{*}$}\\{{\scriptsize [1.31, 1.36]}}} & \shortstack{{\footnotesize 0.77$\times$$^{*}$}\\{{\scriptsize [0.75, 0.78]}}} & \shortstack{{\footnotesize 1.03$\times$}\\{{\scriptsize [1.01, 1.05]}}} \\
\addlinespace[2pt]
\shortstack[l]{Celebratory\\{\scriptsize\vphantom{[0]}}} & \shortstack{{\footnotesize 1.93$\times$$^{*}$}\\{{\scriptsize [1.86, 2.01]}}} & \shortstack{{\footnotesize 3.94$\times$$^{*}$}\\{{\scriptsize [3.73, 4.17]}}} & \shortstack{{\footnotesize 2.12$\times$$^{*}$}\\{{\scriptsize [2.02, 2.22]}}} & \shortstack{{\footnotesize 1.21$\times$$^{*}$}\\{{\scriptsize [1.18, 1.25]}}} & \shortstack{{\footnotesize 0.66$\times$$^{*}$}\\{{\scriptsize [0.64, 0.69]}}} & \shortstack{{\footnotesize 0.96$\times$}\\{{\scriptsize [0.93, 0.99]}}} \\
\addlinespace[2pt]
\shortstack[l]{Hiring\\{\scriptsize\vphantom{[0]}}} & \shortstack{{\footnotesize 1.80$\times$$^{*}$}\\{{\scriptsize [1.73, 1.88]}}} & \shortstack{{\footnotesize 1.88$\times$$^{*}$}\\{{\scriptsize [1.78, 1.97]}}} & \shortstack{{\footnotesize 1.68$\times$$^{*}$}\\{{\scriptsize [1.61, 1.76]}}} & \shortstack{{\footnotesize 1.40$\times$$^{*}$}\\{{\scriptsize [1.37, 1.44]}}} & \shortstack{{\footnotesize 0.65$\times$$^{*}$}\\{{\scriptsize [0.63, 0.67]}}} & \shortstack{{\footnotesize 0.98$\times$}\\{{\scriptsize [0.95, 1.01]}}} \\
\addlinespace[2pt]
\shortstack[l]{Event\\{\scriptsize\vphantom{[0]}}} & \shortstack{{\footnotesize 1.22$\times$$^{*}$}\\{{\scriptsize [1.18, 1.25]}}} & \shortstack{{\footnotesize 1.42$\times$$^{*}$}\\{{\scriptsize [1.38, 1.46]}}} & \shortstack{{\footnotesize 1.29$\times$$^{*}$}\\{{\scriptsize [1.25, 1.32]}}} & \shortstack{{\footnotesize 1.02$\times$}\\{{\scriptsize [1.01, 1.03]}}} & \shortstack{{\footnotesize 0.67$\times$$^{*}$}\\{{\scriptsize [0.65, 0.69]}}} & \shortstack{{\footnotesize 0.94$\times$$^{*}$}\\{{\scriptsize [0.92, 0.96]}}} \\
\addlinespace[2pt]
\shortstack[l]{Company update\\{\scriptsize\vphantom{[0]}}} & \shortstack{{\footnotesize 1.54$\times$$^{*}$}\\{{\scriptsize [1.49, 1.59]}}} & \shortstack{{\footnotesize 1.94$\times$$^{*}$}\\{{\scriptsize [1.86, 2.02]}}} & \shortstack{{\footnotesize 2.02$\times$$^{*}$}\\{{\scriptsize [1.95, 2.10]}}} & \shortstack{{\footnotesize 1.16$\times$$^{*}$}\\{{\scriptsize [1.14, 1.19]}}} & \shortstack{{\footnotesize 0.67$\times$$^{*}$}\\{{\scriptsize [0.65, 0.69]}}} & \shortstack{{\footnotesize 1.01$\times$}\\{{\scriptsize [0.98, 1.04]}}} \\
\addlinespace[2pt]
\shortstack[l]{Product update\\{\scriptsize\vphantom{[0]}}} & \shortstack{{\footnotesize 1.12$\times$$^{*}$}\\{{\scriptsize [1.09, 1.16]}}} & \shortstack{{\footnotesize 1.48$\times$$^{*}$}\\{{\scriptsize [1.42, 1.53]}}} & \shortstack{{\footnotesize 1.19$\times$$^{*}$}\\{{\scriptsize [1.15, 1.23]}}} & \shortstack{{\footnotesize 0.99$\times$}\\{{\scriptsize [0.98, 1.01]}}} & \shortstack{{\footnotesize 0.79$\times$$^{*}$}\\{{\scriptsize [0.77, 0.81]}}} & \shortstack{{\footnotesize 0.95$\times$$^{*}$}\\{{\scriptsize [0.93, 0.98]}}} \\
\bottomrule
\end{tabular*}
\end{table}

\begin{table}[H]
\centering
\caption{Reaction counts plus one, by type (2 of 2). Brackets and stars as in Table~\ref{rq4:type-1}.}\label{rq4:type-2}
\setlength{\tabcolsep}{1.2pt}\scriptsize
\begin{tabular*}{\linewidth}{@{\extracolsep{\fill}}lcccccc@{}}
\toprule
Trait & Like & Celebrate & Love & Support & Insightful & Funny \\
\midrule
\shortstack[l]{Customer highlight\\{\scriptsize\vphantom{[0]}}} & \shortstack{{\footnotesize 1.04$\times$}\\{{\scriptsize [1.01, 1.08]}}} & \shortstack{{\footnotesize 1.44$\times$$^{*}$}\\{{\scriptsize [1.38, 1.50]}}} & \shortstack{{\footnotesize 1.24$\times$$^{*}$}\\{{\scriptsize [1.19, 1.28]}}} & \shortstack{{\footnotesize 0.98$\times$}\\{{\scriptsize [0.96, 1.00]}}} & \shortstack{{\footnotesize 0.70$\times$$^{*}$}\\{{\scriptsize [0.67, 0.72]}}} & \shortstack{{\footnotesize 0.94$\times$$^{*}$}\\{{\scriptsize [0.92, 0.96]}}} \\
\addlinespace[2pt]
\shortstack[l]{Meme\\{\scriptsize\vphantom{[0]}}} & \shortstack{{\footnotesize 0.99$\times$}\\{{\scriptsize [0.95, 1.03]}}} & \shortstack{{\footnotesize 0.91$\times$$^{*}$}\\{{\scriptsize [0.87, 0.96]}}} & \shortstack{{\footnotesize 1.00$\times$}\\{{\scriptsize [0.95, 1.05]}}} & \shortstack{{\footnotesize 1.01$\times$}\\{{\scriptsize [0.99, 1.03]}}} & \shortstack{{\footnotesize 0.71$\times$$^{*}$}\\{{\scriptsize [0.68, 0.73]}}} & \shortstack{{\footnotesize 5.31$\times$$^{*}$}\\{{\scriptsize [4.73, 5.95]}}} \\
\midrule
\shortstack[l]{300--799 chars.\\{\scriptsize\vphantom{[0]}}} & \shortstack{{\footnotesize 1.15$\times$$^{*}$}\\{{\scriptsize [1.13, 1.18]}}} & \shortstack{{\footnotesize 1.10$\times$$^{*}$}\\{{\scriptsize [1.08, 1.12]}}} & \shortstack{{\footnotesize 1.08$\times$$^{*}$}\\{{\scriptsize [1.06, 1.10]}}} & \shortstack{{\footnotesize 1.07$\times$$^{*}$}\\{{\scriptsize [1.06, 1.08]}}} & \shortstack{{\footnotesize 1.11$\times$$^{*}$}\\{{\scriptsize [1.09, 1.12]}}} & \shortstack{{\footnotesize 0.96$\times$$^{*}$}\\{{\scriptsize [0.94, 0.97]}}} \\
\addlinespace[2pt]
\shortstack[l]{800--1,499 chars.\\{\scriptsize\vphantom{[0]}}} & \shortstack{{\footnotesize 1.26$\times$$^{*}$}\\{{\scriptsize [1.22, 1.29]}}} & \shortstack{{\footnotesize 1.17$\times$$^{*}$}\\{{\scriptsize [1.14, 1.20]}}} & \shortstack{{\footnotesize 1.18$\times$$^{*}$}\\{{\scriptsize [1.15, 1.20]}}} & \shortstack{{\footnotesize 1.12$\times$$^{*}$}\\{{\scriptsize [1.11, 1.14]}}} & \shortstack{{\footnotesize 1.27$\times$$^{*}$}\\{{\scriptsize [1.25, 1.30]}}} & \shortstack{{\footnotesize 0.92$\times$$^{*}$}\\{{\scriptsize [0.90, 0.93]}}} \\
\addlinespace[2pt]
\shortstack[l]{1,500+ chars.\\{\scriptsize\vphantom{[0]}}} & \shortstack{{\footnotesize 1.32$\times$$^{*}$}\\{{\scriptsize [1.27, 1.36]}}} & \shortstack{{\footnotesize 1.20$\times$$^{*}$}\\{{\scriptsize [1.16, 1.24]}}} & \shortstack{{\footnotesize 1.26$\times$$^{*}$}\\{{\scriptsize [1.22, 1.30]}}} & \shortstack{{\footnotesize 1.19$\times$$^{*}$}\\{{\scriptsize [1.17, 1.22]}}} & \shortstack{{\footnotesize 1.49$\times$$^{*}$}\\{{\scriptsize [1.44, 1.53]}}} & \shortstack{{\footnotesize 0.91$\times$$^{*}$}\\{{\scriptsize [0.88, 0.95]}}} \\
\midrule
\shortstack[l]{Ends with ?\\{\scriptsize\vphantom{[0]}}} & \shortstack{{\footnotesize 0.88$\times$$^{*}$}\\{{\scriptsize [0.85, 0.91]}}} & \shortstack{{\footnotesize 0.84$\times$$^{*}$}\\{{\scriptsize [0.81, 0.86]}}} & \shortstack{{\footnotesize 0.86$\times$$^{*}$}\\{{\scriptsize [0.84, 0.89]}}} & \shortstack{{\footnotesize 0.96$\times$}\\{{\scriptsize [0.94, 0.99]}}} & \shortstack{{\footnotesize 1.04$\times$}\\{{\scriptsize [1.01, 1.07]}}} & \shortstack{{\footnotesize 1.03$\times$}\\{{\scriptsize [1.00, 1.05]}}} \\
\addlinespace[2pt]
\shortstack[l]{Hashtag\\{\scriptsize\vphantom{[0]}}} & \shortstack{{\footnotesize 0.95$\times$$^{*}$}\\{{\scriptsize [0.93, 0.98]}}} & \shortstack{{\footnotesize 0.96$\times$$^{*}$}\\{{\scriptsize [0.94, 0.98]}}} & \shortstack{{\footnotesize 0.94$\times$$^{*}$}\\{{\scriptsize [0.92, 0.95]}}} & \shortstack{{\footnotesize 0.97$\times$$^{*}$}\\{{\scriptsize [0.96, 0.98]}}} & \shortstack{{\footnotesize 0.98$\times$}\\{{\scriptsize [0.97, 0.99]}}} & \shortstack{{\footnotesize 1.00$\times$}\\{{\scriptsize [0.98, 1.01]}}} \\
\addlinespace[2pt]
\shortstack[l]{Link in text\\{\scriptsize\vphantom{[0]}}} & \shortstack{{\footnotesize 0.83$\times$$^{*}$}\\{{\scriptsize [0.80, 0.85]}}} & \shortstack{{\footnotesize 0.87$\times$$^{*}$}\\{{\scriptsize [0.85, 0.90]}}} & \shortstack{{\footnotesize 0.84$\times$$^{*}$}\\{{\scriptsize [0.82, 0.86]}}} & \shortstack{{\footnotesize 0.96$\times$$^{*}$}\\{{\scriptsize [0.95, 0.98]}}} & \shortstack{{\footnotesize 0.98$\times$}\\{{\scriptsize [0.97, 1.00]}}} & \shortstack{{\footnotesize 0.94$\times$$^{*}$}\\{{\scriptsize [0.92, 0.96]}}} \\
\addlinespace[2pt]
\shortstack[l]{Tags a person\\{\scriptsize\vphantom{[0]}}} & \shortstack{{\footnotesize 1.12$\times$$^{*}$}\\{{\scriptsize [1.10, 1.15]}}} & \shortstack{{\footnotesize 1.25$\times$$^{*}$}\\{{\scriptsize [1.22, 1.28]}}} & \shortstack{{\footnotesize 1.21$\times$$^{*}$}\\{{\scriptsize [1.19, 1.24]}}} & \shortstack{{\footnotesize 1.00$\times$}\\{{\scriptsize [0.99, 1.01]}}} & \shortstack{{\footnotesize 0.92$\times$$^{*}$}\\{{\scriptsize [0.91, 0.93]}}} & \shortstack{{\footnotesize 0.99$\times$}\\{{\scriptsize [0.96, 1.01]}}} \\
\addlinespace[2pt]
\shortstack[l]{Tags a company\\{\scriptsize\vphantom{[0]}}} & \shortstack{{\footnotesize 1.24$\times$$^{*}$}\\{{\scriptsize [1.21, 1.26]}}} & \shortstack{{\footnotesize 1.34$\times$$^{*}$}\\{{\scriptsize [1.31, 1.36]}}} & \shortstack{{\footnotesize 1.17$\times$$^{*}$}\\{{\scriptsize [1.15, 1.19]}}} & \shortstack{{\footnotesize 1.02$\times$$^{*}$}\\{{\scriptsize [1.01, 1.03]}}} & \shortstack{{\footnotesize 0.99$\times$}\\{{\scriptsize [0.98, 1.00]}}} & \shortstack{{\footnotesize 0.98$\times$}\\{{\scriptsize [0.95, 1.01]}}} \\
\bottomrule
\end{tabular*}
\end{table}

\begin{table}[H]
\centering
\caption{Changes in shares of reactions, in percentage points (1 of 2). Brackets give 95\% intervals. A star marks a test that passes Holm's correction at 5\%.}\label{rq4:share-1}
\setlength{\tabcolsep}{1.2pt}\scriptsize
\begin{tabular*}{\linewidth}{@{\extracolsep{\fill}}lcccccc@{}}
\toprule
Trait & Like & Celebrate & Love & Support & Insightful & Funny \\
\midrule
\shortstack[l]{1--2 images\\{\scriptsize\vphantom{[0]}}} & \shortstack{{\footnotesize $-$0.88$^{*}$}\\{{\scriptsize [$-$1.17, $-$0.59]}}} & \shortstack{{\footnotesize 0.23}\\{{\scriptsize [0.04, 0.41]}}} & \shortstack{{\footnotesize 1.31$^{*}$}\\{{\scriptsize [1.14, 1.48]}}} & \shortstack{{\footnotesize $-$0.33$^{*}$}\\{{\scriptsize [$-$0.42, $-$0.24]}}} & \shortstack{{\footnotesize $-$0.37$^{*}$}\\{{\scriptsize [$-$0.48, $-$0.25]}}} & \shortstack{{\footnotesize 0.02}\\{{\scriptsize [$-$0.15, 0.19]}}} \\
\addlinespace[2pt]
\shortstack[l]{3+ images\\{\scriptsize\vphantom{[0]}}} & \shortstack{{\footnotesize $-$0.84$^{*}$}\\{{\scriptsize [$-$1.23, $-$0.44]}}} & \shortstack{{\footnotesize $-$0.03}\\{{\scriptsize [$-$0.29, 0.23]}}} & \shortstack{{\footnotesize 2.32$^{*}$}\\{{\scriptsize [2.07, 2.57]}}} & \shortstack{{\footnotesize $-$0.54$^{*}$}\\{{\scriptsize [$-$0.65, $-$0.43]}}} & \shortstack{{\footnotesize $-$0.78$^{*}$}\\{{\scriptsize [$-$0.92, $-$0.63]}}} & \shortstack{{\footnotesize $-$0.16}\\{{\scriptsize [$-$0.33, 0.02]}}} \\
\addlinespace[2pt]
\shortstack[l]{Video\\{\scriptsize\vphantom{[0]}}} & \shortstack{{\footnotesize $-$1.31$^{*}$}\\{{\scriptsize [$-$1.83, $-$0.79]}}} & \shortstack{{\footnotesize 0.43}\\{{\scriptsize [0.17, 0.68]}}} & \shortstack{{\footnotesize 2.08$^{*}$}\\{{\scriptsize [1.83, 2.33]}}} & \shortstack{{\footnotesize $-$0.36$^{*}$}\\{{\scriptsize [$-$0.46, $-$0.25]}}} & \shortstack{{\footnotesize $-$0.72$^{*}$}\\{{\scriptsize [$-$0.87, $-$0.56]}}} & \shortstack{{\footnotesize $-$0.19}\\{{\scriptsize [$-$0.60, 0.22]}}} \\
\addlinespace[2pt]
\shortstack[l]{PDF document\\{\scriptsize\vphantom{[0]}}} & \shortstack{{\footnotesize $-$0.78}\\{{\scriptsize [$-$1.56, 0.00]}}} & \shortstack{{\footnotesize 0.07}\\{{\scriptsize [$-$0.45, 0.59]}}} & \shortstack{{\footnotesize 1.07$^{*}$}\\{{\scriptsize [0.64, 1.50]}}} & \shortstack{{\footnotesize $-$0.32}\\{{\scriptsize [$-$0.53, $-$0.11]}}} & \shortstack{{\footnotesize 0.65}\\{{\scriptsize [0.16, 1.14]}}} & \shortstack{{\footnotesize $-$0.66}\\{{\scriptsize [$-$1.11, $-$0.21]}}} \\
\addlinespace[2pt]
\shortstack[l]{Link card\\{\scriptsize\vphantom{[0]}}} & \shortstack{{\footnotesize 1.00$^{*}$}\\{{\scriptsize [0.62, 1.37]}}} & \shortstack{{\footnotesize $-$0.42$^{*}$}\\{{\scriptsize [$-$0.66, $-$0.18]}}} & \shortstack{{\footnotesize 0.19}\\{{\scriptsize [$-$0.02, 0.39]}}} & \shortstack{{\footnotesize $-$0.16}\\{{\scriptsize [$-$0.28, $-$0.04]}}} & \shortstack{{\footnotesize 0.08}\\{{\scriptsize [$-$0.09, 0.25]}}} & \shortstack{{\footnotesize $-$0.67$^{*}$}\\{{\scriptsize [$-$0.87, $-$0.46]}}} \\
\midrule
\shortstack[l]{Personal story\\{\scriptsize\vphantom{[0]}}} & \shortstack{{\footnotesize $-$6.52$^{*}$}\\{{\scriptsize [$-$6.90, $-$6.13]}}} & \shortstack{{\footnotesize 4.29$^{*}$}\\{{\scriptsize [3.99, 4.58]}}} & \shortstack{{\footnotesize 4.31$^{*}$}\\{{\scriptsize [4.06, 4.57]}}} & \shortstack{{\footnotesize 0.86$^{*}$}\\{{\scriptsize [0.74, 0.99]}}} & \shortstack{{\footnotesize $-$3.02$^{*}$}\\{{\scriptsize [$-$3.19, $-$2.85]}}} & \shortstack{{\footnotesize 0.07}\\{{\scriptsize [$-$0.13, 0.27]}}} \\
\addlinespace[2pt]
\shortstack[l]{Celebratory\\{\scriptsize\vphantom{[0]}}} & \shortstack{{\footnotesize $-$6.77$^{*}$}\\{{\scriptsize [$-$7.18, $-$6.36]}}} & \shortstack{{\footnotesize 8.99$^{*}$}\\{{\scriptsize [8.63, 9.36]}}} & \shortstack{{\footnotesize 1.67$^{*}$}\\{{\scriptsize [1.48, 1.87]}}} & \shortstack{{\footnotesize $-$0.07}\\{{\scriptsize [$-$0.16, 0.01]}}} & \shortstack{{\footnotesize $-$3.65$^{*}$}\\{{\scriptsize [$-$3.82, $-$3.47]}}} & \shortstack{{\footnotesize $-$0.20}\\{{\scriptsize [$-$0.43, 0.02]}}} \\
\addlinespace[2pt]
\shortstack[l]{Hiring\\{\scriptsize\vphantom{[0]}}} & \shortstack{{\footnotesize $-$0.46}\\{{\scriptsize [$-$0.93, 0.01]}}} & \shortstack{{\footnotesize 2.41$^{*}$}\\{{\scriptsize [2.09, 2.73]}}} & \shortstack{{\footnotesize 1.23$^{*}$}\\{{\scriptsize [0.96, 1.50]}}} & \shortstack{{\footnotesize 0.73$^{*}$}\\{{\scriptsize [0.60, 0.85]}}} & \shortstack{{\footnotesize $-$3.68$^{*}$}\\{{\scriptsize [$-$3.85, $-$3.50]}}} & \shortstack{{\footnotesize $-$0.29}\\{{\scriptsize [$-$0.61, 0.03]}}} \\
\addlinespace[2pt]
\shortstack[l]{Event\\{\scriptsize\vphantom{[0]}}} & \shortstack{{\footnotesize $-$0.53$^{*}$}\\{{\scriptsize [$-$0.82, $-$0.23]}}} & \shortstack{{\footnotesize 2.51$^{*}$}\\{{\scriptsize [2.30, 2.72]}}} & \shortstack{{\footnotesize 1.57$^{*}$}\\{{\scriptsize [1.40, 1.75]}}} & \shortstack{{\footnotesize 0.08}\\{{\scriptsize [0.00, 0.15]}}} & \shortstack{{\footnotesize $-$3.24$^{*}$}\\{{\scriptsize [$-$3.41, $-$3.07]}}} & \shortstack{{\footnotesize $-$0.39$^{*}$}\\{{\scriptsize [$-$0.60, $-$0.18]}}} \\
\addlinespace[2pt]
\shortstack[l]{Company update\\{\scriptsize\vphantom{[0]}}} & \shortstack{{\footnotesize $-$4.18$^{*}$}\\{{\scriptsize [$-$4.56, $-$3.81]}}} & \shortstack{{\footnotesize 3.41$^{*}$}\\{{\scriptsize [3.14, 3.68]}}} & \shortstack{{\footnotesize 3.90$^{*}$}\\{{\scriptsize [3.63, 4.17]}}} & \shortstack{{\footnotesize 0.25$^{*}$}\\{{\scriptsize [0.15, 0.35]}}} & \shortstack{{\footnotesize $-$3.36$^{*}$}\\{{\scriptsize [$-$3.53, $-$3.19]}}} & \shortstack{{\footnotesize $-$0.03}\\{{\scriptsize [$-$0.28, 0.23]}}} \\
\addlinespace[2pt]
\shortstack[l]{Product update\\{\scriptsize\vphantom{[0]}}} & \shortstack{{\footnotesize $-$1.77$^{*}$}\\{{\scriptsize [$-$2.11, $-$1.44]}}} & \shortstack{{\footnotesize 3.38$^{*}$}\\{{\scriptsize [3.13, 3.62]}}} & \shortstack{{\footnotesize 0.98$^{*}$}\\{{\scriptsize [0.79, 1.18]}}} & \shortstack{{\footnotesize $-$0.04}\\{{\scriptsize [$-$0.11, 0.03]}}} & \shortstack{{\footnotesize $-$2.44$^{*}$}\\{{\scriptsize [$-$2.61, $-$2.26]}}} & \shortstack{{\footnotesize $-$0.14}\\{{\scriptsize [$-$0.37, 0.10]}}} \\
\bottomrule
\end{tabular*}
\end{table}

\begin{table}[H]
\centering
\caption{Changes in shares of reactions, in percentage points (2 of 2). Brackets and stars as in Table~\ref{rq4:share-1}.}\label{rq4:share-2}
\setlength{\tabcolsep}{1.2pt}\scriptsize
\begin{tabular*}{\linewidth}{@{\extracolsep{\fill}}lcccccc@{}}
\toprule
Trait & Like & Celebrate & Love & Support & Insightful & Funny \\
\midrule
\shortstack[l]{Customer highlight\\{\scriptsize\vphantom{[0]}}} & \shortstack{{\footnotesize $-$2.77$^{*}$}\\{{\scriptsize [$-$3.23, $-$2.32]}}} & \shortstack{{\footnotesize 3.62$^{*}$}\\{{\scriptsize [3.29, 3.96]}}} & \shortstack{{\footnotesize 2.06$^{*}$}\\{{\scriptsize [1.79, 2.33]}}} & \shortstack{{\footnotesize $-$0.01}\\{{\scriptsize [$-$0.11, 0.09]}}} & \shortstack{{\footnotesize $-$2.80$^{*}$}\\{{\scriptsize [$-$2.99, $-$2.61]}}} & \shortstack{{\footnotesize $-$0.13}\\{{\scriptsize [$-$0.30, 0.03]}}} \\
\addlinespace[2pt]
\shortstack[l]{Meme\\{\scriptsize\vphantom{[0]}}} & \shortstack{{\footnotesize $-$18.26$^{*}$}\\{{\scriptsize [$-$19.36, $-$17.15]}}} & \shortstack{{\footnotesize $-$1.35$^{*}$}\\{{\scriptsize [$-$1.69, $-$1.01]}}} & \shortstack{{\footnotesize $-$1.27$^{*}$}\\{{\scriptsize [$-$1.79, $-$0.75]}}} & \shortstack{{\footnotesize $-$0.19}\\{{\scriptsize [$-$0.31, $-$0.07]}}} & \shortstack{{\footnotesize $-$3.29$^{*}$}\\{{\scriptsize [$-$3.54, $-$3.05]}}} & \shortstack{{\footnotesize 24.39$^{*}$}\\{{\scriptsize [22.90, 25.88]}}} \\
\midrule
\shortstack[l]{300--799 chars.\\{\scriptsize\vphantom{[0]}}} & \shortstack{{\footnotesize 0.12}\\{{\scriptsize [$-$0.15, 0.38]}}} & \shortstack{{\footnotesize 0.00}\\{{\scriptsize [$-$0.16, 0.17]}}} & \shortstack{{\footnotesize $-$0.02}\\{{\scriptsize [$-$0.16, 0.12]}}} & \shortstack{{\footnotesize 0.18$^{*}$}\\{{\scriptsize [0.11, 0.25]}}} & \shortstack{{\footnotesize 0.42$^{*}$}\\{{\scriptsize [0.33, 0.51]}}} & \shortstack{{\footnotesize $-$0.72$^{*}$}\\{{\scriptsize [$-$0.89, $-$0.55]}}} \\
\addlinespace[2pt]
\shortstack[l]{800--1,499 chars.\\{\scriptsize\vphantom{[0]}}} & \shortstack{{\footnotesize $-$0.28}\\{{\scriptsize [$-$0.60, 0.03]}}} & \shortstack{{\footnotesize $-$0.05}\\{{\scriptsize [$-$0.23, 0.14]}}} & \shortstack{{\footnotesize 0.16}\\{{\scriptsize [$-$0.01, 0.32]}}} & \shortstack{{\footnotesize 0.25$^{*}$}\\{{\scriptsize [0.16, 0.33]}}} & \shortstack{{\footnotesize 0.99$^{*}$}\\{{\scriptsize [0.87, 1.10]}}} & \shortstack{{\footnotesize $-$1.12$^{*}$}\\{{\scriptsize [$-$1.36, $-$0.87]}}} \\
\addlinespace[2pt]
\shortstack[l]{1,500+ chars.\\{\scriptsize\vphantom{[0]}}} & \shortstack{{\footnotesize $-$1.08$^{*}$}\\{{\scriptsize [$-$1.48, $-$0.67]}}} & \shortstack{{\footnotesize $-$0.29}\\{{\scriptsize [$-$0.52, $-$0.07]}}} & \shortstack{{\footnotesize 0.36$^{*}$}\\{{\scriptsize [0.16, 0.57]}}} & \shortstack{{\footnotesize 0.40$^{*}$}\\{{\scriptsize [0.29, 0.50]}}} & \shortstack{{\footnotesize 1.69$^{*}$}\\{{\scriptsize [1.52, 1.86]}}} & \shortstack{{\footnotesize $-$1.11$^{*}$}\\{{\scriptsize [$-$1.50, $-$0.73]}}} \\
\midrule
\shortstack[l]{Ends with ?\\{\scriptsize\vphantom{[0]}}} & \shortstack{{\footnotesize 0.92$^{*}$}\\{{\scriptsize [0.44, 1.40]}}} & \shortstack{{\footnotesize $-$1.01$^{*}$}\\{{\scriptsize [$-$1.24, $-$0.78]}}} & \shortstack{{\footnotesize $-$0.76$^{*}$}\\{{\scriptsize [$-$1.01, $-$0.51]}}} & \shortstack{{\footnotesize 0.05}\\{{\scriptsize [$-$0.11, 0.20]}}} & \shortstack{{\footnotesize 0.45$^{*}$}\\{{\scriptsize [0.23, 0.67]}}} & \shortstack{{\footnotesize 0.31}\\{{\scriptsize [0.02, 0.61]}}} \\
\addlinespace[2pt]
\shortstack[l]{Hashtag\\{\scriptsize\vphantom{[0]}}} & \shortstack{{\footnotesize 0.54$^{*}$}\\{{\scriptsize [0.23, 0.85]}}} & \shortstack{{\footnotesize $-$0.03}\\{{\scriptsize [$-$0.22, 0.16]}}} & \shortstack{{\footnotesize $-$0.23}\\{{\scriptsize [$-$0.39, $-$0.07]}}} & \shortstack{{\footnotesize $-$0.04}\\{{\scriptsize [$-$0.12, 0.04]}}} & \shortstack{{\footnotesize $-$0.03}\\{{\scriptsize [$-$0.13, 0.08]}}} & \shortstack{{\footnotesize $-$0.20}\\{{\scriptsize [$-$0.43, 0.02]}}} \\
\addlinespace[2pt]
\shortstack[l]{Link in text\\{\scriptsize\vphantom{[0]}}} & \shortstack{{\footnotesize 0.91$^{*}$}\\{{\scriptsize [0.64, 1.17]}}} & \shortstack{{\footnotesize 0.02}\\{{\scriptsize [$-$0.16, 0.19]}}} & \shortstack{{\footnotesize $-$0.56$^{*}$}\\{{\scriptsize [$-$0.71, $-$0.41]}}} & \shortstack{{\footnotesize 0.05}\\{{\scriptsize [$-$0.04, 0.13]}}} & \shortstack{{\footnotesize $-$0.05}\\{{\scriptsize [$-$0.15, 0.04]}}} & \shortstack{{\footnotesize $-$0.33$^{*}$}\\{{\scriptsize [$-$0.46, $-$0.20]}}} \\
\addlinespace[2pt]
\shortstack[l]{Tags a person\\{\scriptsize\vphantom{[0]}}} & \shortstack{{\footnotesize $-$1.35$^{*}$}\\{{\scriptsize [$-$1.58, $-$1.13]}}} & \shortstack{{\footnotesize 1.16$^{*}$}\\{{\scriptsize [1.03, 1.30]}}} & \shortstack{{\footnotesize 0.87$^{*}$}\\{{\scriptsize [0.75, 0.99]}}} & \shortstack{{\footnotesize $-$0.12$^{*}$}\\{{\scriptsize [$-$0.18, $-$0.06]}}} & \shortstack{{\footnotesize $-$0.50$^{*}$}\\{{\scriptsize [$-$0.58, $-$0.43]}}} & \shortstack{{\footnotesize $-$0.07}\\{{\scriptsize [$-$0.29, 0.14]}}} \\
\addlinespace[2pt]
\shortstack[l]{Tags a company\\{\scriptsize\vphantom{[0]}}} & \shortstack{{\footnotesize $-$0.57$^{*}$}\\{{\scriptsize [$-$0.83, $-$0.32]}}} & \shortstack{{\footnotesize 1.59$^{*}$}\\{{\scriptsize [1.44, 1.74]}}} & \shortstack{{\footnotesize $-$0.13}\\{{\scriptsize [$-$0.26, 0.00]}}} & \shortstack{{\footnotesize $-$0.24$^{*}$}\\{{\scriptsize [$-$0.31, $-$0.18]}}} & \shortstack{{\footnotesize $-$0.37$^{*}$}\\{{\scriptsize [$-$0.45, $-$0.29]}}} & \shortstack{{\footnotesize $-$0.27}\\{{\scriptsize [$-$0.54, 0.00]}}} \\
\bottomrule
\end{tabular*}
\end{table}

\subsection*{Testing the same multiplier}

I compare the multiplier for each response with the reaction multiplier (Tables~\ref{rq4:paired-1} and~\ref{rq4:paired-2}). Each cell is their ratio. Below one, comments or reposts rise less than reactions or fall further. I fit a paired version of a stacked regression with separate slopes and intercepts by outcome. With identical rows and predictors, the interaction estimate equals the slope from regressing $\log(1+C)-\log(1+R)$ on the same predictors, where $C$ counts comments and $R$ counts reactions. I repeat this with reposts in place of comments. Using the paired difference keeps the covariance between responses on the same post and across a person's posts. I check the slope identity numerically for every contrast.

Adding one can compress a change in a rare response. Equal scaling of expected counts need not imply equal log slopes. For that reason, I also compare Poisson multipliers, subtracting paired person-level contributions to the two estimated log slopes before computing the variance. A person with no positive counts for one outcome contributes zero to its score. Each outcome has its own intercepts. The union of contributing samples includes 90,897 posts by 2,299 people for the comment comparison and 90,907 by 2,300 for reposts.

I adjust the 42 tests together within each specification. On the log scale 18 comment and 16 repost comparisons pass, covering 21 traits; 0 pass neither test. For Poisson, 10 comment and 12 repost comparisons pass, covering 18 traits; 3 pass neither. The latter are PDF documents, the celebratory label and company tags. Failure to reject does not establish equal scaling. These tests cover response totals only. The reaction-type share tests address a different question.

A ratio below one does not rule out changes in views alone. Consider two hypothetical authors who each write one industry insight post and one personal story. Each industry insight post gets 2,000 views. The first gets 160 reactions and 2 reposts, the second 40 reactions and 18 reposts. Suppose the first author's personal story gets twice as many views and the second author's gets half as many, with each author's response rates per view unchanged. Expected reactions rise from 200 to 340 and reposts fall from 20 to 13. With one pair per author and only author and post type as predictors, the Poisson multipliers are ratios of totals. Their ratio is $(13/20)/(340/200) \approx 0.38$.

The direction of the repost comparison even depends on the scale for some lengths. For 300--799 characters, I get a repost-to-reaction multiplier ratio of 0.95$\times$ [0.93, 0.98] on the log scale and 1.20$\times$ [1.09, 1.31] on raw counts. For 800--1,499 characters the corresponding estimates are 0.95$\times$ [0.93, 0.98] and 1.35$\times$ [1.21, 1.51]. All four pass their respective corrections. Adding one and comparing geometric means can give a different answer from comparing average counts, even with precise estimates.

\begin{table}[H]
\centering
\caption{Comment and repost multipliers divided by the reaction multiplier (1 of 2). Brackets give 95\% intervals. A star marks a test that passes Holm's correction at 5\%.}\label{rq4:paired-1}
\setlength{\tabcolsep}{1.2pt}\scriptsize
\begin{tabular*}{\linewidth}{@{\extracolsep{\fill}}lcccc@{}}
\toprule
\shortstack[l]{Trait\\{\scriptsize\vphantom{[0]}}} & \shortstack{Log model\\{comments}} & \shortstack{Log model\\{reposts}} & \shortstack{Poisson\\{comments}} & \shortstack{Poisson\\{reposts}} \\
\midrule
\shortstack[l]{1--2 images\\{\scriptsize\vphantom{[0]}}} & \shortstack{{\footnotesize 0.80$\times$$^{*}$}\\{{\scriptsize [0.78, 0.81]}}} & \shortstack{{\footnotesize 0.88$\times$$^{*}$}\\{{\scriptsize [0.86, 0.90]}}} & \shortstack{{\footnotesize 0.80$\times$$^{*}$}\\{{\scriptsize [0.74, 0.85]}}} & \shortstack{{\footnotesize 1.10$\times$}\\{{\scriptsize [0.99, 1.24]}}} \\
\addlinespace[2pt]
\shortstack[l]{3+ images\\{\scriptsize\vphantom{[0]}}} & \shortstack{{\footnotesize 0.70$\times$$^{*}$}\\{{\scriptsize [0.68, 0.73]}}} & \shortstack{{\footnotesize 0.62$\times$$^{*}$}\\{{\scriptsize [0.59, 0.64]}}} & \shortstack{{\footnotesize 0.72$\times$$^{*}$}\\{{\scriptsize [0.65, 0.78]}}} & \shortstack{{\footnotesize 0.84$\times$}\\{{\scriptsize [0.71, 1.00]}}} \\
\addlinespace[2pt]
\shortstack[l]{Video\\{\scriptsize\vphantom{[0]}}} & \shortstack{{\footnotesize 0.87$\times$$^{*}$}\\{{\scriptsize [0.85, 0.90]}}} & \shortstack{{\footnotesize 1.14$\times$$^{*}$}\\{{\scriptsize [1.10, 1.18]}}} & \shortstack{{\footnotesize 0.96$\times$}\\{{\scriptsize [0.87, 1.05]}}} & \shortstack{{\footnotesize 1.74$\times$$^{*}$}\\{{\scriptsize [1.55, 1.96]}}} \\
\addlinespace[2pt]
\shortstack[l]{PDF document\\{\scriptsize\vphantom{[0]}}} & \shortstack{{\footnotesize 0.87$\times$$^{*}$}\\{{\scriptsize [0.82, 0.93]}}} & \shortstack{{\footnotesize 1.17$\times$$^{*}$}\\{{\scriptsize [1.10, 1.25]}}} & \shortstack{{\footnotesize 1.01$\times$}\\{{\scriptsize [0.77, 1.32]}}} & \shortstack{{\footnotesize 1.24$\times$}\\{{\scriptsize [0.79, 1.95]}}} \\
\addlinespace[2pt]
\shortstack[l]{Link card\\{\scriptsize\vphantom{[0]}}} & \shortstack{{\footnotesize 0.96$\times$$^{*}$}\\{{\scriptsize [0.93, 0.98]}}} & \shortstack{{\footnotesize 1.59$\times$$^{*}$}\\{{\scriptsize [1.54, 1.64]}}} & \shortstack{{\footnotesize 0.77$\times$$^{*}$}\\{{\scriptsize [0.69, 0.86]}}} & \shortstack{{\footnotesize 1.70$\times$$^{*}$}\\{{\scriptsize [1.52, 1.91]}}} \\
\midrule
\shortstack[l]{Personal story\\{\scriptsize\vphantom{[0]}}} & \shortstack{{\footnotesize 0.91$\times$$^{*}$}\\{{\scriptsize [0.89, 0.93]}}} & \shortstack{{\footnotesize 0.48$\times$$^{*}$}\\{{\scriptsize [0.46, 0.49]}}} & \shortstack{{\footnotesize 0.88$\times$}\\{{\scriptsize [0.79, 0.99]}}} & \shortstack{{\footnotesize 0.38$\times$$^{*}$}\\{{\scriptsize [0.30, 0.48]}}} \\
\addlinespace[2pt]
\shortstack[l]{Celebratory\\{\scriptsize\vphantom{[0]}}} & \shortstack{{\footnotesize 0.82$\times$$^{*}$}\\{{\scriptsize [0.80, 0.85]}}} & \shortstack{{\footnotesize 0.72$\times$$^{*}$}\\{{\scriptsize [0.69, 0.74]}}} & \shortstack{{\footnotesize 1.03$\times$}\\{{\scriptsize [0.92, 1.16]}}} & \shortstack{{\footnotesize 1.08$\times$}\\{{\scriptsize [0.97, 1.20]}}} \\
\addlinespace[2pt]
\shortstack[l]{Hiring\\{\scriptsize\vphantom{[0]}}} & \shortstack{{\footnotesize 0.76$\times$$^{*}$}\\{{\scriptsize [0.74, 0.79]}}} & \shortstack{{\footnotesize 0.95$\times$}\\{{\scriptsize [0.90, 0.99]}}} & \shortstack{{\footnotesize 1.00$\times$}\\{{\scriptsize [0.86, 1.17]}}} & \shortstack{{\footnotesize 1.28$\times$$^{*}$}\\{{\scriptsize [1.14, 1.43]}}} \\
\addlinespace[2pt]
\shortstack[l]{Event\\{\scriptsize\vphantom{[0]}}} & \shortstack{{\footnotesize 0.75$\times$$^{*}$}\\{{\scriptsize [0.73, 0.77]}}} & \shortstack{{\footnotesize 0.89$\times$$^{*}$}\\{{\scriptsize [0.86, 0.91]}}} & \shortstack{{\footnotesize 0.73$\times$$^{*}$}\\{{\scriptsize [0.65, 0.81]}}} & \shortstack{{\footnotesize 0.90$\times$}\\{{\scriptsize [0.83, 0.98]}}} \\
\addlinespace[2pt]
\shortstack[l]{Company update\\{\scriptsize\vphantom{[0]}}} & \shortstack{{\footnotesize 0.75$\times$$^{*}$}\\{{\scriptsize [0.72, 0.77]}}} & \shortstack{{\footnotesize 0.67$\times$$^{*}$}\\{{\scriptsize [0.64, 0.69]}}} & \shortstack{{\footnotesize 0.74$\times$$^{*}$}\\{{\scriptsize [0.66, 0.83]}}} & \shortstack{{\footnotesize 0.72$\times$$^{*}$}\\{{\scriptsize [0.61, 0.84]}}} \\
\addlinespace[2pt]
\shortstack[l]{Product update\\{\scriptsize\vphantom{[0]}}} & \shortstack{{\footnotesize 0.87$\times$$^{*}$}\\{{\scriptsize [0.85, 0.89]}}} & \shortstack{{\footnotesize 1.04$\times$}\\{{\scriptsize [1.01, 1.06]}}} & \shortstack{{\footnotesize 0.95$\times$}\\{{\scriptsize [0.85, 1.07]}}} & \shortstack{{\footnotesize 1.27$\times$$^{*}$}\\{{\scriptsize [1.18, 1.38]}}} \\
\bottomrule
\end{tabular*}
\end{table}

\begin{table}[H]
\centering
\caption{Comment and repost multipliers divided by the reaction multiplier (2 of 2). Brackets and stars as in Table~\ref{rq4:paired-1}.}\label{rq4:paired-2}
\setlength{\tabcolsep}{1.2pt}\scriptsize
\begin{tabular*}{\linewidth}{@{\extracolsep{\fill}}lcccc@{}}
\toprule
\shortstack[l]{Trait\\{\scriptsize\vphantom{[0]}}} & \shortstack{Log model\\{comments}} & \shortstack{Log model\\{reposts}} & \shortstack{Poisson\\{comments}} & \shortstack{Poisson\\{reposts}} \\
\midrule
\shortstack[l]{Customer highlight\\{\scriptsize\vphantom{[0]}}} & \shortstack{{\footnotesize 0.80$\times$$^{*}$}\\{{\scriptsize [0.78, 0.83]}}} & \shortstack{{\footnotesize 1.02$\times$}\\{{\scriptsize [0.99, 1.06]}}} & \shortstack{{\footnotesize 0.64$\times$$^{*}$}\\{{\scriptsize [0.57, 0.73]}}} & \shortstack{{\footnotesize 1.05$\times$}\\{{\scriptsize [0.95, 1.17]}}} \\
\addlinespace[2pt]
\shortstack[l]{Meme\\{\scriptsize\vphantom{[0]}}} & \shortstack{{\footnotesize 1.00$\times$}\\{{\scriptsize [0.96, 1.04]}}} & \shortstack{{\footnotesize 0.73$\times$$^{*}$}\\{{\scriptsize [0.69, 0.78]}}} & \shortstack{{\footnotesize 0.77$\times$$^{*}$}\\{{\scriptsize [0.68, 0.86]}}} & \shortstack{{\footnotesize 0.64$\times$$^{*}$}\\{{\scriptsize [0.53, 0.78]}}} \\
\midrule
\shortstack[l]{300--799 chars.\\{\scriptsize\vphantom{[0]}}} & \shortstack{{\footnotesize 1.00$\times$}\\{{\scriptsize [0.98, 1.02]}}} & \shortstack{{\footnotesize 0.95$\times$$^{*}$}\\{{\scriptsize [0.93, 0.98]}}} & \shortstack{{\footnotesize 1.07$\times$}\\{{\scriptsize [1.01, 1.13]}}} & \shortstack{{\footnotesize 1.20$\times$$^{*}$}\\{{\scriptsize [1.09, 1.31]}}} \\
\addlinespace[2pt]
\shortstack[l]{800--1,499 chars.\\{\scriptsize\vphantom{[0]}}} & \shortstack{{\footnotesize 1.04$\times$$^{*}$}\\{{\scriptsize [1.02, 1.07]}}} & \shortstack{{\footnotesize 0.95$\times$$^{*}$}\\{{\scriptsize [0.93, 0.98]}}} & \shortstack{{\footnotesize 1.17$\times$$^{*}$}\\{{\scriptsize [1.08, 1.27]}}} & \shortstack{{\footnotesize 1.35$\times$$^{*}$}\\{{\scriptsize [1.21, 1.51]}}} \\
\addlinespace[2pt]
\shortstack[l]{1,500+ chars.\\{\scriptsize\vphantom{[0]}}} & \shortstack{{\footnotesize 1.09$\times$$^{*}$}\\{{\scriptsize [1.06, 1.12]}}} & \shortstack{{\footnotesize 1.00$\times$}\\{{\scriptsize [0.97, 1.03]}}} & \shortstack{{\footnotesize 1.16$\times$}\\{{\scriptsize [1.05, 1.29]}}} & \shortstack{{\footnotesize 1.61$\times$$^{*}$}\\{{\scriptsize [1.43, 1.80]}}} \\
\midrule
\shortstack[l]{Ends with ?\\{\scriptsize\vphantom{[0]}}} & \shortstack{{\footnotesize 1.20$\times$$^{*}$}\\{{\scriptsize [1.16, 1.24]}}} & \shortstack{{\footnotesize 1.10$\times$$^{*}$}\\{{\scriptsize [1.06, 1.14]}}} & \shortstack{{\footnotesize 1.17$\times$$^{*}$}\\{{\scriptsize [1.07, 1.29]}}} & \shortstack{{\footnotesize 1.03$\times$}\\{{\scriptsize [0.90, 1.17]}}} \\
\addlinespace[2pt]
\shortstack[l]{Hashtag\\{\scriptsize\vphantom{[0]}}} & \shortstack{{\footnotesize 0.96$\times$$^{*}$}\\{{\scriptsize [0.94, 0.98]}}} & \shortstack{{\footnotesize 1.03$\times$}\\{{\scriptsize [1.00, 1.05]}}} & \shortstack{{\footnotesize 0.84$\times$$^{*}$}\\{{\scriptsize [0.79, 0.90]}}} & \shortstack{{\footnotesize 1.01$\times$}\\{{\scriptsize [0.91, 1.11]}}} \\
\addlinespace[2pt]
\shortstack[l]{Link in text\\{\scriptsize\vphantom{[0]}}} & \shortstack{{\footnotesize 0.96$\times$$^{*}$}\\{{\scriptsize [0.94, 0.99]}}} & \shortstack{{\footnotesize 1.35$\times$$^{*}$}\\{{\scriptsize [1.32, 1.39]}}} & \shortstack{{\footnotesize 0.97$\times$}\\{{\scriptsize [0.88, 1.06]}}} & \shortstack{{\footnotesize 1.24$\times$$^{*}$}\\{{\scriptsize [1.09, 1.41]}}} \\
\addlinespace[2pt]
\shortstack[l]{Tags a person\\{\scriptsize\vphantom{[0]}}} & \shortstack{{\footnotesize 1.01$\times$}\\{{\scriptsize [0.99, 1.03]}}} & \shortstack{{\footnotesize 0.91$\times$$^{*}$}\\{{\scriptsize [0.90, 0.93]}}} & \shortstack{{\footnotesize 1.06$\times$}\\{{\scriptsize [0.99, 1.14]}}} & \shortstack{{\footnotesize 0.86$\times$$^{*}$}\\{{\scriptsize [0.80, 0.93]}}} \\
\addlinespace[2pt]
\shortstack[l]{Tags a company\\{\scriptsize\vphantom{[0]}}} & \shortstack{{\footnotesize 0.92$\times$$^{*}$}\\{{\scriptsize [0.91, 0.94]}}} & \shortstack{{\footnotesize 0.88$\times$$^{*}$}\\{{\scriptsize [0.87, 0.90]}}} & \shortstack{{\footnotesize 1.04$\times$}\\{{\scriptsize [0.99, 1.10]}}} & \shortstack{{\footnotesize 0.95$\times$}\\{{\scriptsize [0.87, 1.03]}}} \\
\bottomrule
\end{tabular*}
\end{table}

\subsection*{Zeros and raw counts}

I fit a Poisson model for the conditional mean of each raw count, using the same traits and months. I remove the person intercept by matching each person's fitted total to their observed total. Within a person, fitted counts are proportional to the exponential of the model score. I use a sandwich variance based on person-level scores, allowing the variance to differ from the mean. I keep zeros, including posts with no reposts, but a person whose total is zero for an outcome supplies no information for that slope. All nine fits converged (samples in Table~\ref{rq4:coverage}). I adjust over 189 Poisson coefficients, including the terms outside the ten displayed rows.

\begin{table}[H]
\centering
\caption{Samples for each raw count model.}\label{rq4:coverage}
\setlength{\tabcolsep}{1.2pt}\scriptsize
\begin{tabular*}{\linewidth}{@{\extracolsep{\fill}}lcccc@{}}
\toprule
Response & Zero posts & People with zero total & Posts retained & People retained \\
\midrule
Reactions & 3,321 & 5 & 90,882 & 2,298 \\
\addlinespace[2pt]
Comments & 27,519 & 42 & 89,894 & 2,261 \\
\addlinespace[2pt]
Reposts & 49,762 & 111 & 87,962 & 2,192 \\
\midrule
Like & 335 & 0 & 87,611 & 2,298 \\
\addlinespace[2pt]
Celebrate & 33,842 & 91 & 85,949 & 2,207 \\
\addlinespace[2pt]
Love & 32,378 & 89 & 86,022 & 2,209 \\
\addlinespace[2pt]
Support & 59,970 & 206 & 83,674 & 2,092 \\
\addlinespace[2pt]
Insightful & 56,780 & 240 & 82,342 & 2,058 \\
\addlinespace[2pt]
Funny & 78,779 & 935 & 63,018 & 1,363 \\
\bottomrule
\end{tabular*}
\par\smallskip\raggedright\footnotesize The first numeric column counts posts with zero responses of the indicated kind before excluding people with zero totals. Type models start with posts that have a breakdown. A single observation within a person carries no within-person information.
\end{table}

In Tables~\ref{rq4:poisson-counts} and~\ref{rq4:poisson-types}, a dagger marks every reversal in the direction of the point estimate compared with the log model. There are 5 in 90 comparisons. For question endings they concern comments and funny reactions; for three or more images, support and funny reactions; for one or two images, insightful reactions. No reversal passes the coefficient correction in both specifications. For example, the question-ending comment estimate changes from 1.04$\times$ [1.01, 1.08] to 0.95$\times$ [0.87, 1.05]. Neither passes the respective 189-test correction. The relative comment comparison with reactions passes in both models.

\begin{table}[H]
\centering
\caption{Poisson multipliers for response totals. Brackets give 95\% intervals. A star marks a test that passes Holm's correction at 5\%. A dagger marks an estimate whose direction is reversed from the log model.}\label{rq4:poisson-counts}
\setlength{\tabcolsep}{1.2pt}\scriptsize
\begin{tabular*}{\linewidth}{@{\extracolsep{\fill}}lccc@{}}
\toprule
Trait & Reactions & Comments & Reposts \\
\midrule
\shortstack[l]{Personal story\\{\scriptsize\vphantom{[0]}}} & \shortstack{{\footnotesize 1.89$\times$$^{*}$}\\{{\scriptsize [1.74, 2.04]}}} & \shortstack{{\footnotesize 1.66$\times$$^{*}$}\\{{\scriptsize [1.45, 1.91]}}} & \shortstack{{\footnotesize 0.72$\times$}\\{{\scriptsize [0.58, 0.90]}}} \\
\addlinespace[2pt]
\shortstack[l]{Celebratory\\{\scriptsize\vphantom{[0]}}} & \shortstack{{\footnotesize 2.32$\times$$^{*}$}\\{{\scriptsize [2.11, 2.55]}}} & \shortstack{{\footnotesize 2.40$\times$$^{*}$}\\{{\scriptsize [2.07, 2.78]}}} & \shortstack{{\footnotesize 2.51$\times$$^{*}$}\\{{\scriptsize [2.18, 2.89]}}} \\
\addlinespace[2pt]
\shortstack[l]{Hiring\\{\scriptsize\vphantom{[0]}}} & \shortstack{{\footnotesize 1.48$\times$$^{*}$}\\{{\scriptsize [1.36, 1.61]}}} & \shortstack{{\footnotesize 1.49$\times$$^{*}$}\\{{\scriptsize [1.25, 1.77]}}} & \shortstack{{\footnotesize 1.90$\times$$^{*}$}\\{{\scriptsize [1.64, 2.20]}}} \\
\midrule
\shortstack[l]{1,500+ chars.\\{\scriptsize\vphantom{[0]}}} & \shortstack{{\footnotesize 1.56$\times$$^{*}$}\\{{\scriptsize [1.43, 1.69]}}} & \shortstack{{\footnotesize 1.81$\times$$^{*}$}\\{{\scriptsize [1.60, 2.04]}}} & \shortstack{{\footnotesize 2.50$\times$$^{*}$}\\{{\scriptsize [2.15, 2.92]}}} \\
\addlinespace[2pt]
\shortstack[l]{Ends with ?\\{\scriptsize\vphantom{[0]}}} & \shortstack{{\footnotesize 0.81$\times$$^{*}$}\\{{\scriptsize [0.75, 0.89]}}} & \shortstack{{\footnotesize 0.95$\times$$^{\dagger}$}\\{{\scriptsize [0.87, 1.05]}}} & \shortstack{{\footnotesize 0.84$\times$}\\{{\scriptsize [0.70, 1.00]}}} \\
\addlinespace[2pt]
\shortstack[l]{Link in text\\{\scriptsize\vphantom{[0]}}} & \shortstack{{\footnotesize 0.82$\times$$^{*}$}\\{{\scriptsize [0.77, 0.87]}}} & \shortstack{{\footnotesize 0.79$\times$$^{*}$}\\{{\scriptsize [0.74, 0.85]}}} & \shortstack{{\footnotesize 1.01$\times$}\\{{\scriptsize [0.85, 1.21]}}} \\
\midrule
\shortstack[l]{Link card\\{\scriptsize\vphantom{[0]}}} & \shortstack{{\footnotesize 0.62$\times$$^{*}$}\\{{\scriptsize [0.59, 0.66]}}} & \shortstack{{\footnotesize 0.48$\times$$^{*}$}\\{{\scriptsize [0.42, 0.54]}}} & \shortstack{{\footnotesize 1.06$\times$}\\{{\scriptsize [0.93, 1.21]}}} \\
\addlinespace[2pt]
\shortstack[l]{3+ images\\{\scriptsize\vphantom{[0]}}} & \shortstack{{\footnotesize 1.42$\times$$^{*}$}\\{{\scriptsize [1.32, 1.52]}}} & \shortstack{{\footnotesize 1.01$\times$}\\{{\scriptsize [0.92, 1.12]}}} & \shortstack{{\footnotesize 1.20$\times$}\\{{\scriptsize [0.98, 1.46]}}} \\
\addlinespace[2pt]
\shortstack[l]{1--2 images\\{\scriptsize\vphantom{[0]}}} & \shortstack{{\footnotesize 1.14$\times$$^{*}$}\\{{\scriptsize [1.08, 1.20]}}} & \shortstack{{\footnotesize 0.90$\times$}\\{{\scriptsize [0.84, 0.98]}}} & \shortstack{{\footnotesize 1.26$\times$}\\{{\scriptsize [1.10, 1.44]}}} \\
\addlinespace[2pt]
\shortstack[l]{Video\\{\scriptsize\vphantom{[0]}}} & \shortstack{{\footnotesize 1.14$\times$}\\{{\scriptsize [1.05, 1.24]}}} & \shortstack{{\footnotesize 1.09$\times$}\\{{\scriptsize [0.98, 1.22]}}} & \shortstack{{\footnotesize 1.99$\times$$^{*}$}\\{{\scriptsize [1.72, 2.30]}}} \\
\bottomrule
\end{tabular*}
\end{table}

\begin{table}[H]
\centering
\caption{Poisson multipliers for reaction types. Brackets, stars and daggers as in Table~\ref{rq4:poisson-counts}.}\label{rq4:poisson-types}
\setlength{\tabcolsep}{1.2pt}\scriptsize
\begin{tabular*}{\linewidth}{@{\extracolsep{\fill}}lcccccc@{}}
\toprule
Trait & Like & Celebrate & Love & Support & Insightful & Funny \\
\midrule
\shortstack[l]{Personal story\\{\scriptsize\vphantom{[0]}}} & \shortstack{{\footnotesize 1.72$\times$$^{*}$}\\{{\scriptsize [1.59, 1.85]}}} & \shortstack{{\footnotesize 4.83$\times$$^{*}$}\\{{\scriptsize [4.38, 5.34]}}} & \shortstack{{\footnotesize 3.35$\times$$^{*}$}\\{{\scriptsize [3.04, 3.70]}}} & \shortstack{{\footnotesize 3.29$\times$$^{*}$}\\{{\scriptsize [2.72, 3.99]}}} & \shortstack{{\footnotesize 0.59$\times$$^{*}$}\\{{\scriptsize [0.50, 0.69]}}} & \shortstack{{\footnotesize 1.34$\times$}\\{{\scriptsize [0.70, 2.59]}}} \\
\addlinespace[2pt]
\shortstack[l]{Celebratory\\{\scriptsize\vphantom{[0]}}} & \shortstack{{\footnotesize 2.14$\times$$^{*}$}\\{{\scriptsize [1.96, 2.34]}}} & \shortstack{{\footnotesize 7.33$\times$$^{*}$}\\{{\scriptsize [6.47, 8.31]}}} & \shortstack{{\footnotesize 3.10$\times$$^{*}$}\\{{\scriptsize [2.79, 3.45]}}} & \shortstack{{\footnotesize 1.88$\times$$^{*}$}\\{{\scriptsize [1.59, 2.22]}}} & \shortstack{{\footnotesize 0.33$\times$$^{*}$}\\{{\scriptsize [0.28, 0.39]}}} & \shortstack{{\footnotesize 0.36$\times$}\\{{\scriptsize [0.17, 0.80]}}} \\
\addlinespace[2pt]
\shortstack[l]{Hiring\\{\scriptsize\vphantom{[0]}}} & \shortstack{{\footnotesize 1.47$\times$$^{*}$}\\{{\scriptsize [1.36, 1.58]}}} & \shortstack{{\footnotesize 2.82$\times$$^{*}$}\\{{\scriptsize [2.52, 3.15]}}} & \shortstack{{\footnotesize 2.00$\times$$^{*}$}\\{{\scriptsize [1.83, 2.18]}}} & \shortstack{{\footnotesize 2.40$\times$$^{*}$}\\{{\scriptsize [2.03, 2.84]}}} & \shortstack{{\footnotesize 0.29$\times$$^{*}$}\\{{\scriptsize [0.24, 0.34]}}} & \shortstack{{\footnotesize 0.53$\times$}\\{{\scriptsize [0.27, 1.05]}}} \\
\midrule
\shortstack[l]{1,500+ chars.\\{\scriptsize\vphantom{[0]}}} & \shortstack{{\footnotesize 1.53$\times$$^{*}$}\\{{\scriptsize [1.41, 1.65]}}} & \shortstack{{\footnotesize 1.60$\times$$^{*}$}\\{{\scriptsize [1.44, 1.79]}}} & \shortstack{{\footnotesize 1.57$\times$$^{*}$}\\{{\scriptsize [1.42, 1.73]}}} & \shortstack{{\footnotesize 2.00$\times$$^{*}$}\\{{\scriptsize [1.69, 2.37]}}} & \shortstack{{\footnotesize 3.22$\times$$^{*}$}\\{{\scriptsize [2.84, 3.65]}}} & \shortstack{{\footnotesize 0.76$\times$}\\{{\scriptsize [0.47, 1.21]}}} \\
\addlinespace[2pt]
\shortstack[l]{Ends with ?\\{\scriptsize\vphantom{[0]}}} & \shortstack{{\footnotesize 0.83$\times$$^{*}$}\\{{\scriptsize [0.77, 0.91]}}} & \shortstack{{\footnotesize 0.62$\times$$^{*}$}\\{{\scriptsize [0.55, 0.70]}}} & \shortstack{{\footnotesize 0.72$\times$$^{*}$}\\{{\scriptsize [0.65, 0.79]}}} & \shortstack{{\footnotesize 0.77$\times$}\\{{\scriptsize [0.65, 0.92]}}} & \shortstack{{\footnotesize 1.10$\times$}\\{{\scriptsize [0.95, 1.28]}}} & \shortstack{{\footnotesize 0.76$\times$$^{\dagger}$}\\{{\scriptsize [0.51, 1.13]}}} \\
\addlinespace[2pt]
\shortstack[l]{Link in text\\{\scriptsize\vphantom{[0]}}} & \shortstack{{\footnotesize 0.83$\times$$^{*}$}\\{{\scriptsize [0.78, 0.88]}}} & \shortstack{{\footnotesize 0.85$\times$$^{*}$}\\{{\scriptsize [0.79, 0.92]}}} & \shortstack{{\footnotesize 0.77$\times$$^{*}$}\\{{\scriptsize [0.73, 0.81]}}} & \shortstack{{\footnotesize 0.83$\times$}\\{{\scriptsize [0.72, 0.96]}}} & \shortstack{{\footnotesize 0.94$\times$}\\{{\scriptsize [0.85, 1.03]}}} & \shortstack{{\footnotesize 0.39$\times$}\\{{\scriptsize [0.21, 0.70]}}} \\
\midrule
\shortstack[l]{Link card\\{\scriptsize\vphantom{[0]}}} & \shortstack{{\footnotesize 0.64$\times$$^{*}$}\\{{\scriptsize [0.60, 0.69]}}} & \shortstack{{\footnotesize 0.53$\times$$^{*}$}\\{{\scriptsize [0.48, 0.58]}}} & \shortstack{{\footnotesize 0.61$\times$$^{*}$}\\{{\scriptsize [0.57, 0.66]}}} & \shortstack{{\footnotesize 0.62$\times$$^{*}$}\\{{\scriptsize [0.51, 0.76]}}} & \shortstack{{\footnotesize 0.83$\times$}\\{{\scriptsize [0.73, 0.95]}}} & \shortstack{{\footnotesize 0.14$\times$$^{*}$}\\{{\scriptsize [0.06, 0.31]}}} \\
\addlinespace[2pt]
\shortstack[l]{3+ images\\{\scriptsize\vphantom{[0]}}} & \shortstack{{\footnotesize 1.43$\times$$^{*}$}\\{{\scriptsize [1.33, 1.54]}}} & \shortstack{{\footnotesize 1.22$\times$$^{*}$}\\{{\scriptsize [1.11, 1.34]}}} & \shortstack{{\footnotesize 1.82$\times$$^{*}$}\\{{\scriptsize [1.68, 1.96]}}} & \shortstack{{\footnotesize 0.87$\times$$^{\dagger}$}\\{{\scriptsize [0.74, 1.03]}}} & \shortstack{{\footnotesize 0.68$\times$$^{*}$}\\{{\scriptsize [0.56, 0.83]}}} & \shortstack{{\footnotesize 0.71$\times$$^{\dagger}$}\\{{\scriptsize [0.36, 1.39]}}} \\
\addlinespace[2pt]
\shortstack[l]{1--2 images\\{\scriptsize\vphantom{[0]}}} & \shortstack{{\footnotesize 1.14$\times$$^{*}$}\\{{\scriptsize [1.08, 1.20]}}} & \shortstack{{\footnotesize 1.03$\times$}\\{{\scriptsize [0.95, 1.11]}}} & \shortstack{{\footnotesize 1.34$\times$$^{*}$}\\{{\scriptsize [1.26, 1.41]}}} & \shortstack{{\footnotesize 0.88$\times$}\\{{\scriptsize [0.77, 1.01]}}} & \shortstack{{\footnotesize 1.04$\times$$^{\dagger}$}\\{{\scriptsize [0.93, 1.16]}}} & \shortstack{{\footnotesize 1.01$\times$}\\{{\scriptsize [0.73, 1.40]}}} \\
\addlinespace[2pt]
\shortstack[l]{Video\\{\scriptsize\vphantom{[0]}}} & \shortstack{{\footnotesize 1.14$\times$}\\{{\scriptsize [1.05, 1.23]}}} & \shortstack{{\footnotesize 1.10$\times$}\\{{\scriptsize [0.99, 1.22]}}} & \shortstack{{\footnotesize 1.49$\times$$^{*}$}\\{{\scriptsize [1.37, 1.61]}}} & \shortstack{{\footnotesize 0.88$\times$}\\{{\scriptsize [0.77, 1.01]}}} & \shortstack{{\footnotesize 0.96$\times$}\\{{\scriptsize [0.84, 1.08]}}} & \shortstack{{\footnotesize 1.14$\times$}\\{{\scriptsize [0.73, 1.79]}}} \\
\bottomrule
\end{tabular*}
\end{table}

\subsection*{Company, year and observation age}

I repeat the log, rate and paired log comparisons separately in each company half, in each year, and for counts read at least 30 days after posting. I restrict the locked data without imposing the ten-post rule again. The company split uses the parity of the first eight hexadecimal digits of the company ID. 4 people appear in both halves. I treat these as sensitivity checks, not independent samples. I apply the original family sizes separately within each restriction. I do not test differences between restrictions. Table~\ref{rq4:split-n} gives the samples. Tables~\ref{rq4:split-mix}, \ref{rq4:split-levels} and~\ref{rq4:split-other} give the four examples.

\begin{table}[H]
\centering
\caption{Posts / people in each check and traits with a difference.}\label{rq4:split-n}
\setlength{\tabcolsep}{1.2pt}\scriptsize
\begin{tabular*}{\linewidth}{@{\extracolsep{\fill}}lccccc@{}}
\toprule
Restriction & All posts & Breakdown & Rates & Type shares & \shortstack{Traits passing\\{either test}} \\
\midrule
Company half A & 44,055 / 1,083 & 42,865 / 1,082 & 34,317 / 1,050 & 34,307 / 1,050 & 20/21 \\
\addlinespace[2pt]
Company half B & 46,889 / 1,224 & 44,746 / 1,220 & 35,741 / 1,166 & 35,740 / 1,166 & 20/21 \\
\addlinespace[2pt]
2025 & 27,488 / 1,566 & 27,073 / 1,566 & 23,000 / 1,527 & 22,992 / 1,527 & 19/21 \\
\addlinespace[2pt]
2026 & 63,456 / 2,290 & 60,538 / 2,285 & 47,058 / 2,183 & 47,055 / 2,183 & 21/21 \\
\addlinespace[2pt]
Read at 30+ days & 81,448 / 2,224 & 79,158 / 2,220 & 64,131 / 2,144 & 64,121 / 2,144 & 21/21 \\
\bottomrule
\end{tabular*}
\par\smallskip\raggedright\footnotesize The last column counts traits with a difference between log multipliers after Holm across 42 tests. The rate and type-share columns require at least ten reactions.
\end{table}

\begin{table}[H]
\centering
\caption{Mix contrasts in the four examples.}\label{rq4:split-mix}
\setlength{\tabcolsep}{1.2pt}\scriptsize
\begin{tabular*}{\linewidth}{@{\extracolsep{\fill}}lcccc@{}}
\toprule
\shortstack[l]{Restriction\\{\scriptsize\vphantom{[0]}}} & \shortstack{Personal story\\{Reposts per 100}} & \shortstack{Question\\{Comments per 100}} & \shortstack{1,500+ chars.\\{Insightful share}} & \shortstack{Celebratory\\{Celebrate share}} \\
\midrule
\shortstack[l]{Company half A\\{\scriptsize\vphantom{[0]}}} & \shortstack{{\footnotesize $-$1.52$^{*}$}\\{{\scriptsize [$-$1.71, $-$1.33]}}} & \shortstack{{\footnotesize 3.59$^{*}$}\\{{\scriptsize [2.24, 4.94]}}} & \shortstack{{\footnotesize 1.64$^{*}$}\\{{\scriptsize [1.40, 1.88]}}} & \shortstack{{\footnotesize 9.28$^{*}$}\\{{\scriptsize [8.77, 9.79]}}} \\
\addlinespace[2pt]
\shortstack[l]{Company half B\\{\scriptsize\vphantom{[0]}}} & \shortstack{{\footnotesize $-$1.24$^{*}$}\\{{\scriptsize [$-$1.39, $-$1.08]}}} & \shortstack{{\footnotesize 3.42$^{*}$}\\{{\scriptsize [1.92, 4.92]}}} & \shortstack{{\footnotesize 1.74$^{*}$}\\{{\scriptsize [1.51, 1.97]}}} & \shortstack{{\footnotesize 8.70$^{*}$}\\{{\scriptsize [8.17, 9.22]}}} \\
\addlinespace[2pt]
\shortstack[l]{2025\\{\scriptsize\vphantom{[0]}}} & \shortstack{{\footnotesize $-$1.33$^{*}$}\\{{\scriptsize [$-$1.53, $-$1.13]}}} & \shortstack{{\footnotesize 3.80$^{*}$}\\{{\scriptsize [2.08, 5.53]}}} & \shortstack{{\footnotesize 1.67$^{*}$}\\{{\scriptsize [1.37, 1.96]}}} & \shortstack{{\footnotesize 9.24$^{*}$}\\{{\scriptsize [8.71, 9.78]}}} \\
\addlinespace[2pt]
\shortstack[l]{2026\\{\scriptsize\vphantom{[0]}}} & \shortstack{{\footnotesize $-$1.34$^{*}$}\\{{\scriptsize [$-$1.47, $-$1.20]}}} & \shortstack{{\footnotesize 3.21$^{*}$}\\{{\scriptsize [1.95, 4.48]}}} & \shortstack{{\footnotesize 1.72$^{*}$}\\{{\scriptsize [1.52, 1.91]}}} & \shortstack{{\footnotesize 8.83$^{*}$}\\{{\scriptsize [8.41, 9.26]}}} \\
\addlinespace[2pt]
\shortstack[l]{Read at 30+ days\\{\scriptsize\vphantom{[0]}}} & \shortstack{{\footnotesize $-$1.39$^{*}$}\\{{\scriptsize [$-$1.52, $-$1.27]}}} & \shortstack{{\footnotesize 3.48$^{*}$}\\{{\scriptsize [2.38, 4.58]}}} & \shortstack{{\footnotesize 1.71$^{*}$}\\{{\scriptsize [1.53, 1.88]}}} & \shortstack{{\footnotesize 9.02$^{*}$}\\{{\scriptsize [8.64, 9.40]}}} \\
\bottomrule
\end{tabular*}
\par\smallskip\raggedright\footnotesize Rates are changes per 100 reactions. Shares are changes in percentage points.
\end{table}

\begin{table}[H]
\centering
\caption{Count multipliers for two examples.}\label{rq4:split-levels}
\setlength{\tabcolsep}{1.2pt}\scriptsize
\begin{tabular*}{\linewidth}{@{\extracolsep{\fill}}lcccc@{}}
\toprule
\shortstack[l]{Restriction\\{\scriptsize\vphantom{[0]}}} & \shortstack{Personal story\\{Reactions}} & \shortstack{Personal story\\{Reposts}} & \shortstack{Question\\{Reactions}} & \shortstack{Question\\{Comments}} \\
\midrule
\shortstack[l]{Company half A\\{\scriptsize\vphantom{[0]}}} & \shortstack{{\footnotesize 2.00$\times$$^{*}$}\\{{\scriptsize [1.91, 2.10]}}} & \shortstack{{\footnotesize 0.89$\times$$^{*}$}\\{{\scriptsize [0.87, 0.92]}}} & \shortstack{{\footnotesize 0.88$\times$$^{*}$}\\{{\scriptsize [0.82, 0.93]}}} & \shortstack{{\footnotesize 1.03$\times$}\\{{\scriptsize [0.97, 1.09]}}} \\
\addlinespace[2pt]
\shortstack[l]{Company half B\\{\scriptsize\vphantom{[0]}}} & \shortstack{{\footnotesize 1.77$\times$$^{*}$}\\{{\scriptsize [1.69, 1.84]}}} & \shortstack{{\footnotesize 0.90$\times$$^{*}$}\\{{\scriptsize [0.88, 0.92]}}} & \shortstack{{\footnotesize 0.87$\times$$^{*}$}\\{{\scriptsize [0.83, 0.91]}}} & \shortstack{{\footnotesize 1.06$\times$}\\{{\scriptsize [1.01, 1.11]}}} \\
\addlinespace[2pt]
\shortstack[l]{2025\\{\scriptsize\vphantom{[0]}}} & \shortstack{{\footnotesize 1.91$\times$$^{*}$}\\{{\scriptsize [1.82, 2.01]}}} & \shortstack{{\footnotesize 0.89$\times$$^{*}$}\\{{\scriptsize [0.87, 0.92]}}} & \shortstack{{\footnotesize 0.84$\times$$^{*}$}\\{{\scriptsize [0.78, 0.90]}}} & \shortstack{{\footnotesize 1.04$\times$}\\{{\scriptsize [0.97, 1.12]}}} \\
\addlinespace[2pt]
\shortstack[l]{2026\\{\scriptsize\vphantom{[0]}}} & \shortstack{{\footnotesize 1.81$\times$$^{*}$}\\{{\scriptsize [1.74, 1.88]}}} & \shortstack{{\footnotesize 0.90$\times$$^{*}$}\\{{\scriptsize [0.88, 0.92]}}} & \shortstack{{\footnotesize 0.89$\times$$^{*}$}\\{{\scriptsize [0.85, 0.92]}}} & \shortstack{{\footnotesize 1.04$\times$}\\{{\scriptsize [1.00, 1.09]}}} \\
\addlinespace[2pt]
\shortstack[l]{Read at 30+ days\\{\scriptsize\vphantom{[0]}}} & \shortstack{{\footnotesize 1.89$\times$$^{*}$}\\{{\scriptsize [1.83, 1.95]}}} & \shortstack{{\footnotesize 0.89$\times$$^{*}$}\\{{\scriptsize [0.88, 0.91]}}} & \shortstack{{\footnotesize 0.86$\times$$^{*}$}\\{{\scriptsize [0.82, 0.89]}}} & \shortstack{{\footnotesize 1.03$\times$}\\{{\scriptsize [0.99, 1.08]}}} \\
\bottomrule
\end{tabular*}
\par\smallskip\raggedright\footnotesize Multipliers are for counts plus one. Reaction types use posts with a recorded breakdown.
\end{table}

\begin{table}[H]
\centering
\caption{Count multipliers for the other two examples.}\label{rq4:split-other}
\setlength{\tabcolsep}{1.2pt}\scriptsize
\begin{tabular*}{\linewidth}{@{\extracolsep{\fill}}lcccc@{}}
\toprule
\shortstack[l]{Restriction\\{\scriptsize\vphantom{[0]}}} & \shortstack{1,500+ chars.\\{Reactions}} & \shortstack{1,500+ chars.\\{Insightful}} & \shortstack{Celebratory\\{Reactions}} & \shortstack{Celebratory\\{Celebrate}} \\
\midrule
\shortstack[l]{Company half A\\{\scriptsize\vphantom{[0]}}} & \shortstack{{\footnotesize 1.40$\times$$^{*}$}\\{{\scriptsize [1.33, 1.48]}}} & \shortstack{{\footnotesize 1.51$\times$$^{*}$}\\{{\scriptsize [1.46, 1.58]}}} & \shortstack{{\footnotesize 2.13$\times$$^{*}$}\\{{\scriptsize [2.02, 2.26]}}} & \shortstack{{\footnotesize 3.97$\times$$^{*}$}\\{{\scriptsize [3.68, 4.29]}}} \\
\addlinespace[2pt]
\shortstack[l]{Company half B\\{\scriptsize\vphantom{[0]}}} & \shortstack{{\footnotesize 1.31$\times$$^{*}$}\\{{\scriptsize [1.25, 1.37]}}} & \shortstack{{\footnotesize 1.46$\times$$^{*}$}\\{{\scriptsize [1.40, 1.52]}}} & \shortstack{{\footnotesize 2.10$\times$$^{*}$}\\{{\scriptsize [1.97, 2.23]}}} & \shortstack{{\footnotesize 3.91$\times$$^{*}$}\\{{\scriptsize [3.59, 4.25]}}} \\
\addlinespace[2pt]
\shortstack[l]{2025\\{\scriptsize\vphantom{[0]}}} & \shortstack{{\footnotesize 1.43$\times$$^{*}$}\\{{\scriptsize [1.35, 1.51]}}} & \shortstack{{\footnotesize 1.56$\times$$^{*}$}\\{{\scriptsize [1.49, 1.63]}}} & \shortstack{{\footnotesize 2.09$\times$$^{*}$}\\{{\scriptsize [1.97, 2.23]}}} & \shortstack{{\footnotesize 4.15$\times$$^{*}$}\\{{\scriptsize [3.83, 4.50]}}} \\
\addlinespace[2pt]
\shortstack[l]{2026\\{\scriptsize\vphantom{[0]}}} & \shortstack{{\footnotesize 1.33$\times$$^{*}$}\\{{\scriptsize [1.27, 1.38]}}} & \shortstack{{\footnotesize 1.46$\times$$^{*}$}\\{{\scriptsize [1.41, 1.51]}}} & \shortstack{{\footnotesize 2.09$\times$$^{*}$}\\{{\scriptsize [1.99, 2.19]}}} & \shortstack{{\footnotesize 3.81$\times$$^{*}$}\\{{\scriptsize [3.56, 4.07]}}} \\
\addlinespace[2pt]
\shortstack[l]{Read at 30+ days\\{\scriptsize\vphantom{[0]}}} & \shortstack{{\footnotesize 1.36$\times$$^{*}$}\\{{\scriptsize [1.31, 1.41]}}} & \shortstack{{\footnotesize 1.49$\times$$^{*}$}\\{{\scriptsize [1.45, 1.54]}}} & \shortstack{{\footnotesize 2.08$\times$$^{*}$}\\{{\scriptsize [2.00, 2.17]}}} & \shortstack{{\footnotesize 3.91$\times$$^{*}$}\\{{\scriptsize [3.69, 4.14]}}} \\
\bottomrule
\end{tabular*}
\par\smallskip\raggedright\footnotesize Multipliers are for counts plus one. Reaction types use posts with a recorded breakdown.
\end{table}

The four rate and share contrasts retain their direction in every restriction and pass the within-restriction corrections. The question-ending comment count alone fails the log coefficient correction in every restriction. A higher rate of comments per reaction can accompany fewer reactions.

\section{Account size: coverage and comparisons}\label{app:rq5}
\subsection{Who has a follower count}
\begin{table}[H]
\centering
\footnotesize
\setlength{\tabcolsep}{3pt}
\caption{Coverage of current personal follower counts. I give medians across people, except for counts and the leadership share.}\label{rq5:coverage}
\begin{tabular}{lrr}
\toprule
Measure & Count observed & Count missing \\
\midrule
Authors & 637 & 1,666 \\
Posts & 30,244 & 60,700 \\
Posts per author & 34 [31, 39] & 30 [28, 31] \\
Author median reactions & 50.50 [45.50, 55.00] & 25.25 [23.50, 27.00] \\
Leadership (\%) & 46.9 [42.9, 50.7] & 24.5 [22.5, 26.7] \\
Employees & 173 [149, 216] & 625 [596, 683] \\
Company page followers & 27,682 [22,566, 31,812] & 38,305 [33,031, 42,655] \\
\bottomrule
\end{tabular}
\end{table}

Table~\ref{rq5:coverage} compares authors with and without a follower count. I define leadership as chief executive, cofounder, chief technology officer, another C-suite role or a department head. There are 299 such authors with counts and 409 without. I include the 11 authors with no role label in the comparison group. Employee counts cover 579 and 1,521 people in the two columns, respectively. Page followers cover 608 and 1,659. I use each author's latest observed company in these summaries. Four authors have posts linked to more than one company. The post models use the company recorded for each post.

\subsection{Reactions and personal followers}
\begin{table}[H]
\centering
\footnotesize
\setlength{\tabcolsep}{3pt}
\caption{Median of each author's median reactions per 1,000 current followers. I include authors whose median was zero.}\label{rq5:rates}
\begin{tabular}{lrrr}
\toprule
Current followers & People & Posts & Reactions per 1,000 \\
\midrule
$\leq$4,387 & 213 & 6,156 & 11.40 [9.92, 13.05] \\
4,388--11,662 & 212 & 8,274 & 7.39 [6.36, 7.97] \\
$>$11,662 & 212 & 15,814 & 4.42 [3.73, 5.08] \\
\bottomrule
\end{tabular}
\end{table}

Table~\ref{rq5:rates} gives the rates by follower third. For coverage, scaling and rates I resampled people 5,000 times. I report the middle 95\% of estimates, keeping observed groups fixed for group summaries. Every recorded follower count was positive. Six authors (284 posts) had zero median reactions. For the other 29,960 posts by 631 authors, the log slope was 0.569 [0.510, 0.627]. Resampling their 281 companies instead gave 0.569 [0.504, 0.640]. With the natural log of one plus median reactions as the outcome I could include all 30,244 posts by 637 authors. The slope was 0.568 [0.511, 0.629]. A slope of one would mean median reactions rose in proportion to followers across authors.

\subsection{Groups and tests}
\begin{table}[H]
\centering
\scriptsize
\setlength{\tabcolsep}{3pt}
\caption{Model samples. Cells give posts / distinct authors. Cutoffs belong to the lower group. Leadership is the upper group for role.}\label{rq5:ranges}
\begin{tabular}{lllll}
\toprule
Measure & Cutoffs & Lower & Middle & Upper \\
\midrule
Followers & 4,387; 11,662 & 6,156 / 213 & 8,274 / 212 & 15,814 / 212 \\
Earlier reactions & 18; 51 & 15,179 / 785 & 15,339 / 756 & 15,527 / 762 \\
Role & Binary & 56,785 / 1,595 & -- & 34,159 / 708 \\
Employees & 40; 231 & 11,919 / 274 & 23,175 / 576 & 47,554 / 1,251 \\
Page followers & 5,499; 21,655 & 13,735 / 327 & 22,192 / 620 & 52,842 / 1,321 \\
\bottomrule
\end{tabular}
\end{table}

I split authors at the thirds of personal followers or earlier reactions and companies at the thirds of employees or page followers, giving each company equal weight when setting cutoffs (Table~\ref{rq5:ranges}). I sorted each person's posts by time, breaking ties by activity ID. The first half, rounded down, sets that person's earlier median. I fit the earlier-reaction model only on the remaining posts. This prevents the same post from setting its group and contributing its outcome. A first-half median still reflects both the author's choice of posts and chance. Role and company size need not track the author's audience.

I fit one regression per grouping to the natural log of one plus reactions, with person and month fixed effects. I let the 12 listed traits vary together by group, keeping the other format, topic, length and company-tag coefficients common. I include group indicators where a change in company makes them estimable. I compare formats with text only, topic labels with industry insight, and long posts with fewer than 300 characters. Binary traits compare presence with absence. A link in text requires a URL and no link card. I use the model's topic labels as recorded.

Each ratio divides the upper multiplier by the lower one. I use the full coefficient covariance for the upper interval and test the log difference against zero. The 95\% intervals allow for repeated posts by the same author and are pointwise. I adjust the 12 two-sided tests within each model using Holm's method, separately across groupings. I retain the middle third in the fit. I found the same direction across all five models for tagging and hiring only. Both had smaller multipliers in the upper group. Neither passed all five corrected tests. The next five tables give all 12 traits by personal followers (Table~\ref{rq5:allfc}), earlier reactions (Table~\ref{rq5:allprior}), role (Table~\ref{rq5:allrole}), employees (Table~\ref{rq5:allemp}) and company page followers (Table~\ref{rq5:allcfc}).

\begin{table}[H]
\centering
\scriptsize
\setlength{\tabcolsep}{3pt}
\caption{Current personal followers: 30,244 posts by 637 authors. Differences passing Holm: 1 of 12 at 5\%.}\label{rq5:allfc}
\begin{tabular}{lrrrr}
\toprule
Trait & Lower third & Upper third & Upper / lower & Holm $p$ \\
\midrule
3+ images & 1.74$\times$ [1.56, 1.93] & 1.57$\times$ [1.42, 1.73] & 0.90$\times$ [0.78, 1.04] & 0.996 \\
1--2 images & 1.20$\times$ [1.11, 1.30] & 1.18$\times$ [1.11, 1.25] & 0.98$\times$ [0.88, 1.08] & 1.000 \\
Video & 1.16$\times$ [1.03, 1.30] & 1.18$\times$ [1.08, 1.29] & 1.02$\times$ [0.88, 1.18] & 1.000 \\
Link card & 0.69$\times$ [0.63, 0.75] & 0.69$\times$ [0.63, 0.75] & 1.00$\times$ [0.89, 1.14] & 1.000 \\
Personal story & 1.78$\times$ [1.63, 1.94] & 1.62$\times$ [1.50, 1.74] & 0.91$\times$ [0.82, 1.01] & 0.635 \\
Celebratory & 1.83$\times$ [1.58, 2.11] & 2.15$\times$ [1.97, 2.35] & 1.18$\times$ [1.01, 1.38] & 0.375 \\
Hiring & 1.87$\times$ [1.65, 2.11] & 1.81$\times$ [1.63, 2.00] & 0.97$\times$ [0.83, 1.12] & 1.000 \\
1,500+ chars. & 1.32$\times$ [1.21, 1.43] & 1.54$\times$ [1.40, 1.69] & 1.17$\times$ [1.05, 1.30] & 0.055 \\
Ends in ? & 0.79$\times$ [0.70, 0.89] & 0.90$\times$ [0.82, 1.00] & 1.15$\times$ [0.98, 1.33] & 0.635 \\
Link in text & 0.86$\times$ [0.79, 0.94] & 0.85$\times$ [0.79, 0.91] & 0.99$\times$ [0.88, 1.10] & 1.000 \\
Hashtags & 1.05$\times$ [0.97, 1.14] & 0.91$\times$ [0.81, 1.02] & 0.87$\times$ [0.75, 1.00] & 0.435 \\
Tags a person & 1.20$\times$ [1.14, 1.27] & 1.01$\times$ [0.95, 1.08] & 0.84$\times$ [0.77, 0.91] & $<0.001$ \\
\bottomrule
\end{tabular}
\end{table}

\begin{table}[H]
\centering
\scriptsize
\setlength{\tabcolsep}{3pt}
\caption{Earlier median reactions: 46,045 posts by 2,303 authors. Differences passing Holm: 4 of 12 at 5\%.}\label{rq5:allprior}
\begin{tabular}{lrrrr}
\toprule
Trait & Lower third & Upper third & Upper / lower & Holm $p$ \\
\midrule
3+ images & 1.94$\times$ [1.73, 2.17] & 1.50$\times$ [1.41, 1.60] & 0.78$\times$ [0.68, 0.88] & 0.001 \\
1--2 images & 1.22$\times$ [1.15, 1.30] & 1.20$\times$ [1.14, 1.26] & 0.98$\times$ [0.91, 1.06] & 1.000 \\
Video & 1.04$\times$ [0.95, 1.15] & 1.23$\times$ [1.14, 1.32] & 1.18$\times$ [1.04, 1.33] & 0.068 \\
Link card & 0.64$\times$ [0.59, 0.70] & 0.73$\times$ [0.68, 0.78] & 1.13$\times$ [1.02, 1.26] & 0.133 \\
Personal story & 1.77$\times$ [1.65, 1.90] & 1.88$\times$ [1.77, 2.00] & 1.06$\times$ [0.97, 1.16] & 0.941 \\
Celebratory & 1.91$\times$ [1.74, 2.09] & 2.19$\times$ [2.05, 2.35] & 1.15$\times$ [1.03, 1.29] & 0.098 \\
Hiring & 1.88$\times$ [1.69, 2.10] & 1.74$\times$ [1.63, 1.86] & 0.93$\times$ [0.82, 1.05] & 0.941 \\
1,500+ chars. & 1.20$\times$ [1.11, 1.28] & 1.45$\times$ [1.36, 1.55] & 1.21$\times$ [1.11, 1.33] & $<0.001$ \\
Ends in ? & 0.85$\times$ [0.78, 0.93] & 0.87$\times$ [0.80, 0.95] & 1.03$\times$ [0.91, 1.16] & 1.000 \\
Link in text & 0.72$\times$ [0.67, 0.78] & 0.83$\times$ [0.80, 0.87] & 1.16$\times$ [1.06, 1.26] & 0.009 \\
Hashtags & 0.95$\times$ [0.89, 1.00] & 0.95$\times$ [0.90, 1.00] & 1.01$\times$ [0.93, 1.09] & 1.000 \\
Tags a person & 1.40$\times$ [1.31, 1.50] & 1.02$\times$ [0.98, 1.06] & 0.73$\times$ [0.67, 0.79] & $<0.001$ \\
\bottomrule
\end{tabular}
\end{table}

\begin{table}[H]
\centering
\scriptsize
\setlength{\tabcolsep}{3pt}
\caption{Role: 90,944 posts by 2,303 authors. Differences passing Holm: 7 of 12 at 5\%.}\label{rq5:allrole}
\begin{tabular}{lrrrr}
\toprule
Trait & Other & Leadership & Upper / lower & Holm $p$ \\
\midrule
3+ images & 1.76$\times$ [1.68, 1.84] & 1.67$\times$ [1.59, 1.77] & 0.95$\times$ [0.89, 1.02] & 0.330 \\
1--2 images & 1.19$\times$ [1.15, 1.23] & 1.26$\times$ [1.22, 1.31] & 1.06$\times$ [1.01, 1.11] & 0.080 \\
Video & 1.06$\times$ [1.01, 1.12] & 1.29$\times$ [1.21, 1.36] & 1.21$\times$ [1.12, 1.30] & $<0.001$ \\
Link card & 0.63$\times$ [0.60, 0.65] & 0.82$\times$ [0.78, 0.86] & 1.31$\times$ [1.22, 1.39] & $<0.001$ \\
Personal story & 1.94$\times$ [1.87, 2.02] & 1.72$\times$ [1.64, 1.80] & 0.88$\times$ [0.83, 0.93] & $<0.001$ \\
Celebratory & 1.76$\times$ [1.67, 1.85] & 2.48$\times$ [2.35, 2.61] & 1.41$\times$ [1.32, 1.51] & $<0.001$ \\
Hiring & 1.84$\times$ [1.74, 1.95] & 1.83$\times$ [1.72, 1.94] & 0.99$\times$ [0.92, 1.07] & 0.858 \\
1,500+ chars. & 1.28$\times$ [1.23, 1.33] & 1.45$\times$ [1.38, 1.53] & 1.13$\times$ [1.07, 1.20] & $<0.001$ \\
Ends in ? & 0.84$\times$ [0.80, 0.88] & 0.90$\times$ [0.86, 0.96] & 1.07$\times$ [1.00, 1.16] & 0.218 \\
Link in text & 0.75$\times$ [0.73, 0.78] & 0.90$\times$ [0.86, 0.94] & 1.19$\times$ [1.12, 1.26] & $<0.001$ \\
Hashtags & 0.97$\times$ [0.94, 0.99] & 0.92$\times$ [0.89, 0.96] & 0.96$\times$ [0.91, 1.01] & 0.284 \\
Tags a person & 1.19$\times$ [1.16, 1.22] & 1.08$\times$ [1.05, 1.13] & 0.91$\times$ [0.87, 0.95] & $<0.001$ \\
\bottomrule
\end{tabular}
\end{table}

\begin{table}[H]
\centering
\scriptsize
\setlength{\tabcolsep}{3pt}
\caption{Employees: 82,648 posts by 2,100 authors at 481 companies. Differences passing Holm: 5 of 12 at 5\%.}\label{rq5:allemp}
\begin{tabular}{lrrrr}
\toprule
Trait & Lower third & Upper third & Upper / lower & Holm $p$ \\
\midrule
3+ images & 1.75$\times$ [1.59, 1.93] & 1.75$\times$ [1.67, 1.84] & 1.00$\times$ [0.90, 1.11] & 1.000 \\
1--2 images & 1.31$\times$ [1.24, 1.39] & 1.19$\times$ [1.15, 1.23] & 0.91$\times$ [0.85, 0.97] & 0.021 \\
Video & 1.36$\times$ [1.20, 1.55] & 1.08$\times$ [1.02, 1.14] & 0.79$\times$ [0.69, 0.91] & 0.009 \\
Link card & 0.87$\times$ [0.79, 0.95] & 0.62$\times$ [0.60, 0.65] & 0.72$\times$ [0.65, 0.79] & $<0.001$ \\
Personal story & 1.77$\times$ [1.64, 1.91] & 1.96$\times$ [1.88, 2.06] & 1.11$\times$ [1.02, 1.21] & 0.127 \\
Celebratory & 2.74$\times$ [2.49, 3.01] & 1.91$\times$ [1.81, 2.01] & 0.70$\times$ [0.63, 0.77] & $<0.001$ \\
Hiring & 1.83$\times$ [1.63, 2.05] & 1.81$\times$ [1.70, 1.92] & 0.99$\times$ [0.87, 1.12] & 1.000 \\
1,500+ chars. & 1.45$\times$ [1.30, 1.63] & 1.32$\times$ [1.26, 1.37] & 0.90$\times$ [0.80, 1.02] & 0.481 \\
Ends in ? & 0.88$\times$ [0.81, 0.95] & 0.86$\times$ [0.82, 0.91] & 0.98$\times$ [0.89, 1.08] & 1.000 \\
Link in text & 0.95$\times$ [0.88, 1.02] & 0.75$\times$ [0.72, 0.78] & 0.79$\times$ [0.73, 0.86] & $<0.001$ \\
Hashtags & 0.90$\times$ [0.84, 0.96] & 0.98$\times$ [0.95, 1.01] & 1.10$\times$ [1.02, 1.18] & 0.088 \\
Tags a person & 1.20$\times$ [1.10, 1.30] & 1.15$\times$ [1.11, 1.18] & 0.96$\times$ [0.88, 1.05] & 1.000 \\
\bottomrule
\end{tabular}
\end{table}

\begin{table}[H]
\centering
\scriptsize
\setlength{\tabcolsep}{3pt}
\caption{Company page followers: 88,769 posts by 2,267 authors at 568 companies. Differences passing Holm: 5 of 12 at 5\%.}\label{rq5:allcfc}
\begin{tabular}{lrrrr}
\toprule
Trait & Lower third & Upper third & Upper / lower & Holm $p$ \\
\midrule
3+ images & 1.75$\times$ [1.61, 1.91] & 1.71$\times$ [1.63, 1.80] & 0.98$\times$ [0.89, 1.08] & 1.000 \\
1--2 images & 1.29$\times$ [1.22, 1.36] & 1.17$\times$ [1.13, 1.21] & 0.91$\times$ [0.85, 0.97] & 0.035 \\
Video & 1.26$\times$ [1.11, 1.43] & 1.10$\times$ [1.05, 1.15] & 0.87$\times$ [0.76, 0.99] & 0.273 \\
Link card & 0.87$\times$ [0.80, 0.95] & 0.64$\times$ [0.61, 0.67] & 0.73$\times$ [0.67, 0.80] & $<0.001$ \\
Personal story & 1.78$\times$ [1.66, 1.91] & 1.91$\times$ [1.84, 2.00] & 1.08$\times$ [0.99, 1.17] & 0.402 \\
Celebratory & 2.82$\times$ [2.60, 3.04] & 1.93$\times$ [1.83, 2.03] & 0.69$\times$ [0.63, 0.75] & $<0.001$ \\
Hiring & 1.97$\times$ [1.79, 2.17] & 1.87$\times$ [1.77, 1.97] & 0.95$\times$ [0.85, 1.06] & 1.000 \\
1,500+ chars. & 1.36$\times$ [1.27, 1.45] & 1.35$\times$ [1.30, 1.40] & 0.99$\times$ [0.93, 1.06] & 1.000 \\
Ends in ? & 0.88$\times$ [0.82, 0.95] & 0.87$\times$ [0.82, 0.92] & 0.99$\times$ [0.90, 1.08] & 1.000 \\
Link in text & 0.99$\times$ [0.93, 1.07] & 0.77$\times$ [0.75, 0.80] & 0.78$\times$ [0.72, 0.84] & $<0.001$ \\
Hashtags & 0.89$\times$ [0.84, 0.95] & 0.98$\times$ [0.95, 1.01] & 1.10$\times$ [1.03, 1.18] & 0.035 \\
Tags a person & 1.15$\times$ [1.11, 1.21] & 1.13$\times$ [1.10, 1.16] & 0.98$\times$ [0.93, 1.03] & 1.000 \\
\bottomrule
\end{tabular}
\end{table}

\subsection{Attempts to break the differences}
I selected the smallest unadjusted difference-test $p$ among the quantitative measures. It compared posts labeled celebratory with industry insight by company page followers (Table~\ref{rq5:stresspage}). I used the original cutoffs within each company-ID half and year. The continuous model replaces the thirds with all 12 traits interacted with the natural log of size. I give the change in each multiplier for a doubling. Checks use the same 12-test correction per fit. I selected the comparison from the full data, so the splits reuse observations. They are not independent confirmations.

\begin{table}[H]
\centering
\footnotesize
\setlength{\tabcolsep}{3pt}
\caption{Posts labeled celebratory versus industry insight, grouped by company page followers. Last four rows are exploratory.}\label{rq5:stresspage}
\begin{tabular}{lrrr}
\toprule
Comparison & Posts / authors & Ratio & Holm $p$ \\
\midrule
Company half A & 43,650 / 1,073 & 0.677$\times$ [0.602, 0.761] & $<0.001$ \\
Company half B & 45,119 / 1,198 & 0.709$\times$ [0.617, 0.815] & $<0.001$ \\
2025 & 27,166 / 1,549 & 0.730$\times$ [0.638, 0.835] & $<0.001$ \\
2026 & 61,603 / 2,254 & 0.672$\times$ [0.598, 0.756] & $<0.001$ \\
Per doubling & 88,769 / 2,267 & 0.946$\times$ [0.934, 0.958] & $<0.001$ \\
Cluster by company & 88,769 / 2,267 & 0.686$\times$ [0.623, 0.755] & $<0.001$ \\
Half A, single company per author & 43,560 / 1,069 & 0.677$\times$ [0.602, 0.761] & $<0.001$ \\
Half B, single company per author & 45,080 / 1,194 & 0.710$\times$ [0.618, 0.816] & $<0.001$ \\
Page followers, allow for role & 88,769 / 2,267 & 0.765$\times$ [0.697, 0.839] & $<0.001$ \\
Employees, allow for role & 82,648 / 2,100 & 0.806$\times$ [0.723, 0.899] & 0.001 \\
\bottomrule
\end{tabular}
\end{table}

The largest test statistic across all groupings involved the same label and leadership (Table~\ref{rq5:stressrole}). Leadership has no continuous scale. Its direction differs from both company measures. In exploratory joint fits I also let all 12 traits vary by leadership. The page-follower contrast narrowed and still passed the correction. Table~\ref{rq5:same} repeats the checks for the same label by personal followers and by earlier reactions.

\begin{table}[H]
\centering
\footnotesize
\setlength{\tabcolsep}{3pt}
\caption{Exploratory checks on the leadership contrast for posts labeled celebratory. Ratios compare leaders with everyone else.}\label{rq5:stressrole}
\begin{tabular}{lrrr}
\toprule
Comparison & Posts / authors & Ratio & Holm $p$ \\
\midrule
Company half A & 44,055 / 1,083 & 1.394$\times$ [1.276, 1.524] & $<0.001$ \\
Company half B & 46,889 / 1,224 & 1.421$\times$ [1.283, 1.573] & $<0.001$ \\
2025 & 27,488 / 1,566 & 1.393$\times$ [1.264, 1.534] & $<0.001$ \\
2026 & 63,456 / 2,290 & 1.434$\times$ [1.320, 1.559] & $<0.001$ \\
Omit missing role labels & 90,485 / 2,292 & 1.413$\times$ [1.321, 1.512] & $<0.001$ \\
\bottomrule
\end{tabular}
\end{table}

\begin{table}[H]
\centering
\footnotesize
\setlength{\tabcolsep}{3pt}
\caption{Posts labeled celebratory, grouped by personal followers and by earlier reactions. Neither contrast passes the adjusted test in the primary specification. The first six rows use followers and the last six use earlier reactions.}\label{rq5:same}
\begin{tabular}{lrrr}
\toprule
Comparison & Posts / authors & Ratio & Holm $p$ \\
\midrule
Followers: Company half A & 16,232 / 327 & 1.280$\times$ [1.048, 1.562] & 0.170 \\
Followers: Company half B & 14,012 / 313 & 1.091$\times$ [0.863, 1.379] & 1.000 \\
Followers: 2025 & 11,660 / 518 & 1.318$\times$ [1.080, 1.608] & 0.072 \\
Followers: 2026 & 18,584 / 627 & 1.060$\times$ [0.832, 1.352] & 1.000 \\
Followers: Per doubling & 30,244 / 637 & 0.997$\times$ [0.961, 1.034] & 1.000 \\
Followers: Cluster by company & 30,244 / 637 & 1.179$\times$ [1.014, 1.370] & 0.319 \\
Earlier: Company half A & 22,285 / 1,083 & 1.145$\times$ [0.999, 1.312] & 0.313 \\
Earlier: Company half B & 23,760 / 1,224 & 1.176$\times$ [0.973, 1.421] & 0.705 \\
Earlier: 2025 & 4,297 / 631 & 1.446$\times$ [1.024, 2.041] & 0.359 \\
Earlier: 2026 & 41,748 / 2,290 & 1.154$\times$ [1.024, 1.300] & 0.150 \\
Earlier: Per doubling & 44,988 / 2,246 & 1.020$\times$ [0.995, 1.045] & 0.751 \\
Earlier: Cluster by company & 46,045 / 2,303 & 1.151$\times$ [1.009, 1.313] & 0.258 \\
\bottomrule
\end{tabular}
\end{table}

I also checked tagging, the only difference that passed for both person-level thirds (Tables~\ref{rq5:stag} and~\ref{rq5:stagmore}). The continuous earlier-reactions fit drops 57 authors (1,057 later posts) whose earlier median was zero. All other checks retain zero outcomes. For follower thirds, the tag contrast missed the corrected cutoff in company half A and 2025. The earlier-reaction contrast passed in each split, though just 4,297 later posts fell in 2025.

\begin{table}[H]
\centering
\footnotesize
\setlength{\tabcolsep}{3pt}
\caption{Tagging a person. The first six rows group authors by current followers. The last six group them by earlier reactions and use later posts only. These checks are exploratory.}\label{rq5:stag}
\begin{tabular}{lrrr}
\toprule
Comparison & Posts / authors & Ratio & Holm $p$ \\
\midrule
Followers: Company half A & 16,232 / 327 & 0.875$\times$ [0.778, 0.984] & 0.233 \\
Followers: Company half B & 14,012 / 313 & 0.794$\times$ [0.719, 0.877] & $<0.001$ \\
Followers: 2025 & 11,660 / 518 & 0.872$\times$ [0.775, 0.982] & 0.243 \\
Followers: 2026 & 18,584 / 627 & 0.845$\times$ [0.776, 0.921] & 0.001 \\
Followers: Per doubling & 30,244 / 637 & 0.949$\times$ [0.932, 0.967] & $<0.001$ \\
Followers: Cluster by company & 30,244 / 637 & 0.839$\times$ [0.775, 0.910] & $<0.001$ \\
Earlier: Company half A & 22,285 / 1,083 & 0.777$\times$ [0.701, 0.861] & $<0.001$ \\
Earlier: Company half B & 23,760 / 1,224 & 0.675$\times$ [0.599, 0.761] & $<0.001$ \\
Earlier: 2025 & 4,297 / 631 & 0.613$\times$ [0.502, 0.749] & $<0.001$ \\
Earlier: 2026 & 41,748 / 2,290 & 0.754$\times$ [0.698, 0.815] & $<0.001$ \\
Earlier: Per doubling & 44,988 / 2,246 & 0.924$\times$ [0.907, 0.941] & $<0.001$ \\
Earlier: Cluster by company & 46,045 / 2,303 & 0.730$\times$ [0.667, 0.799] & $<0.001$ \\
\bottomrule
\end{tabular}
\end{table}

\begin{table}[H]
\centering
\footnotesize
\setlength{\tabcolsep}{3pt}
\caption{Exploratory checks. I exclude authors with posts at multiple companies in the half samples. In the other rows I allow each trait to vary with leadership as well as the stated measure.}\label{rq5:stagmore}
\begin{tabular}{lrrr}
\toprule
Comparison & Posts / authors & Ratio & Holm $p$ \\
\midrule
Tags, followers: half A & 16,162 / 324 & 0.876$\times$ [0.778, 0.986] & 0.254 \\
Tags, followers: half B & 13,978 / 310 & 0.793$\times$ [0.718, 0.875] & $<0.001$ \\
Tags, earlier: half A & 22,250 / 1,079 & 0.778$\times$ [0.702, 0.862] & $<0.001$ \\
Tags, earlier: half B & 23,729 / 1,220 & 0.674$\times$ [0.598, 0.760] & $<0.001$ \\
Tags: Followers & 30,244 / 637 & 0.842$\times$ [0.775, 0.915] & $<0.001$ \\
Tags: Earlier reactions & 46,045 / 2,303 & 0.737$\times$ [0.682, 0.797] & $<0.001$ \\
Tags: Employees & 82,648 / 2,100 & 0.897$\times$ [0.819, 0.982] & 0.140 \\
Tags: Page followers & 88,769 / 2,267 & 0.929$\times$ [0.878, 0.984] & 0.105 \\
Celebratory: followers & 30,244 / 637 & 1.060$\times$ [0.914, 1.230] & 1.000 \\
Celebratory: earlier & 46,045 / 2,303 & 0.946$\times$ [0.844, 1.059] & 1.000 \\
\bottomrule
\end{tabular}
\end{table}

\subsection{Response mix on posts labeled personal story}
I divided total comments by total reactions. For love plus support I used only posts where the available breakdown summed to the recorded total, treating an absent category as zero. The denominator is all reactions on those posts. I resampled authors independently within each third 5,000 times and formed percentile intervals. I used the bootstrap standard error for two-sided normal tests, adjusting across the four comparisons. None passed at 5\%. These are unadjusted pooled rates. Posts with more reactions carry more weight. Table~\ref{rq5:mix} gives the rates and Table~\ref{rq5:mixn} the posts and authors behind them.

\begin{table}[H]
\centering
\scriptsize
\setlength{\tabcolsep}{3pt}
\caption{Posts labeled personal story. I show pooled rates per 100 reactions and the upper minus lower difference.}\label{rq5:mix}
\begin{tabular}{llrrrr}
\toprule
Grouping & Response & Lower & Upper & Difference & Holm $p$ \\
\midrule
Followers & Comments & 16.4 [15.1, 18.1] & 13.3 [9.1, 19.1] & -3.2 [-7.8, 2.8] & 0.520 \\
Followers & Love + support & 13.4 [11.6, 15.3] & 10.6 [9.2, 12.0] & -2.9 [-5.1, -0.4] & 0.069 \\
Earlier & Comments & 16.7 [15.2, 18.2] & 12.7 [10.2, 16.2] & -3.9 [-6.9, -0.3] & 0.069 \\
Earlier & Love + support & 12.1 [10.0, 15.0] & 11.8 [10.3, 13.4] & -0.3 [-3.6, 2.5] & 0.858 \\
\bottomrule
\end{tabular}
\end{table}

\begin{table}[H]
\centering
\footnotesize
\setlength{\tabcolsep}{3pt}
\caption{Posts / authors contributing to each pooled rate. The final column gives the numbers of posts excluded in the lower and upper thirds for missing or inconsistent reaction types.}\label{rq5:mixn}
\begin{tabular}{llrrr}
\toprule
Grouping & Response & Lower & Upper & Excluded \\
\midrule
Followers & Comments & 1,090 / 180 & 1,916 / 175 & 0 / 0 \\
Followers & Love + support & 1,038 / 175 & 1,885 / 175 & 52 / 31 \\
Earlier & Comments & 2,089 / 460 & 1,919 / 473 & 0 / 0 \\
Earlier & Love + support & 1,929 / 447 & 1,904 / 470 & 160 / 15 \\
\bottomrule
\end{tabular}
\end{table}

\section{Team and cadence: checks}\label{app:rq7}

Only the four flags of the main model were Holm-adjusted as planned. Other intervals in this appendix are pointwise, and I mark the checks I added after seeing results. I had run the 24-hour test once on this sample before I wrote the plan.

Table~\ref{rq7:apptab} reruns the two main flags of Section~\ref{sec:rq7} under other specifications. The same-person estimate runs from 0.86$\times$ to 0.96$\times$, and its interval stays below 1 in every row. The teammate estimate runs from 1.00$\times$ to 1.04$\times$, and its interval excludes 1 only with company-by-week effects. After Holm adjustment across the 12 rows, that row has $p=0.04$, and the same-person estimate in the matched row has $p=0.02$. I added the matched row after an independent review suggested it. With counts read 30 or more days after posting the two estimates are 0.88$\times$ [0.87, 0.89] and 1.01$\times$ [0.99, 1.03] (79{,}678 posts).

\begin{table}[H]
\centering
\small
\setlength{\tabcolsep}{3pt}
\begin{tabular}{@{}p{.36\linewidth}p{.25\linewidth}p{.25\linewidth}p{.09\linewidth}@{}}
\toprule
Specification & Same person within 24h & Teammate within 24h & Posts \\
\midrule
Main model & 0.876 [0.861, 0.890] & 1.013 [0.994, 1.033] & 88{,}868 \\
Intervals clustered by person & 0.876 [0.862, 0.889] & 1.013 [0.997, 1.030] & 88{,}868 \\
No trait controls & 0.855 [0.840, 0.870] & 1.017 [0.996, 1.039] & 88{,}868 \\
Person-by-month effects & 0.934 [0.921, 0.948] & 1.017 [0.999, 1.034] & 88{,}868 \\
Person-by-week effects & 0.958 [0.939, 0.976] & 1.013 [0.988, 1.039] & 88{,}868 \\
Person and company-by-week effects & 0.913 [0.898, 0.928] & 1.035 [1.011, 1.060] & 88{,}868 \\
Company half 0 & 0.878 [0.861, 0.894] & 1.006 [0.981, 1.032] & 43{,}078 \\
Company half 1 & 0.874 [0.852, 0.897] & 1.022 [0.993, 1.052] & 45{,}790 \\
2025 posts & 0.877 [0.852, 0.902] & 1.021 [0.994, 1.048] & 26{,}349 \\
2026 posts & 0.892 [0.877, 0.907] & 1.006 [0.984, 1.028] & 62{,}519 \\
Posts outside the occasion topics & 0.878 [0.862, 0.894] & 1.002 [0.978, 1.025] & 46{,}582 \\
Same person, week, format and topic label & 0.965 [0.936, 0.995] & 1.008 [0.971, 1.048] & 26{,}236 \\
\bottomrule
\end{tabular}
\caption{Multiplier on one plus reactions when another original post lands within 24 hours, with 95\% intervals. Unless a row says otherwise: person and month fixed effects, the standard traits with weekday and hour bands, intervals clustered by company. The last row compares posts only inside cells of the same person, week, format and topic label.}
\label{rq7:apptab}
\end{table}

\paragraph{Quote reposts.} Quote reposts are outside the sample, so I track them only as neighbours. An own quote repost within 24 hours goes with 0.96$\times$ [0.94, 0.98] and a teammate's with 1.04$\times$ [1.02, 1.06]. A teammate's quote repost may be a reshare of the very post being measured, so I do not read the second estimate as a gain from posting. Counting quote reposts as ordinary posts, as an earlier draft did, gives 0.88$\times$ [0.87, 0.89] for the same person and 1.020$\times$ [1.004, 1.036] for a teammate (120{,}324 posts).

\paragraph{Other outcomes.} With comments as the outcome the estimates are 0.93$\times$ [0.91, 0.95] for the same person and 1.03$\times$ [1.01, 1.05] for a teammate. With reposts they are 0.95$\times$ [0.94, 0.96] and 0.99$\times$ [0.98, 1.01].

\paragraph{Direction and number.} The same-person estimate is alike on both sides: 0.90$\times$ [0.89, 0.91] when the person's next original follows within 24 hours and 0.90$\times$ [0.88, 0.91] when the previous one came within 24 hours. For teammates the two are 1.01$\times$ [0.99, 1.03] and 0.99$\times$ [0.98, 1.01]. One other own original within 24 hours goes with 0.89$\times$ [0.88, 0.91] and two or more with 0.81$\times$ [0.79, 0.84]. One teammate posting within 24 hours goes with 1.01$\times$ [0.99, 1.03], two or three with 1.01$\times$ [0.99, 1.04] and four or more with 1.02$\times$ [0.98, 1.06]. Placebo companies three and seven places away in the ranking give 0.99$\times$ [0.98, 1.01] and 0.99$\times$ [0.98, 1.01]. A different company id does not prove the two companies are unrelated.

\paragraph{Gaps under ten minutes.} 3.0\% of posts have another original by the same person under ten minutes away. These pairs come from 1{,}139 of the 24{,}978 tracked people, 43\% of them from 20 people. I report them as their own group: such posts get 0.67$\times$ [0.62, 0.73]. Dropping them leaves 0.88$\times$ [0.87, 0.90] for the same person and 1.01$\times$ [0.99, 1.03] for a teammate. The same-person estimate is 0.86$\times$ [0.84, 0.88] for people with 10 to 49 posts and 0.89$\times$ [0.87, 0.91] for people with 50 or more. I added this check after seeing the first results.

\paragraph{Who the teammate is.} At the 259 companies with three or more people in the sample, I call the person with the highest typical post the top person. The top person's posts get 1.00$\times$ [0.96, 1.04] when any teammate posts within 24 hours (11{,}101 posts). A colleague's post gets 1.025$\times$ [1.004, 1.047] when the top person posts within 24 hours and 1.018$\times$ [0.997, 1.040] when another colleague does (59{,}979 posts). Across all companies, teammates with 10 or more sample posts give 1.01$\times$ [0.99, 1.03] and teammates with fewer give 1.02$\times$ [0.99, 1.04]. I ran these after seeing the main results.

\paragraph{Posts per week.} Against weeks with one own original and no teammate original, a post gets 0.90$\times$ [0.89, 0.92] in weeks with two own originals, 0.83$\times$ [0.82, 0.85] with three, 0.78$\times$ [0.76, 0.80] with four or five and 0.71$\times$ [0.68, 0.75] with six or more (86{,}143 posts). For teammates' originals in the same week the estimates are 1.01$\times$ [0.98, 1.03] for one, 1.01$\times$ [0.99, 1.04] for two or three, 1.036$\times$ [1.002, 1.072] for four to nine and 1.02$\times$ [0.97, 1.07] for ten or more. With company-by-month effects the teammate estimates are 1.022$\times$ [0.997, 1.047], 1.05$\times$ [1.02, 1.08], 1.09$\times$ [1.05, 1.13] and 1.08$\times$ [1.03, 1.13]. I do not see who reacted, so I cannot say what lies behind the higher estimates in that version.

\paragraph{Equal-volume weeks.} The estimates in Table~\ref{rq7:tab} are measured against weeks when a post was the company's only tracked original. Measured against all of the person's other posts, the one-person arrangement is 1.00$\times$ [0.97, 1.02] and the two-person one 1.09$\times$ [1.06, 1.12]. The ratio between the two arrangements is 0.89$\times$ [0.86, 0.92] with the first baseline and 0.92$\times$ [0.89, 0.95] with the second, so the contrast holds under both while the levels depend on the baseline. In 672 of the 2{,}235 two-person weeks only one of the two posts is a sample post. Keeping only weeks where both are gives a ratio of 0.89$\times$ [0.85, 0.92]. I added the second baseline and the both-posts check after seeing the first results.

\paragraph{Company totals.} In 26{,}368 company-weeks at 715 companies, doubling the number of originals with the number of people held fixed goes with 1.71$\times$ [1.64, 1.78] one plus total reactions, and doubling the number of people posting with the number of originals held fixed goes with 1.40$\times$ [1.33, 1.47]. In the 5{,}450 company-weeks with exactly two originals, one plus total reactions is 1.37$\times$ [1.27, 1.48] when two people wrote them. These totals do not adjust for who posted, so they mix the allocation of posts with who the extra person is. This sample includes tracked people with fewer than 10 posts.

\paragraph{Levels and coverage.} At companies with two or more people in the sample the median colleague's typical post gets 0.32$\times$ [0.29, 0.35] that of the top person, and at companies with five or more it gets 0.24$\times$ [0.19, 0.28]. Intervals for these medians come from resampling companies. The shares describe reactions in this sample, not all of a company's reactions. The median company has 9 tracked people with at least one own post. In 54\% of company-weeks with a tracked original a single person posted.

\section{2021 to 2026: tables and checks}\label{app:rq6}

\paragraph{Data and model.} The backfill holds 125,052 own posts by 1,223 people from 2021 to 2026, with reposts of any kind removed and every count read on December 17, 2026. It has no topic labels, no tags and no reaction types. PDF posts cannot be seen in it and sit in the text-only baseline. I use the no-topic version of the main model: ln(1+reactions) on format, length band, question ending, hashtags and link in text, with person and calendar-month fixed effects and intervals clustered by person. After requiring ten posts per person across 2025--26 (63,611 posts, 1,117 people) it gives 0.70$\times$ [0.67, 0.74] for link cards, against 0.69$\times$ [0.67, 0.71] in the locked benchmark sample, which has topic controls. The post-by-post comparison of the two sources is summarized in Appendix~\ref{app:rq2}.

\paragraph{Who is in the panel.} Table~\ref{rq6:tab:panel} counts posts and people by year. Of the 1,223 people, 819 have a post in 2021 and 1,209 in 2026; 269 and 877 have 10 or more posts in those years. People who posted in 2021 wrote 60.9\% of the 2026 posts, so later years mix in newer accounts. There are 266 people with five or more posts in every year, and I call them the same people. The median post has 17 reactions in 2021 and 44 in 2026, and 5.6\% of 2021 posts have zero reactions against 1.2\% in 2026.

\begin{table}[H]
\centering
\footnotesize
\setlength{\tabcolsep}{4pt}
\caption{Who is in the backfill each year. Counts read December 17, 2026.}\label{rq6:tab:panel}
\begin{tabular}{lrrrrrr}
\toprule
 & 2021 & 2022 & 2023 & 2024 & 2025 & 2026 \\
\midrule
Posts & 11,390 & 12,159 & 16,388 & 20,898 & 30,662 & 33,555 \\
People with a post & 819 & 910 & 1,007 & 1,117 & 1,207 & 1,209 \\
People with 10+ posts & 269 & 313 & 407 & 551 & 851 & 877 \\
Posts by people with 10+ posts & 9,479 & 10,115 & 14,007 & 18,514 & 28,749 & 31,714 \\
People who also posted in 2021 & 819 & 737 & 746 & 785 & 816 & 813 \\
Posts by 2021 posters (\%) & 100.0 & 95.3 & 84.3 & 71.7 & 62.6 & 60.9 \\
Median reactions per post & 17 & 30 & 32 & 39 & 43 & 44 \\
Posts with zero reactions (\%) & 5.6 & 3.8 & 1.8 & 1.4 & 1.1 & 1.2 \\
\bottomrule
\end{tabular}
\end{table}

\paragraph{Habits.} Table~\ref{rq6:tab:habits} gives the share of posts with each trait. Link cards, hashtags and short posts fell. Posts with one or two images and long posts rose. The change is inside people: among the 266 same people, a person's own hashtag share fell by 29.5 points on average (change $-$29.5 [$-$33.4, $-$25.6]), and 77.8\% of them used hashtags on a smaller share of posts in 2026 than in 2021. The hashtag share fell in both company halves (52.5\% to 16.7\% and 58.9\% to 18.7\%) and among people who only appear after 2021 (47.7\% in 2022 to 13.0\% in 2026). Question endings stayed rare (2.0\% to 4.1\%).

\begin{table}[H]
\centering
\footnotesize
\setlength{\tabcolsep}{4pt}
\caption{Share of posts (\%) with each trait, by year. Left: all 125,052 posts. Right: the 266 people with five or more posts in every year.}\label{rq6:tab:habits}
\begin{tabular}{lrrrrrrrr}
\toprule
 & \multicolumn{6}{c}{All posts} & \multicolumn{2}{c}{Same people} \\
\cmidrule(lr){2-7}\cmidrule(lr){8-9}
 & 2021 & 2022 & 2023 & 2024 & 2025 & 2026 & 2021 & 2026 \\
\midrule
Text only (includes PDFs) & 25.0 & 30.2 & 25.2 & 23.0 & 24.4 & 20.7 & 28.9 & 21.3 \\
1-2 images & 25.2 & 29.3 & 32.1 & 39.3 & 42.6 & 48.2 & 26.3 & 43.5 \\
3+ images & 1.2 & 2.7 & 4.3 & 4.9 & 5.9 & 6.3 & 1.4 & 7.6 \\
Video & 4.3 & 4.5 & 6.7 & 8.9 & 11.6 & 12.1 & 5.1 & 10.6 \\
Link card & 44.4 & 33.3 & 31.6 & 23.9 & 15.4 & 12.7 & 38.2 & 17.0 \\
Hashtags & 55.5 & 53.3 & 47.8 & 36.7 & 25.9 & 17.7 & 55.6 & 25.7 \\
Link in text (no card) & 9.9 & 9.1 & 12.6 & 15.4 & 13.4 & 12.9 & 9.1 & 15.5 \\
Ends with ``?'' & 2.0 & 2.9 & 2.5 & 2.7 & 3.8 & 4.1 & 2.2 & 2.7 \\
Under 300 characters & 50.3 & 45.4 & 35.4 & 29.5 & 22.4 & 18.4 & 47.0 & 18.9 \\
300-799 characters & 35.5 & 36.2 & 37.4 & 40.4 & 36.7 & 33.1 & 35.6 & 34.1 \\
800-1,499 characters & 12.5 & 13.4 & 18.1 & 21.1 & 29.3 & 33.3 & 15.4 & 31.4 \\
1,500+ characters & 1.7 & 5.0 & 9.1 & 9.0 & 11.6 & 15.2 & 2.1 & 15.6 \\
\midrule
Median length (characters) & 298 & 335 & 434 & 511 & 662 & 776 & 323 & 752 \\
\bottomrule
\end{tabular}
\end{table}

\paragraph{Multipliers by year.} Table~\ref{rq6:tab:byyear} runs the model inside each year on people with 10 or more posts that year. Eight of the ten rows have an interval on the same side of 1 in all six years. The other two are video, whose interval includes 1 in 2021 and 2022, and hashtags, whose interval includes 1 in 2021. No row is clearly on the opposite side of 1 in any year.

\begin{table}[H]
\centering
\footnotesize
\setlength{\tabcolsep}{4pt}
\caption{Reaction multipliers by year [95\% interval]. One model per year: ln(1+reactions) on the ten rows with person and calendar-month fixed effects, people with 10 or more posts that year, intervals clustered by person. Baselines: text only (includes PDFs) and under 300 characters.}\label{rq6:tab:byyear}
\resizebox{\linewidth}{!}{%
\begin{tabular}{lcccccc}
\toprule
 & 2021 & 2022 & 2023 & 2024 & 2025 & 2026 \\
\midrule
1-2 images & 1.50 [1.33, 1.70] & 1.40 [1.28, 1.54] & 1.35 [1.25, 1.45] & 1.26 [1.19, 1.35] & 1.27 [1.22, 1.33] & 1.37 [1.29, 1.47] \\
3+ images & 2.02 [1.59, 2.55] & 1.97 [1.71, 2.28] & 1.86 [1.68, 2.07] & 1.96 [1.80, 2.13] & 1.83 [1.71, 1.96] & 1.93 [1.79, 2.08] \\
Video & 1.14 [0.94, 1.37] & 1.10 [0.96, 1.27] & 1.24 [1.00, 1.53] & 1.21 [1.10, 1.34] & 1.15 [1.07, 1.24] & 1.30 [1.17, 1.45] \\
Link card & 0.67 [0.59, 0.76] & 0.58 [0.51, 0.66] & 0.71 [0.65, 0.78] & 0.66 [0.61, 0.71] & 0.68 [0.64, 0.72] & 0.76 [0.71, 0.82] \\
300-799 characters & 1.25 [1.15, 1.37] & 1.32 [1.23, 1.41] & 1.31 [1.24, 1.39] & 1.27 [1.21, 1.34] & 1.24 [1.18, 1.29] & 1.17 [1.12, 1.23] \\
800-1,499 characters & 1.45 [1.29, 1.64] & 1.53 [1.40, 1.67] & 1.49 [1.39, 1.60] & 1.44 [1.35, 1.54] & 1.42 [1.35, 1.50] & 1.25 [1.18, 1.33] \\
1,500+ characters & 1.65 [1.32, 2.07] & 1.77 [1.53, 2.05] & 1.77 [1.54, 2.03] & 1.55 [1.41, 1.71] & 1.48 [1.38, 1.59] & 1.38 [1.24, 1.54] \\
Ends with ``?'' & 0.72 [0.62, 0.84] & 0.64 [0.54, 0.75] & 0.65 [0.57, 0.73] & 0.71 [0.64, 0.78] & 0.78 [0.73, 0.84] & 0.78 [0.74, 0.83] \\
Hashtags & 0.97 [0.89, 1.06] & 0.92 [0.87, 0.98] & 0.92 [0.87, 0.98] & 0.90 [0.85, 0.94] & 0.89 [0.85, 0.94] & 0.94 [0.90, 0.99] \\
Link in text & 0.80 [0.72, 0.88] & 0.73 [0.65, 0.81] & 0.80 [0.74, 0.86] & 0.76 [0.70, 0.82] & 0.83 [0.79, 0.87] & 0.82 [0.77, 0.86] \\
\midrule
Posts & 9,479 & 10,115 & 14,007 & 18,514 & 28,749 & 31,714 \\
People & 269 & 313 & 407 & 551 & 851 & 877 \\
\bottomrule
\end{tabular}}
\end{table}

\paragraph{Test of change.} Table~\ref{rq6:tab:change} puts 2021-22 and 2025-26 in one model (80,057 posts, 1,037 people, 340 of them in both periods), with a separate baseline for each person in each period and each trait interacted with the period. I set two rules in advance for the Reading column. I report a change if it passes Holm's correction across the ten rows. Otherwise I mark the row as within bounds if the entire interval for the ratio falls between 0.80 and 1.25 before rounding. I mark the rest as not determined.

The patterns pointed in the same direction in both periods: all ten estimated multipliers stayed on the same side of 1. No single change passes the correction (smallest adjusted $p$ = 0.124). Five rows fall within bounds: one or two images, three or more images, 300-799 characters, hashtags and link in text. Five are not determined: video, link card, 800-1,499 characters, 1,500 or more characters and question endings. Five rows have an unadjusted $p$ below 0.05, and eight of the ten multipliers are closer to 1 in 2025-26 than in 2021-22.

\begin{table}[H]
\centering
\footnotesize
\setlength{\tabcolsep}{4pt}
\caption{Test of change, all people with 10 or more posts in a year: reaction multipliers in 2021-22 (19,594 posts, 383 people) and 2025-26 (60,463 posts, 994 people) from one model with person-by-period and calendar-month fixed effects. Ratio = 2025-26 over 2021-22, 95\% interval clustered by person. Holm across the ten rows.}\label{rq6:tab:change}
\resizebox{\linewidth}{!}{%
\begin{tabular}{lccccl}
\toprule
 & 2021-22 & 2025-26 & Ratio & Holm $p$ & Reading \\
\midrule
1-2 images & 1.45 [1.33, 1.59] & 1.32 [1.26, 1.39] & 0.91 [0.83, 1.00] & 0.271 & within bounds \\
3+ images & 2.07 [1.80, 2.38] & 1.91 [1.80, 2.02] & 0.92 [0.80, 1.06] & 0.813 & within bounds \\
Video & 1.12 [0.97, 1.29] & 1.21 [1.11, 1.31] & 1.08 [0.93, 1.26] & 0.813 & not determined \\
Link card & 0.62 [0.56, 0.68] & 0.71 [0.67, 0.75] & 1.15 [1.03, 1.28] & 0.124 & not determined \\
300-799 characters & 1.29 [1.22, 1.37] & 1.21 [1.16, 1.27] & 0.94 [0.87, 1.01] & 0.481 & within bounds \\
800-1,499 characters & 1.52 [1.39, 1.66] & 1.34 [1.27, 1.41] & 0.88 [0.80, 0.98] & 0.144 & not determined \\
1,500+ characters & 1.76 [1.53, 2.01] & 1.44 [1.33, 1.57] & 0.82 [0.70, 0.96] & 0.144 & not determined \\
Ends with ``?'' & 0.68 [0.60, 0.76] & 0.78 [0.75, 0.83] & 1.16 [1.02, 1.32] & 0.187 & not determined \\
Hashtags & 0.95 [0.91, 1.00] & 0.91 [0.88, 0.95] & 0.96 [0.90, 1.02] & 0.813 & within bounds \\
Link in text & 0.76 [0.69, 0.83] & 0.80 [0.76, 0.84] & 1.05 [0.95, 1.16] & 0.813 & within bounds \\
\bottomrule
\end{tabular}}
\end{table}

\paragraph{Same people.} Table~\ref{rq6:tab:same} repeats the test on the 266 same people (31,427 posts), so a change cannot come from different people entering. Here too, the patterns pointed in the same direction. The later video estimate is just above 1 before rounding to 1.00. Four gaps narrowed enough to pass Holm's correction: one or two images and the three length rows. Link cards, hashtags and link in text fell within bounds.

The link card row differs between the samples: its ratio is 1.15 [1.03, 1.28] in the main sample and 0.98 [0.87, 1.10] among the same people. Different people entering could explain that, though the two samples also differ in their posting rule. In a stricter panel that I added afterwards (150 people with 10 or more posts in each of 2021, 2022, 2025 and 2026), the three length ratios are close to these (0.86 [0.77, 0.95], 0.84 [0.73, 0.98] and 0.79 [0.66, 0.95]), only the first passes Holm, and the ratio for one or two images is 0.92 [0.81, 1.04].

\begin{table}[H]
\centering
\footnotesize
\setlength{\tabcolsep}{4pt}
\caption{The same test on the 266 people with five or more posts in every year (15,523 posts in 2021-22, 15,904 in 2025-26).}\label{rq6:tab:same}
\resizebox{\linewidth}{!}{%
\begin{tabular}{lccccl}
\toprule
 & 2021-22 & 2025-26 & Ratio & Holm $p$ & Reading \\
\midrule
1-2 images & 1.50 [1.36, 1.66] & 1.30 [1.21, 1.39] & 0.86 [0.77, 0.96] & 0.049 & change detected \\
3+ images & 2.10 [1.82, 2.43] & 1.85 [1.66, 2.05] & 0.88 [0.75, 1.03] & 0.633 & not determined \\
Video & 1.14 [0.97, 1.34] & 1.00 [0.88, 1.14] & 0.88 [0.74, 1.04] & 0.633 & not determined \\
Link card & 0.63 [0.56, 0.71] & 0.62 [0.57, 0.68] & 0.98 [0.87, 1.10] & 1.000 & within bounds \\
300-799 characters & 1.35 [1.26, 1.44] & 1.16 [1.10, 1.23] & 0.86 [0.79, 0.94] & 0.005 & change detected \\
800-1,499 characters & 1.57 [1.43, 1.73] & 1.32 [1.22, 1.43] & 0.84 [0.74, 0.95] & 0.046 & change detected \\
1,500+ characters & 1.83 [1.58, 2.12] & 1.39 [1.27, 1.51] & 0.76 [0.64, 0.90] & 0.011 & change detected \\
Ends with ``?'' & 0.69 [0.62, 0.77] & 0.73 [0.64, 0.82] & 1.05 [0.89, 1.25] & 1.000 & not determined \\
Hashtags & 0.95 [0.89, 1.00] & 0.88 [0.81, 0.94] & 0.93 [0.84, 1.02] & 0.633 & within bounds \\
Link in text & 0.75 [0.68, 0.83] & 0.73 [0.67, 0.80] & 0.97 [0.86, 1.10] & 1.000 & within bounds \\
\bottomrule
\end{tabular}}
\end{table}

\paragraph{Attempts to break the findings.} Table~\ref{rq6:tab:checks} repeats the ratio in other samples. By the rule I set in advance, no multiplier counts as clearly changed, so I tested the row closest to a change (link card, above) and the clearest case of no change, which is hashtags (the narrowest ratio interval). The hashtag ratio is 0.96 [0.90, 1.02] in the main sample, 0.95 [0.86, 1.04] and 0.99 [0.89, 1.09] in the two company halves, 0.97 [0.90, 1.04] among people who posted in 2021 and 0.93 [0.84, 1.02] among the same people. That finding held.

For the rows that may have changed, the two company halves agree with each other (largest gap between halves across the ten rows: $z$ = 1.27), but a single row passes or fails Holm depending on the sample. With all posts and no 10-post rule (87,766 posts, 1,223 people), four rows pass: one or two images, 800-1,499 characters, 1,500 or more characters and question endings. Adding weekday and hour rows shifts no ratio by more than 0.01, and none of the eleven timing rows moved (smallest adjusted $p$ = 0.098).

People who only appear after 2021 cannot be tested this way, because only 12 of them have 10 or more posts in 2022. A linear trend fitted to their posts (30,649 posts, 330 people) has wide intervals, for example 1.22 [0.94, 1.58] for the hashtag row over five years. Inside 2025-26 I can compare them with people who posted in 2021 (a check added after seeing the splits). The two groups have all ten rows on the same side of 1. One row differs after Holm: video is 1.41$\times$ [1.22, 1.62] for the newer people (23,355 posts, 318 people) and 1.08$\times$ [1.00, 1.17] for people who posted in 2021 (37,108 posts, 676 people). The newer people have a link card row of 0.78$\times$ [0.70, 0.87] against 0.67$\times$ [0.64, 0.71], which fits the reading that the link card change in the main sample is newer people entering. Their hashtag row is 0.89$\times$ [0.82, 0.96] against 0.93$\times$ [0.88, 0.97].

\begin{table}[H]
\centering
\footnotesize
\setlength{\tabcolsep}{4pt}
\caption{Ratio of reaction multipliers, 2025-26 over 2021-22 [95\% interval], in other samples. Main = people with 10 or more posts in a year; All posts drops that rule; company halves split the companies in two fixed groups; Posted in 2021 = people with a post in 2021; Same people = five or more posts in every year.}\label{rq6:tab:checks}
\resizebox{\linewidth}{!}{%
\begin{tabular}{lcccccc}
\toprule
 & Main & All posts & Company half A & Company half B & Posted in 2021 & Same people \\
\midrule
1-2 images & 0.91 [0.83, 1.00] & 0.89 [0.82, 0.97] & 0.93 [0.82, 1.06] & 0.89 [0.78, 1.01] & 0.88 [0.80, 0.96] & 0.86 [0.77, 0.96] \\
3+ images & 0.92 [0.80, 1.06] & 0.90 [0.80, 1.01] & 0.86 [0.72, 1.03] & 0.99 [0.80, 1.21] & 0.90 [0.78, 1.03] & 0.88 [0.75, 1.03] \\
Video & 1.08 [0.93, 1.26] & 1.06 [0.92, 1.22] & 1.16 [0.93, 1.43] & 0.96 [0.79, 1.16] & 0.97 [0.84, 1.13] & 0.88 [0.74, 1.04] \\
Link card & 1.15 [1.03, 1.28] & 1.13 [1.03, 1.24] & 1.13 [0.99, 1.28] & 1.18 [0.99, 1.40] & 1.09 [0.98, 1.21] & 0.98 [0.87, 1.10] \\
300-799 characters & 0.94 [0.87, 1.01] & 0.92 [0.86, 0.98] & 0.92 [0.83, 1.02] & 0.95 [0.87, 1.05] & 0.93 [0.86, 1.00] & 0.86 [0.79, 0.94] \\
800-1,499 characters & 0.88 [0.80, 0.98] & 0.85 [0.78, 0.93] & 0.85 [0.75, 0.97] & 0.91 [0.79, 1.05] & 0.87 [0.79, 0.97] & 0.84 [0.74, 0.95] \\
1,500+ characters & 0.82 [0.70, 0.96] & 0.80 [0.69, 0.92] & 0.83 [0.66, 1.04] & 0.81 [0.66, 1.00] & 0.80 [0.69, 0.93] & 0.76 [0.64, 0.90] \\
Ends with ``?'' & 1.16 [1.02, 1.32] & 1.20 [1.06, 1.35] & 1.19 [0.98, 1.45] & 1.12 [0.95, 1.33] & 1.13 [0.98, 1.30] & 1.05 [0.89, 1.25] \\
Hashtags & 0.96 [0.90, 1.02] & 0.94 [0.89, 1.00] & 0.95 [0.86, 1.04] & 0.99 [0.89, 1.09] & 0.97 [0.90, 1.04] & 0.93 [0.84, 1.02] \\
Link in text & 1.05 [0.95, 1.16] & 1.08 [0.99, 1.18] & 1.04 [0.92, 1.19] & 1.07 [0.92, 1.24] & 1.05 [0.95, 1.16] & 0.97 [0.86, 1.10] \\
\midrule
Posts & 80,057 & 87,766 & 41,394 & 38,663 & 56,478 & 31,427 \\
People & 1,037 & 1,223 & 512 & 525 & 717 & 266 \\
\bottomrule
\end{tabular}}
\end{table}

\paragraph{Exploratory checks.} I added three checks after seeing the results above. First, Table~\ref{rq6:tab:placebo} compares neighboring years with the same model. Of 50 cells, 7 have an unadjusted $p$ below 0.05, where 2.5 would be expected by chance. One example is link cards from 2022 to 2023, at 1.23 [1.09, 1.39]. A joint test that all ten ratios equal 1 rejects for 2021-22 against 2025-26 ($\chi^2$ = 64.9, 10 degrees of freedom), and it also rejects between 2025 and 2026 (31.9). For 5 of the 10 rows the largest neighboring-year swing is at least as large as the four-year change. Among the same people only 2 of 50 neighboring-year cells have an unadjusted $p$ below 0.05, about what chance gives, so there the four-year change stands out more.

Second, Table~\ref{rq6:tab:rank} replaces reactions with the post's percentile rank among the same person's posts that year, which does not depend on how spread out reaction counts are. No row moves in either sample. Posts with three or more images rank 21.9 [18.0, 25.8] points above the same person's text-only posts in 2021-22 and 25.0 [23.2, 26.9] points in 2025-26. The variance of ln(1+reactions) fell from 2.50 in 2021 to 1.88 in 2026, so some of the move toward 1 in Table~\ref{rq6:tab:same} may be a narrower spread of counts.

Third, because the text-only baseline hides PDFs, I compared link cards with posts that have one or two images. Link cards got 0.42$\times$ [0.39, 0.46] the reactions of such posts in 2021-22 and 0.54$\times$ [0.51, 0.56] in 2025-26 (ratio 1.26 [1.15, 1.39]) in the main sample. Among the same people the ratio is 1.14 [1.01, 1.28] and does not pass Holm (adjusted $p$ = 0.189).

\begin{table}[H]
\centering
\footnotesize
\setlength{\tabcolsep}{4pt}
\caption{Exploratory. Ratio of reaction multipliers between neighboring years [95\% interval], same model with person-by-year fixed effects, people with 10 or more posts in each year. Last column: 2021-22 to 2025-26 with the same fixed effects. Bottom row: joint test that all ten ratios are 1.}\label{rq6:tab:placebo}
\resizebox{\linewidth}{!}{%
\begin{tabular}{lcccccc}
\toprule
 & 2021 to 2022 & 2022 to 2023 & 2023 to 2024 & 2024 to 2025 & 2025 to 2026 & 2021-22 to 2025-26 \\
\midrule
1-2 images & 0.93 [0.83, 1.05] & 0.96 [0.88, 1.05] & 0.94 [0.87, 1.02] & 1.00 [0.94, 1.07] & 1.08 [1.01, 1.16] & 0.91 [0.83, 1.00] \\
3+ images & 0.98 [0.77, 1.25] & 0.94 [0.82, 1.08] & 1.05 [0.94, 1.17] & 0.94 [0.86, 1.02] & 1.05 [0.96, 1.15] & 0.94 [0.82, 1.07] \\
Video & 0.97 [0.82, 1.15] & 1.12 [0.89, 1.42] & 0.98 [0.82, 1.17] & 0.95 [0.85, 1.05] & 1.13 [1.03, 1.24] & 1.10 [0.95, 1.27] \\
Link card & 0.86 [0.75, 1.00] & 1.23 [1.09, 1.39] & 0.92 [0.84, 1.02] & 1.03 [0.95, 1.11] & 1.13 [1.03, 1.23] & 1.16 [1.04, 1.29] \\
300-799 characters & 1.05 [0.96, 1.15] & 1.00 [0.93, 1.07] & 0.97 [0.91, 1.03] & 0.97 [0.92, 1.03] & 0.95 [0.90, 1.00] & 0.94 [0.87, 1.01] \\
800-1,499 characters & 1.05 [0.94, 1.18] & 0.98 [0.89, 1.07] & 0.97 [0.89, 1.05] & 0.98 [0.91, 1.06] & 0.88 [0.83, 0.94] & 0.90 [0.81, 0.99] \\
1,500+ characters & 1.07 [0.84, 1.37] & 1.00 [0.83, 1.21] & 0.88 [0.77, 1.01] & 0.95 [0.86, 1.06] & 0.93 [0.85, 1.02] & 0.83 [0.70, 0.97] \\
Ends with ``?'' & 0.89 [0.72, 1.10] & 1.02 [0.84, 1.23] & 1.09 [0.94, 1.26] & 1.11 [0.99, 1.25] & 1.00 [0.92, 1.08] & 1.17 [1.03, 1.33] \\
Hashtags & 0.94 [0.86, 1.04] & 1.00 [0.93, 1.09] & 0.97 [0.90, 1.05] & 0.99 [0.93, 1.06] & 1.06 [0.99, 1.14] & 0.97 [0.90, 1.04] \\
Link in text & 0.91 [0.80, 1.04] & 1.10 [0.97, 1.24] & 0.95 [0.86, 1.05] & 1.10 [1.02, 1.17] & 0.98 [0.92, 1.05] & 1.09 [0.99, 1.19] \\
\midrule
Joint test, $\chi^2$ (10 df) & 9.4 & 26.2 & 17.2 & 16.9 & 31.9 & 64.9 \\
\bottomrule
\end{tabular}}
\end{table}

\begin{table}[H]
\centering
\footnotesize
\setlength{\tabcolsep}{4pt}
\caption{Exploratory. Outcome = percentile rank (0 to 100) of the post's reactions among the same person's posts that year. Cells are percentile points against the baseline [95\% interval]; person-by-year and calendar-month fixed effects. No change passes Holm across the ten rows in either sample.}\label{rq6:tab:rank}
\resizebox{\linewidth}{!}{%
\begin{tabular}{lcccc}
\toprule
 & \multicolumn{3}{c}{People with 10+ posts in a year} & Same people \\
\cmidrule(lr){2-4}\cmidrule(lr){5-5}
 & 2021-22 & 2025-26 & Change & Change \\
\midrule
1-2 images & 11.7 [9.0, 14.4] & 10.3 [8.9, 11.7] & $-$1.4 [$-$4.2, 1.4] & $-$2.8 [$-$6.1, 0.6] \\
3+ images & 21.9 [18.0, 25.8] & 25.0 [23.2, 26.9] & 3.1 [$-$0.8, 7.0] & 0.5 [$-$3.9, 4.9] \\
Video & 3.7 [$-$1.2, 8.6] & 6.8 [4.5, 9.2] & 3.1 [$-$1.6, 7.9] & $-$3.2 [$-$9.0, 2.5] \\
Link card & $-$14.0 [$-$17.1, $-$10.9] & $-$11.5 [$-$13.2, $-$9.9] & 2.5 [$-$0.7, 5.7] & $-$2.7 [$-$6.1, 0.7] \\
300-799 characters & 6.9 [5.0, 8.8] & 6.6 [5.4, 7.8] & $-$0.3 [$-$2.6, 2.0] & $-$2.3 [$-$5.3, 0.6] \\
800-1,499 characters & 11.2 [8.7, 13.8] & 9.6 [8.0, 11.1] & $-$1.7 [$-$4.8, 1.5] & $-$2.9 [$-$7.1, 1.3] \\
1,500+ characters & 14.9 [10.9, 18.8] & 11.3 [9.2, 13.3] & $-$3.6 [$-$8.1, 0.9] & $-$5.5 [$-$10.8, $-$0.1] \\
Ends with ``?'' & $-$11.1 [$-$14.4, $-$7.7] & $-$8.5 [$-$10.0, $-$7.0] & 2.6 [$-$1.1, 6.3] & 0.1 [$-$5.0, 5.2] \\
Hashtags & $-$1.4 [$-$3.1, 0.4] & $-$2.7 [$-$3.9, $-$1.4] & $-$1.3 [$-$3.6, 0.9] & $-$2.2 [$-$5.4, 1.0] \\
Link in text & $-$7.8 [$-$10.5, $-$5.2] & $-$6.3 [$-$7.8, $-$4.9] & 1.5 [$-$1.5, 4.5] & $-$0.7 [$-$4.3, 2.9] \\
\bottomrule
\end{tabular}}
\end{table}

\paragraph{Who versus what by year.} Table~\ref{rq6:tab:who} gives the share of the variance of ln(1+reactions) within a year that the person accounts for. The held-out version predicts each post from the mean of the same person's posts in the other random half of the year. It is 0.67 [0.61, 0.72] in 2021 and 0.62 [0.58, 0.66] in 2026, and the 2025-26 average differs from the 2021-22 average by $-$0.02 [$-$0.08, 0.04]. Giving every person exactly five posts to learn from and five to predict gives 0.59 [0.54, 0.63] and 0.56 [0.52, 0.59]. The ten traits explain a smaller share of the variation inside a person in later years: 0.11 [0.09, 0.14] in 2021 and 0.07 [0.06, 0.08] in 2026 (in-sample; change between the periods $-$0.04 [$-$0.06, $-$0.02]). Among the same people that change is $-$0.02 [$-$0.04, 0.01], and its interval includes zero. Link cards and hashtags became rare, so these rows have less variation to explain even where the multipliers are the same.

\begin{table}[H]
\centering
\footnotesize
\setlength{\tabcolsep}{4pt}
\caption{Share of the variance of ln(1+reactions) within each year [95\% interval, bootstrap over people, 500 draws]. Held-out: each post predicted from the mean of the same person's posts in the other random half of the year. Top five rows: people with 10 or more posts that year. Last column: 2025-26 average minus 2021-22 average.}\label{rq6:tab:who}
\resizebox{\linewidth}{!}{%
\begin{tabular}{lccccccc}
\toprule
 & 2021 & 2022 & 2023 & 2024 & 2025 & 2026 & Change \\
\midrule
Person, held-out & 0.67 [0.61, 0.72] & 0.62 [0.54, 0.69] & 0.59 [0.53, 0.63] & 0.61 [0.56, 0.64] & 0.63 [0.58, 0.66] & 0.62 [0.58, 0.66] & $-$0.02 [$-$0.08, 0.04] \\
Person, held-out, 5+5 posts each & 0.59 [0.54, 0.63] & 0.54 [0.49, 0.58] & 0.52 [0.47, 0.55] & 0.53 [0.49, 0.57] & 0.55 [0.52, 0.58] & 0.56 [0.52, 0.59] & $-$0.01 [$-$0.05, 0.03] \\
Person, in-sample & 0.70 [0.64, 0.74] & 0.66 [0.58, 0.71] & 0.62 [0.57, 0.66] & 0.64 [0.60, 0.67] & 0.66 [0.61, 0.69] & 0.65 [0.61, 0.68] & $-$0.02 [$-$0.08, 0.04] \\
Person, intraclass correlation & 0.69 [0.63, 0.73] & 0.65 [0.57, 0.71] & 0.61 [0.56, 0.66] & 0.63 [0.59, 0.66] & 0.65 [0.60, 0.68] & 0.64 [0.60, 0.67] & $-$0.03 [$-$0.08, 0.04] \\
Ten traits, within person (in-sample) & 0.11 [0.09, 0.14] & 0.13 [0.11, 0.16] & 0.11 [0.10, 0.14] & 0.11 [0.10, 0.13] & 0.09 [0.08, 0.10] & 0.07 [0.06, 0.08] & $-$0.04 [$-$0.06, $-$0.02] \\
Same people: person, held-out & 0.61 [0.53, 0.67] & 0.61 [0.49, 0.69] & 0.59 [0.51, 0.64] & 0.56 [0.48, 0.62] & 0.59 [0.50, 0.66] & 0.62 [0.53, 0.69] & 0.00 [$-$0.08, 0.09] \\
Same people: ten traits, within person & 0.12 [0.10, 0.16] & 0.14 [0.12, 0.17] & 0.14 [0.11, 0.17] & 0.15 [0.12, 0.18] & 0.13 [0.11, 0.16] & 0.09 [0.07, 0.13] & $-$0.02 [$-$0.04, 0.01] \\
\midrule
Posts (10+ rule) & 9,479 & 10,115 & 14,007 & 18,514 & 28,749 & 31,714 &  \\
People (10+ rule) & 269 & 313 & 407 & 551 & 851 & 877 &  \\
\bottomrule
\end{tabular}}
\end{table}

\paragraph{Comments.} Table~\ref{rq6:tab:comments} runs the test of change on ln(1+comments). In 43 of 60 trait-by-year cells the comment and reaction multipliers are clearly on the same side of 1, and in 1 they are clearly on opposite sides (question endings in 2021). Two rows differ between the outcomes. Posts ending in ``?'' get fewer reactions and about as many comments in both periods (1.01$\times$ [0.91, 1.13] and 1.01$\times$ [0.96, 1.06]). Posts with one or two images get more reactions in every year and about as many comments in 2025-26 (1.03$\times$ [0.99, 1.07]). No comment row moved in the main sample. Among the same people one moved: three or more images, ratio 0.79 [0.67, 0.92].

\begin{table}[H]
\centering
\footnotesize
\setlength{\tabcolsep}{4pt}
\caption{Comments. The same test of change with ln(1+comments) as the outcome. First four columns: people with 10 or more posts in a year (80,057 posts, 1,037 people). Last column: the 266 same people.}\label{rq6:tab:comments}
\resizebox{\linewidth}{!}{%
\begin{tabular}{lccccc}
\toprule
 & 2021-22 & 2025-26 & Ratio & Holm $p$ & Ratio, same people \\
\midrule
1-2 images & 1.12 [1.04, 1.20] & 1.03 [0.99, 1.07] & 0.92 [0.85, 0.99] & 0.329 & 0.86 [0.77, 0.96] \\
3+ images & 1.39 [1.21, 1.59] & 1.24 [1.18, 1.31] & 0.90 [0.78, 1.03] & 1.000 & 0.79 [0.67, 0.92] \\
Video & 0.98 [0.88, 1.09] & 1.03 [0.96, 1.10] & 1.05 [0.94, 1.18] & 1.000 & 0.86 [0.76, 0.98] \\
Link card & 0.67 [0.61, 0.74] & 0.65 [0.62, 0.68] & 0.97 [0.88, 1.07] & 1.000 & 0.91 [0.81, 1.01] \\
300-799 characters & 1.25 [1.19, 1.31] & 1.22 [1.17, 1.28] & 0.98 [0.92, 1.05] & 1.000 & 0.95 [0.87, 1.04] \\
800-1,499 characters & 1.53 [1.40, 1.67] & 1.45 [1.38, 1.53] & 0.95 [0.85, 1.06] & 1.000 & 0.94 [0.82, 1.08] \\
1,500+ characters & 1.79 [1.59, 2.02] & 1.62 [1.51, 1.73] & 0.90 [0.79, 1.03] & 1.000 & 0.91 [0.78, 1.06] \\
Ends with ``?'' & 1.01 [0.91, 1.13] & 1.01 [0.96, 1.06] & 0.99 [0.88, 1.12] & 1.000 & 0.93 [0.79, 1.10] \\
Hashtags & 0.93 [0.89, 0.97] & 0.89 [0.86, 0.92] & 0.95 [0.90, 1.01] & 0.759 & 0.92 [0.85, 0.99] \\
Link in text & 0.71 [0.66, 0.77] & 0.76 [0.72, 0.80] & 1.06 [0.98, 1.16] & 1.000 & 0.99 [0.89, 1.10] \\
\bottomrule
\end{tabular}}
\end{table}

\paragraph{Limits.} These are people at the benchmark companies in 2026 and their own older posts. They are survivors, and they may have held other jobs when they wrote the older posts. Every count was read in December 2026, so old posts had years to collect reactions, and posts deleted since then are missing. There are no topic labels, so a change in an image row, or the lack of one, could reflect a change in what images get attached to. PDFs sit in the baseline in every year. I do not observe what LinkedIn's feed did in those years, and none of these numbers say why a multiplier has the size it has.

\end{document}